\documentclass{article} 
\usepackage{iclr2027_conference,times}

\usepackage{amsmath,amsfonts,bm}

\def\eqref#1{equation~\ref{#1}}

\def\1{\bm{1}}

\DeclareMathAlphabet{\mathsfit}{\encodingdefault}{\sfdefault}{m}{sl}
\SetMathAlphabet{\mathsfit}{bold}{\encodingdefault}{\sfdefault}{bx}{n}

\usepackage{hyperref}
\usepackage{url}

\usepackage{graphicx}
\usepackage{float}
\usepackage{cancel}
\usepackage{color,soul}
\usepackage{mathtools}
\usepackage{wrapfig}
\usepackage{amssymb}
\usepackage{array}
\usepackage{tabularx}
\usepackage{makecell}
\usepackage[ruled,vlined]{algorithm2e}
\usepackage{bbold}
\usepackage{amsthm}
\usepackage{caption}
\usepackage{subcaption}
\usepackage{paralist}
\usepackage{multirow}
\usepackage{booktabs}
\usepackage{aliascnt}
\usepackage[capitalise]{cleveref}
\usepackage{tcolorbox} 
\usepackage{enumitem}

\theoremstyle{plain}
\newtheorem{theorem}{Theorem}[section]
\newtheorem{proposition}[theorem]{Proposition}

\newaliascnt{corollary}{theorem}
\newtheorem{corollary}[corollary]{Corollary}
\aliascntresetthe{corollary}

\newaliascnt{definition}{theorem}
\newtheorem{definition}[definition]{Definition}
\aliascntresetthe{definition}

\theoremstyle{remark}

\newcommand{\rel}{\textnormal{Re}}
\newcommand{\irr}[1]{\mathcal{I}(#1)}

\allowdisplaybreaks

\definecolor{rnnOrange}{HTML}{F27200}
\definecolor{rnnBlue}{HTML}{0076BA}
\definecolor{rnnRed}{HTML}{EE220C}
\definecolor{rnnGreen}{HTML}{1DB100}

\newcommand{\uu}{\textnormal{U}}

\title{\vspace{-0.5cm}A Group-Theoretic Perspective on Neural Path Integration}

\author{Daniel Kunin\\
    UC Berkeley
    \And
    Christopher J. Kymn\thanks{Christopher J. Kymn and Francisco Acosta
    contributed equally. Their order was determined by a coin toss.} \ \thanks{Work performed while at UC Berkeley.}\\
    HHMI Janelia Research Campus
    \And
    Francisco Acosta\footnotemark[1]\\
    UC Santa Barbara
    \AND
    Giovanni Luca Marchetti\\
    AI4S AB, Stockholm
    \And 
    Nina Miolane \\
    UC Santa Barbara
}

\iclrfinalcopy 
\begin{document}
\maketitle

\vspace{-0.6cm}
\begin{abstract}
    We develop a group-theoretic framework predicting that the neural representations supporting path integration reflect the mathematical structure of the space being navigated.
    Path integration is the process through which an animal estimates its allocentric position and heading by integrating egocentric movements.
    We formalize path integration as \emph{sequential group composition} over finite groups, with different groups describing different discretizations of space.
    Using group Fourier analysis, we analytically construct recurrent neural networks that perform the computation exactly.
    These circuits decompose into modules indexed by irreducible representations (irreps) and achieve asymptotically optimal hidden width.
    For angular path integration, the circuit yields sinusoidal weights resembling EPG-to-$\Delta7$ connectivity in Drosophila.
    For planar navigation on a triangular lattice, the circuit reproduces key features of the entorhinal grid-cell code: hexagonal grid modules at distinct spatial scales, conjunctive position--heading tuning, and toroidal population topology.
    For 3D navigation, the same construction predicts a grid-cell code with irregular yet locally structured spatial tuning.
    Taken together, our results suggest that irreps provide a common organizing principle for neural representations supporting path integration across spaces and species.
    %
    %
    %
    %
    %
    %
\end{abstract}
\vspace{-0.6cm}

\section{Introduction}
\label{sec:intro}

Navigation is essential for survival: animals must move through the physical world to forage, avoid predators, locate mates, find shelter, and gather resources. 
While these behaviors are diverse and complex, they rely in part on a core navigational ability: \emph{path integration}.

Path integration is the process by which an animal estimates its allocentric spatial position, without using external landmarks, by integrating egocentric self-motion signals, such as vestibular and proprioceptive input \citep{mittelstaedt1980homing,mcnaughton2006path,buzsaki2013memory}.
%
Path integration is thought to help an animal track its position and heading as it moves across a 2D surface \citep{zhang1996representation,burak2009accurate}, or its position and orientation as it moves through a 3D volume \citep{finkelstein2015three,ginosar2021locally}.
Path integration has also been proposed as a mechanism for navigating abstract or conceptual spaces \citep{constantinescu2016organizing,aronov2017mapping,theves2019hippocampus}, where ``position'' corresponds to a latent cognitive variable and ``movement'' corresponds to transformations in that space \citep{whittington2020tolman,iyer2024flexible,hwang2026structural}.
While the spaces differ, the computation underlying path integration remains the same: composing local, egocentric updates to track a global, allocentric state.

To understand how a neural circuit might implement this computation, it is useful to identify the mathematical properties of the updates.
There is always a null update, remaining still, that leaves the state unchanged.
Every movement can be reversed by another movement that returns the animal to its previous state.
Two movements can be combined into a new movement of the same kind: traveling from $\mathbf{a}$ to $\mathbf{b}$ and then from $\mathbf{b}$ to $\mathbf{c}$ produces the same transformation as traveling from $\mathbf{a}$ to $\mathbf{c}$.
Lastly, the cumulative effect of a sequence of movements is independent of how they are associated, although it may depend on their order.
A collection of transformations that is closed under composition, contains an identity and inverses, and whose composition is associative, but not necessarily commutative, is precisely the mathematical structure called a \emph{group}.

\begin{figure}[!t]
    \centering
    \vspace{-0.6cm}
    \includegraphics[width=\linewidth]{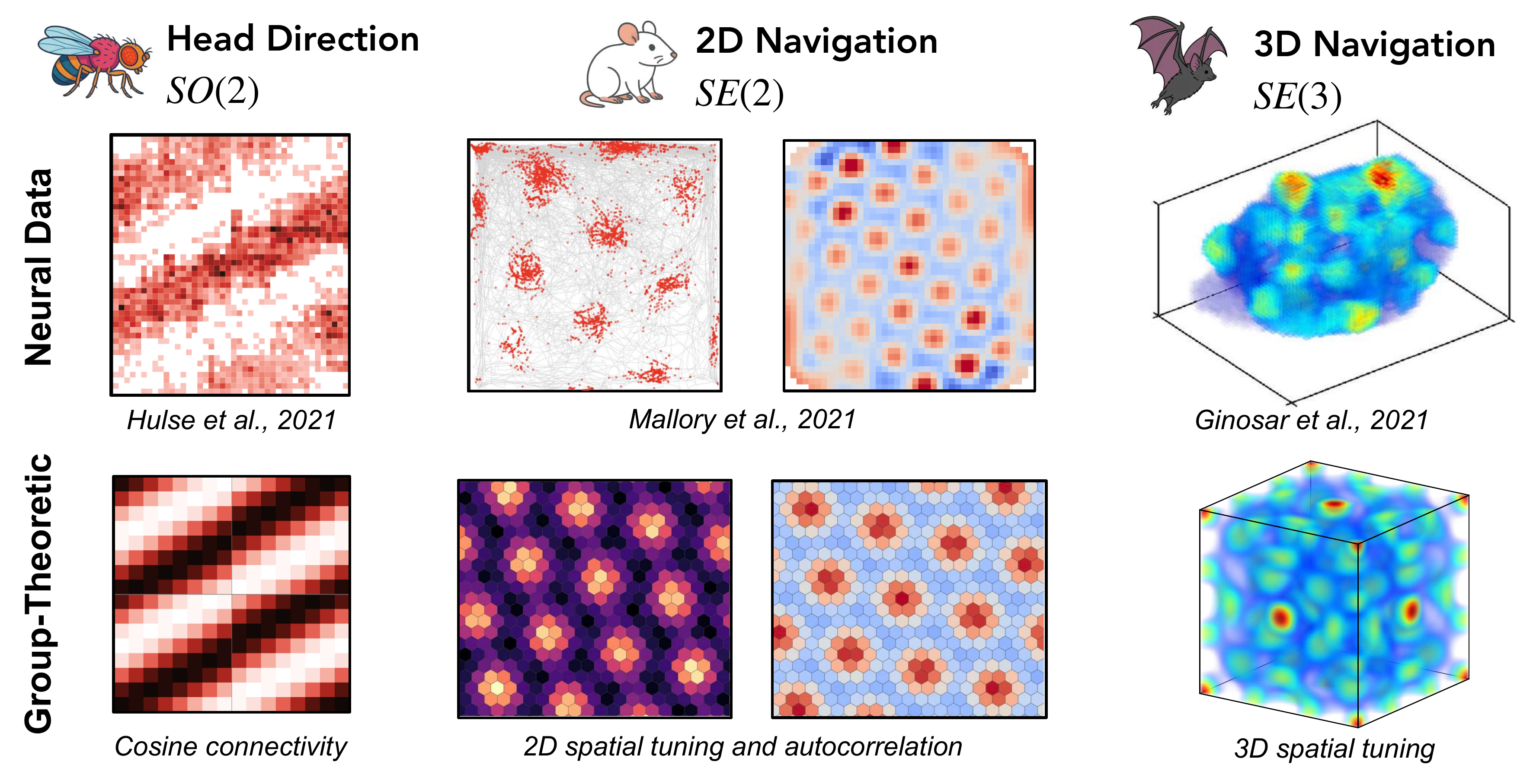}
    \vspace{-0.25cm}
    \caption{\textbf{The shared algebra of navigation.}
        Neural data from flies, rodents, and bats (top) alongside corresponding connectivity and spatial tuning from our group-theoretic RNNs (bottom), which perform sequential group composition over finite analogs of $\mathrm{SO}(2)$, $\mathrm{SE}(2)$, and $\mathrm{SE}(3)$.
        The experimental panels show, from left to right: EPG-to-$\Delta7$ connectivity \citep[Fig.~20C]{hulse2021connectome}, 2D grid-cell tuning and spatial autocorrelation (cell~101 from the dataset of \citealp{mallory2021mouse}), and 3D spatial tuning \citep[Extended Data Fig.~3d]{ginosar2021locally}.
    }
    \vspace{-0.4cm}
    \label{fig:algebra-navigation}
\end{figure}

In this work, we develop a group-theoretic perspective on path integration.
The group plays a dual role: it describes both allocentric states (positions) and the egocentric updates between them (movements).
Path integration can then be formalized as sequential group composition, in which successive egocentric group elements update the current allocentric group element.
Different spaces correspond to different groups: the 2D rotation group for head direction, the 2D rigid motion group for planar navigation, and the 3D rigid motion group for volumetric navigation.
This perspective reveals a unifying algebraic structure underlying path integration across different spaces (\cref{fig:algebra-navigation}).

Crucially, the group-theoretic perspective on path integration also suggests a natural organization for the neural circuit that performs it.
Every navigation group we consider admits a \emph{group Fourier transform} that decomposes functions on the group into a fundamental basis determined by its \emph{irreducible representations (irreps)}. 
Using this decomposition, we make several contributions:
\begin{enumerate}[itemsep=1pt, topsep=2pt, leftmargin=*]
    \item We construct an exact circuit for path integration with asymptotically optimal hidden width, organized into irrep modules that share a universal recurrent motif across groups (\cref{sec:model}).
    \item For angular path integration, this circuit yields a sinusoidal basis matching neural connectivity of EPG-to-$\Delta7$ neurons in \emph{Drosophila} (\cref{sec:head-direction}).
    \item For planar navigation, this circuit produces grid-like and conjunctive tuning alongside toroidal population topology, linking 2D spatial symmetries to grid-cell phenomenology (\cref{sec:grid-cell-phenomenology}).
    \item For 3D navigation, our construction predicts a grid-cell code with irregular, yet locally structured, spatial tuning arising from superpositions of 3D cosine waves (\cref{sec:3d-navigation}).
\end{enumerate}
Overall, our group-theoretic perspective predicts that the neural representations supporting path integration reflect the mathematical structure of the space being navigated.

\section{Path Integration as Sequential Group Composition (SGC)}
\label{sec:task}

A group $G$ is a set equipped with a binary operation $(g,h)\mapsto gh$ that is associative, has an identity element, and gives every element an inverse (a primer is provided in \cref{app:intro-group-theory}).
As motivated in the introduction, the transformations involved in path integration satisfy these axioms.
In our framework, we represent each update (movement) and state (position) as an element of the same group, with different groups describing different spaces.

\clearpage
\begin{wrapfigure}{r}{0.45\textwidth} 
    \centering
    \includegraphics[width=0.9\linewidth]{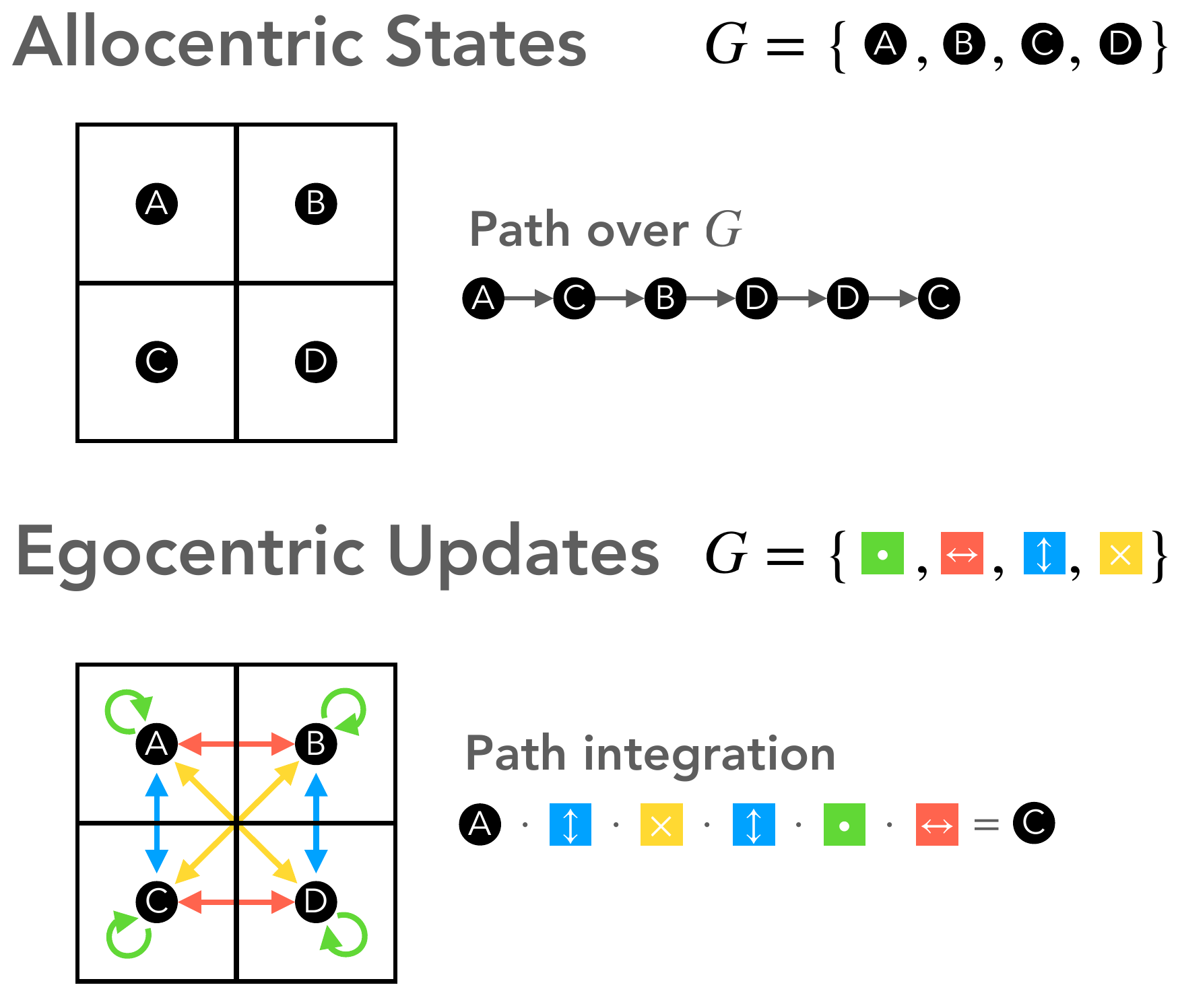}
    \vspace{-0.2cm}
    \caption{\textbf{A four-state arena.}
    The elements of the group $G=C_2^2$ index both allocentric states and egocentric updates. 
    A path over allocentric states can be described by its initial state and a sequence of egocentric updates, whose composition recovers the final state.}
    \vspace{-0.75cm}
    \label{fig:group-state-space}
\end{wrapfigure}

Consider the four-state arena in \cref{fig:group-state-space}.
The group $G=C_2^2$ describes four possible transformations: remain still, move horizontally, move vertically, and move diagonally.
After choosing one corner as an allocentric reference state---for example, the top-left corner---the same four group elements also label the four positions in the arena indexed by the transformation that carries the reference state there: top-left, top-right, bottom-left, and bottom-right.
Notice how we can generalize this example to an $n\times n$ periodic arena using the group $G=C_n^2$.
%

An element $g\in G$ therefore has a dual interpretation as either an \emph{allocentric state} or an \emph{egocentric update}.
Path integration then amounts to composing the group element $g_0\in G$ indexing the initial allocentric state with a sequence of group elements $g_1,\ldots,g_T\in G$ indexing egocentric updates.
The resulting product, under right multiplication, is the element indexing the final allocentric state:
\begin{equation}
    (g_0;g_1,\ldots,g_T)
    \longmapsto
    g_0g_1\cdots g_T
    \in G.
    \label{eq:path-integration-group-composition}
\end{equation}

\vspace{-10pt}
\paragraph{Allocentric and egocentric firing maps.}
To realize this group-theoretic formulation in neural activity, we consider two neural populations: one representing allocentric states and the other representing egocentric updates.
This separation mirrors the organization of hippocampal--entorhinal navigation circuits \citep{wang2020egocentric} and has precedent in studies of the Drosophila central complex \citep{lyu2022building,lu2022transforming,mussells2024converting}.

\begin{wrapfigure}{l}{0.45\textwidth} 
    \centering
    \vspace{-0.3cm}
    \includegraphics[width=\linewidth]{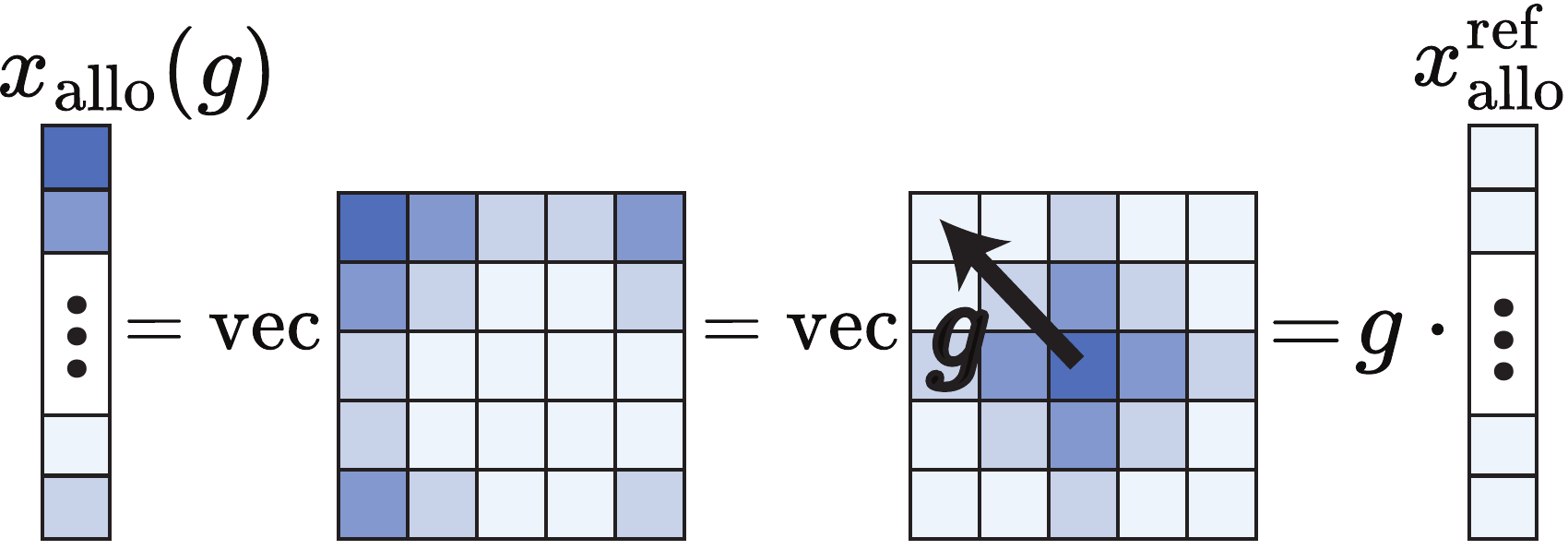}
    \caption{
    \textbf{Firing rates.}
    For the group $G=C_5^2$ of 2D discrete translations, with $|G|=25$ neurons in each population.
    The regular action simply cyclically permutes, vertically and horizontally, the entries of the reference activity vectors of firing rates $x_{\mathrm{allo}}^{\mathrm{ref}}$ and $x_{\mathrm{ego}}^{\mathrm{ref}}$. 
    }
    \vspace{-0.1cm}
    \label{fig:population-code}
\end{wrapfigure}

We restrict our attention to finite groups and, for analytic simplicity, assume that each population contains $|G|$ neurons, where $|G|$ denotes the number of elements in $G$.
%
Let $x_{\mathrm{allo}}(g) \in \mathbb{R}^{|G|}$ denote the firing rates of the allocentric population when the animal is at position $g$. 
Similarly, let $x_{\mathrm{ego}}(g) \in \mathbb{R}^{|G|}$ represent the firing rates of the egocentric population when the animal makes movement $g$.
Rather than assigning unrelated firing patterns to each group element, we assume that these firing rates are generated from reference activity patterns $x_{\mathrm{allo}}^{\mathrm{ref}}, x_{\mathrm{ego}}^{\mathrm{ref}} \in \mathbb{R}^{|G|}$.
%
Concretely, for each $g \in G$, we define
\begin{equation}
    x_{\mathrm{allo}}(g) \coloneqq g \cdot x_{\mathrm{allo}}^{\mathrm{ref}},\quad
    x_{\mathrm{ego}}(g) \coloneqq g \cdot x_{\mathrm{ego}}^{\mathrm{ref}},
\end{equation}
where $\cdot$ denotes the regular action of $G$, which permutes a vector's components according to multiplication by $g$, as illustrated in \cref{fig:population-code}.
This construction captures how localized firing fields are distributed across the space represented by an allocentric cell population, such as for head-direction or place cells \citep{taube1990heada,okeefe1971hippocampus}.
However, it idealizes tuning maps as group-transformed copies of a common profile, omitting biological variation in shape \citep{muller1987spatial,schaeffer2022no} and magnitude-dependent gain modulation \citep{kropff2015speed,spalla2022angular}.
We revisit these modeling choices in \cref{sec:discussion} and discuss how they might be relaxed.

\vspace{-5pt}
\paragraph{Sequential group composition (SGC).}
We can now state the algebraic abstraction of path integration studied in this work.
Given a finite group $G$, we cast path integration as \emph{sequential group composition}: from an initial allocentric activity pattern $x_{\mathrm{allo}}(g_0)$ encoding the initial state and a stream of egocentric activity patterns $x_{\mathrm{ego}}(g_1),\ldots,x_{\mathrm{ego}}(g_T)$ encoding successive updates, path integration amounts to tracking the allocentric activity pattern corresponding to the cumulative state,
\begin{equation}
    \left(
    x_{\mathrm{allo}}(g_0);
    x_{\mathrm{ego}}(g_1),
    \ldots,
    x_{\mathrm{ego}}(g_T)
    \right)
    \longmapsto
    x_{\mathrm{allo}}(g_0g_1 \cdots g_T).
\end{equation}
The group $G$ determines how states and updates compose, while the reference activity patterns $x_{\mathrm{allo}}^{\mathrm{ref}}$ and $x_{\mathrm{ego}}^{\mathrm{ref}}$ determine how the group elements are represented in the neural activity of two populations.

\section{An Efficient Recurrent Neural Network that performs SGC}
\label{sec:model}

\begin{wrapfigure}{r}{0.45\textwidth} 
    \centering
    \vspace{-.5cm}
    \includegraphics[width=0.9\linewidth]{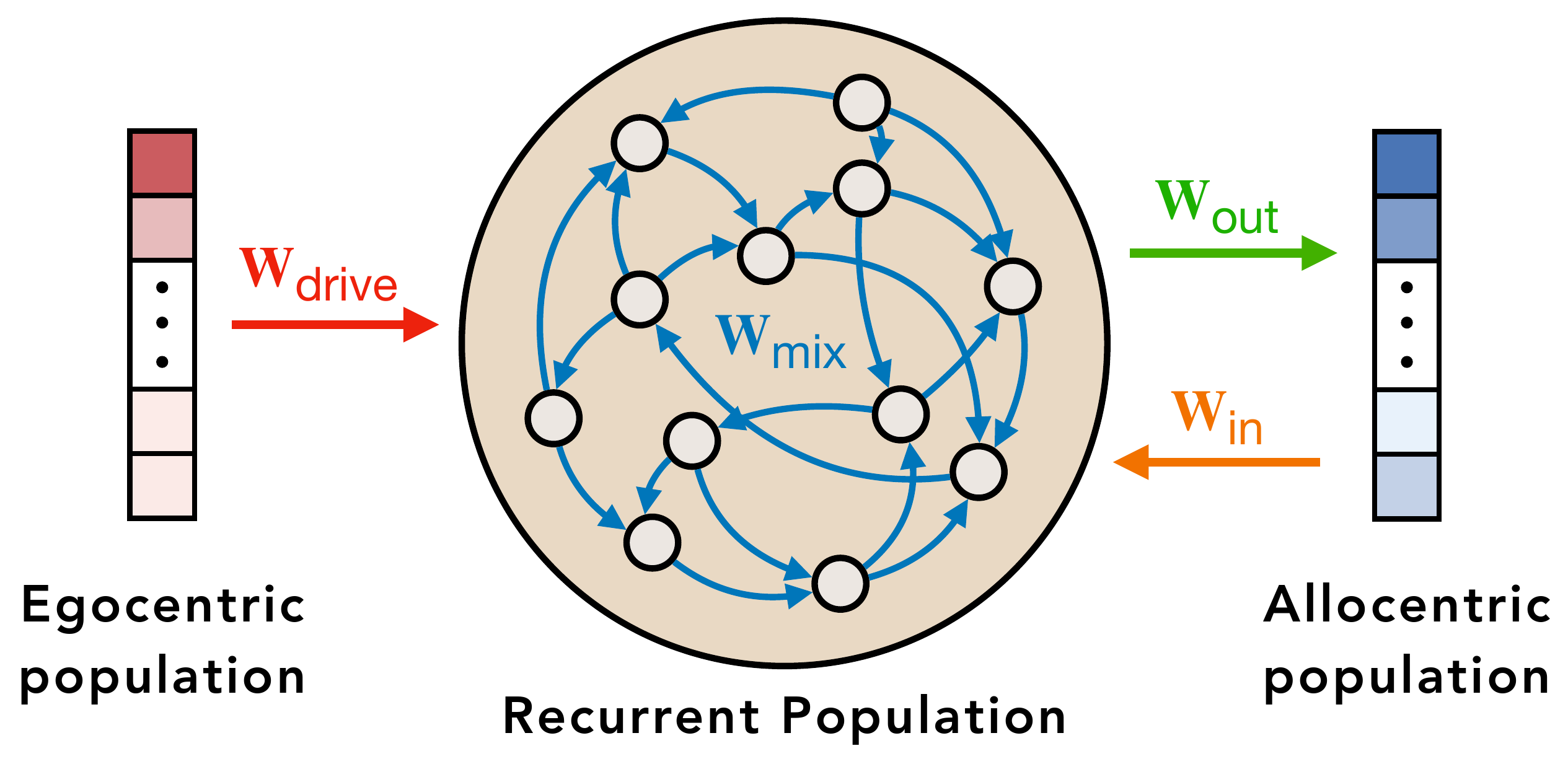}
    \caption{\textbf{RNN model.}
        We study the RNN model depicted here and described in Eq.~\ref{eq:rnn}.
        An initial allocentric state and a stream of egocentric updates drive a recurrent population, whose activity can be decoded to track the cumulative allocentric state.
    }
    \vspace{-1.4cm}
    \label{fig:rnn}
\end{wrapfigure}

In this section, we seek a recurrent neural network (RNN) that can perform sequential group composition, using as few hidden neurons as possible. 
We consider an RNN given by the update equations
\begin{equation}
    \begin{aligned}
        \label{eq:rnn}
        h^{(1)} &= \sigma\!\big({\color{rnnOrange}\mathbf{W}_{\text{in}}}\, x_{\mathrm{allo}}(g_0) + {\color{rnnRed}\mathbf{W}_{\text{drive}}}\,x_{\mathrm{ego}}(g_1)\big),\\
        h^{(t)} &= \sigma\!\big({\color{rnnBlue}\mathbf{W}_{\text{mix}}}\,h^{(t-1)} + {\color{rnnRed}\mathbf{W}_{\text{drive}}}\, x_{\mathrm{ego}}(g_t)\big),\\
        y^{(t)} &= {\color{rnnGreen}\mathbf{W}_{\text{out}}}\,h^{(t)},
    \end{aligned}
\end{equation}
where $\sigma(z)=\left(\max\{0,z\}\right)^2$ is applied elementwise.
The matrix ${\color{rnnOrange}\mathbf{W}_{\text{in}}} \in \mathbb{R}^{H \times |G|}$ initializes the hidden state, ${\color{rnnRed}\mathbf{W}_{\text{drive}}} \in \mathbb{R}^{H \times |G|}$ embeds self-motion updates, ${\color{rnnBlue}\mathbf{W}_{\text{mix}}}\in\mathbb{R}^{H\times H}$ defines the recurrence, and ${\color{rnnGreen}\mathbf{W}_{\text{out}}}\in\mathbb{R}^{|G|\times H}$ decodes the allocentric state.
$H$ denotes the number of recurrent neurons.
%
%
Using the following two ideas, we can construct an explicit family of parameters that can perform SGC in an interpretable and optimal manner:

\emph{1. The group Fourier transform.}
The Fourier transform decomposes a signal into elementary patterns adapted to the symmetries of the space on which it is defined.
For example, signals on a circle decompose into sine and cosine waves, or equivalently the harmonics of a cyclic group.
The same principle extends to arbitrary finite groups: the elementary symmetry modes are given by the group's \emph{irreducible representations}, or irreps.
We denote the set of irreps of a finite group $G$ by $\irr{G}$ and the dimension of an irrep $\rho\in\irr{G}$ by $n_\rho$.
For a signal $x\in\mathbb{C}^{|G|}$, its Fourier coefficient at $\rho$ is
\begin{equation}
    \label{eq:fouriernc_main}
    \widehat{x}[\rho]
    =
    \sum_{g\in G}
    \rho(g)^\dagger x[g]
    \in
    \mathbb{C}^{n_\rho\times n_\rho}, \qquad 
    \text{where } \rho(g) \in \mathbb{C}^{n_\rho\times n_\rho}.
\end{equation}
This is the group-theoretic generalization of the classical discrete Fourier transform, recovered when $G$ is cyclic.
The coefficients $\widehat{x}[\rho]$ describe the contribution of each symmetry mode to the signal.
See \cref{app:intro-group-theory} for a short primer on representation theory and the group Fourier transform.

\emph{2. Associativity.}
Group composition is associative, which implies the SGC task can be carried out recursively.
Rather than directly computing the full product $g_0g_1\cdots g_T$, an RNN can maintain a representation of the partial product $g_0g_1\cdots g_{t-1}$ and update it with the next input $g_t$.
Thus, each step composes a representation of the current allocentric state with the new egocentric update.

Leveraging the group Fourier transform and associativity, we analytically construct an RNN that can perform SGC exactly.
The Fourier transform decomposes the allocentric state and egocentric update into irrep-aligned modes, where composition reduces to matrix multiplication.
%
Our construction assigns hidden neurons to these modes and uses the nonlinearity to carry out the products recursively.
The resulting RNN exactly tracks the activity pattern of the cumulative group element:

\begin{theorem}
\label{thm:explicit-rnn-construction}
    Let $G$ be finite, let $\mathcal{S} = \{\rho \in \mathcal{I}(G) \colon \widehat{x}_{\mathrm{allo}}^{\mathrm{ref}}[\rho] \neq 0 \}$, and suppose $\widehat{x}_{\mathrm{ego}}^{\mathrm{ref}}[\rho] \in \mathbb{C}^{n_\rho \times n_\rho}$ is invertible for all $\rho \in \mathcal{S}$. 
    Choose integers $q_\rho\geq 3$ for each $\rho\in\mathcal{S}$, and construct an RNN of the form \cref{eq:rnn} with hidden width $H = 4 \sum_{\rho \in \mathcal{S}} q_\rho \, n_\rho^3$.
    Index its hidden neurons by tuples $i=(\rho,\epsilon_1,\epsilon_2,\delta,k_0,k_1,k_2)$, where $\epsilon_1,\epsilon_2\in\{\pm1\}$, $\delta\in [q_\rho]$, and $k_0,k_1,k_2\in[n_\rho]$.
    Define ${\color{rnnOrange}\mathbf{W}_{\mathrm{in}}},{\color{rnnRed}\mathbf{W}_{\mathrm{drive}}}$ and ${\color{rnnGreen}\mathbf{W}_{\mathrm{out}}}$ with rows and columns respectively given by the vectors ${\color{rnnOrange}u_i}, {\color{rnnRed}v_i},{\color{rnnGreen}w_i} \in \mathbb{R}^{|G|}$ with elements:
    \begin{align}
        {\color{rnnOrange}u_i}[g] &= \epsilon_1 A \rel \left( e^{\mathfrak{i}\pi\delta /q_{\rho}}\rho(g)[k_2, k_0]\right),\\
        {\color{rnnRed}v_i}[g] &=   \epsilon_1  \epsilon_2 A\rel \left( e^{\mathfrak{i}\pi \delta / q_{\rho}}\left( \rho(g)\widehat{x}_{\mathrm{ego}}^{\mathrm{ref}}[\rho]^{-\dagger} \right)[k_1, k_2] \right),\\
        {\color{rnnGreen}w_i}[g] &= \epsilon_2 A \rel \left(e^{\mathfrak{i} 2\pi\delta / q_{\rho}}\rho(g)[k_1,k_0]\right),
    \end{align}
    where $A = \sqrt[3]{n_\rho/(q_\rho|G|)}$ and $\mathfrak{i} = \sqrt{-1}$ is the imaginary unit.
    Define ${\color{rnnBlue}\mathbf{W}_{\mathrm{mix}}}
    =
    {\color{rnnOrange}\mathbf{W}_{\mathrm{in}}}
    {\color{rnnGreen}\mathbf{W}_{\mathrm{out}}}$.
    With these parameters the RNN from \cref{eq:rnn} can perform SGC exactly.
\end{theorem}

See \cref{app:rnn-proof} for a proof of \cref{thm:explicit-rnn-construction} and intuition on the 7-tuple indexing of hidden neurons.
This theorem builds directly on the Fourier-based constructions of \citet{kunin2025alternating,marchetti2026sequential}, extending them to handle distinct allocentric and egocentric population codes.

\begin{wrapfigure}{r}{0.45\textwidth}
    \centering
    \vspace{-0.5cm}
    \includegraphics[width=\linewidth]{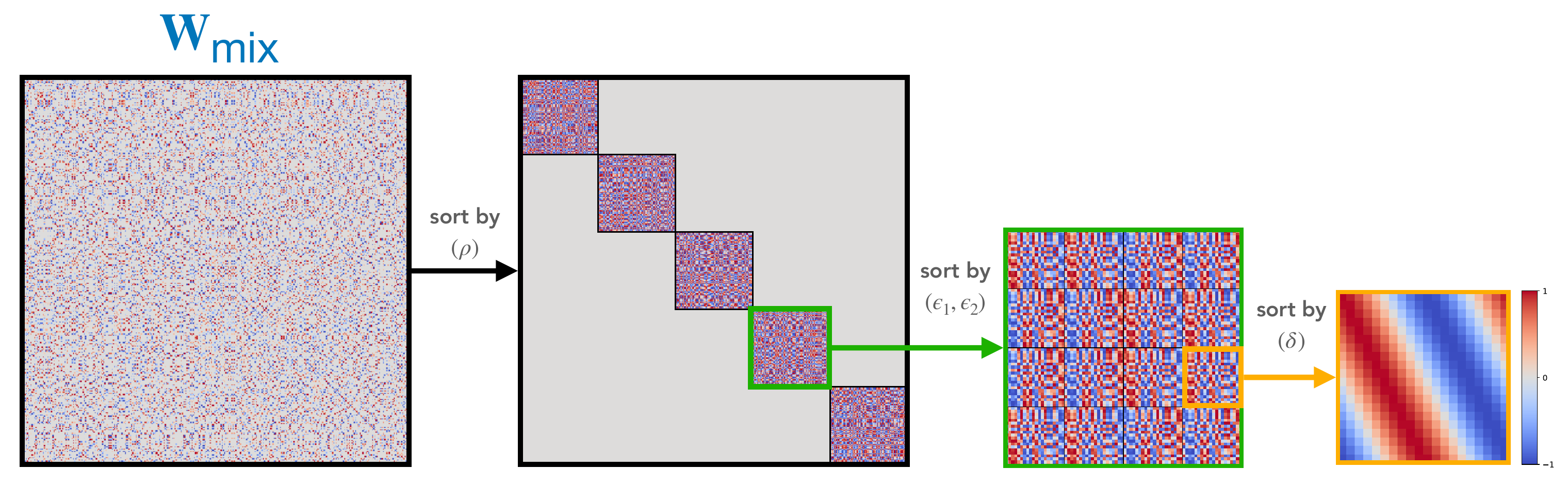}
    \caption{\textbf{A universal recurrent motif.}
    Grouping neurons by conjugate-irrep class $\{\rho,\overline{\rho}\}$ reveals a block-diagonal structure in ${\color{rnnBlue}\mathbf{W}_{\mathrm{mix}}}$.
    Ordering neurons within a block by sign $\epsilon_1,\epsilon_2$ and phase $\delta$ exposes a near-circulant cosine motif.
    Only block dimensions and multiplicities depend on the group.
    Here we visualize this motif for a group with 1D irreps.
    }
    \label{fig:wmix-modularity}
\end{wrapfigure}

\paragraph{Irrep-modular organization.}
The construction in \cref{thm:explicit-rnn-construction} is organized by the irreducible representations of the navigation group.
Each hidden neuron receives allocentric and egocentric inputs through features associated with a single irrep and contributes to the output through that same irrep.
Thus, ${\color{rnnOrange}\mathbf{W}_{\mathrm{in}}}$ and ${\color{rnnRed}\mathbf{W}_{\mathrm{drive}}}$ act as group-specific Fourier encoders, while ${\color{rnnGreen}\mathbf{W}_{\mathrm{out}}}$ decodes these features back into the original population code.
Furthermore, because of the orthogonality of inequivalent irreps, ${\color{rnnBlue}\mathbf{W}_{\mathrm{mix}}}
=
{\color{rnnOrange}\mathbf{W}_{\mathrm{in}}}
{\color{rnnGreen}\mathbf{W}_{\mathrm{out}}}$ has recurrent connectivity restricted to neurons associated with the same irrep or its complex conjugate.
Specifically, if hidden neurons $i$ and $j$ are associated with irreps $\rho_i$ and $\rho_j$, respectively, then
\begin{equation}
    \label{eq:wmix-block-diagonal}
    {\color{rnnBlue}\mathbf{W}_{\mathrm{mix}}}[i,j]=0
    \qquad\text{whenever}\qquad
    \rho_j\notin\{\rho_i,\overline{\rho_i}\}.
\end{equation}
After grouping complex-conjugate pairs, ${\color{rnnBlue}\mathbf{W}_{\mathrm{mix}}}$ is block diagonal across irreps, with sparse, near-circulant connectivity within each block governed by a phase-dependent cosine kernel, as shown in \cref{fig:wmix-modularity}.
We derive its exact form in \cref{cor:w-mix-structure} and discuss how the resulting recurrent dynamics relate to continuous attractor networks in \cref{app:attracting-dynamics}.
Notably, apart from group-dependent dimensions and multiplicities, this recurrent motif is \emph{universal} for all groups.
%


\paragraph{Why this solution?}
At first glance, the construction in \cref{thm:explicit-rnn-construction} may appear highly engineered for analytic tractability, but in fact its structure is very natural from two complementary perspectives.

\emph{1. Task-driven perspective.} 
A similar irrep-modular organization emerges when the RNN is optimized to perform SGC.
Rather than hand designing the RNN parameters, we could instead initialize them randomly and optimize them to minimize a reconstruction loss over sampled SGC trajectories.
Prior work has shown that networks trained in this way by gradient descent converge to closely related Fourier-aligned solutions, with irrep modules emerging sequentially over the course of learning \citep{chughtai2023toy,kunin2025alternating,marchetti2026sequential}.
%

\emph{2. Normative perspective.} 
Our construction is highly neuron-efficient.
The SGC task admits many possible exact RNN solutions that need not exploit the irreducible representations of the group.
For example, a circuit could represent the full regular representation and directly implement the action of each group element.
However, this construction would require $O(|G|^2)$ neurons.
By exploiting the irreducible representations, our construction uses $O(|G|)$ neurons for the navigation groups we consider, achieving optimal scaling in the number of neurons.
See \cref{app:optimal-width} for a derivation.

Taken together, these perspectives suggest that the solution is not merely analytically convenient: it is mechanistically explicit, naturally learned, and asymptotically optimal in the hidden width.
We now apply this construction to angular, planar, and volumetric path integration, connecting it to neural recordings in flies, rodents, and bats.

\section{Explaining Sinusoidal Tuning in Angular Path Integration}
\label{sec:head-direction}

The head-direction circuit in the central complex of \emph{Drosophila} performs angular path integration, updating an allocentric heading estimate from self-motion cues even in darkness \citep{seelig2015neural}.
EPG neurons encode heading as a localized activity bump in the ellipsoid body.
PEN neurons receive angular-velocity input in the noduli and provide shifted feedback that moves the EPG bump as the fly turns \citep{green2017neural,turner2017angular}.
$\Delta7$ neurons span the protocerebral bridge, provide stabilizing inhibitory feedback, and form a hub for distributing heading information to downstream neurons \citep{turner2020neuroanatomical,hulse2021connectome}.

One particularly interesting observation is that EPG inputs to $\Delta7$ neurons follow approximately sinusoidal profiles \citep{hulse2021connectome,lyu2022building}.
Why should these inputs take this form?
The commonly held understanding is that this connectivity reformats the EPG bump into a code needed for downstream vector computations in the fan-shaped body \citep{maimon2026functional}.

Our construction offers a complementary interpretation: angular path integration is composition over $\mathrm{SO}(2)$, the group of all 2D rotations, and $\Delta 7$ neurons encode the first irrep of this group.
In our framework, we can approximate $\mathrm{SO}(2)$ with the cyclic group $G=C_n$, whose irreps are sine and cosine waves.
Retaining the fundamental harmonic and its conjugate yields shifted sinusoidal input weights resembling EPG-to-$\Delta7$ connectivity.
This mode captures the broad structure and location of the EPG bump, preserving heading information even though exact linear reconstruction requires higher harmonics.
Downstream computations may therefore benefit from a compact representation already suited to angular path integration itself.
See \cref{app:head-direction} for further discussion.

\section{Explaining Grid-Cell Phenomenology in 2D Navigation}
\label{sec:grid-cell-phenomenology}

%
Since their discovery, a growing body of evidence has established that grid cells in the medial entorhinal cortex (MEC) subserve path integration in 2D space \citep{gil2018impaired}. 
This has shifted attention from \emph{what} grid cells do to \emph{why} the grid-cell code has its particular structure \citep{dorrell2026if}.
Grid cells exhibit striking phenomena: cells fire on hexagonal spatial lattices, cells cluster into modules that span distinct spatial scales, cells in the same module share tuning curves up to a translation, some cells are conjunctively tuned to position and heading, and population activity within a module traces a low-dimensional toroidal manifold \citep{hafting2005microstructure,sargolini2006conjunctive,stensola2012entorhinal,gardner2022toroidal}.
Here, we show how these phenomena can emerge from our construction specialized for 2D navigation.

\begin{wrapfigure}{l}{0.45\textwidth}
    \centering
    \vspace{-0.5cm}
    \includegraphics[width=\linewidth]{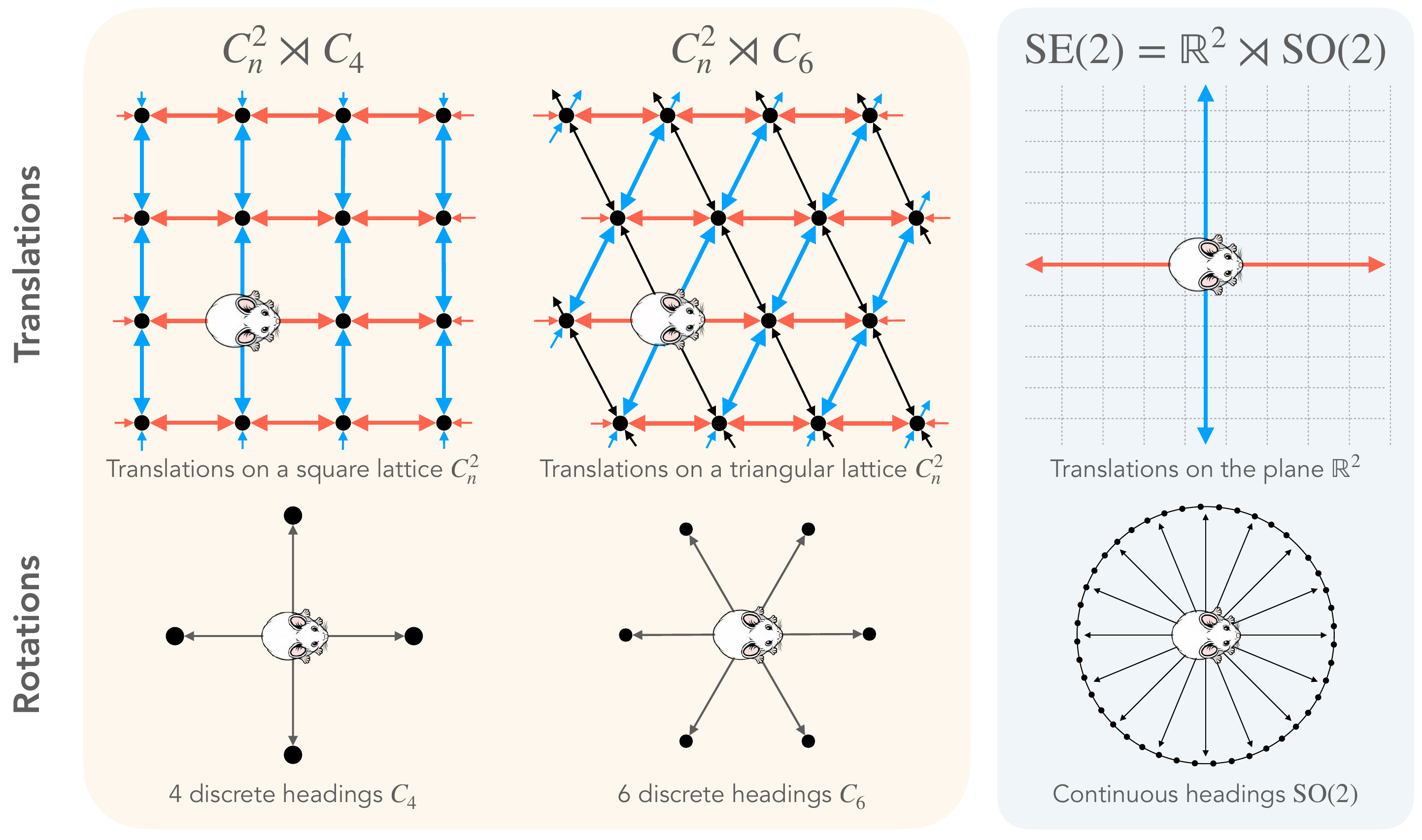}
    \caption{
        \textbf{Semidirect product groups.}
        Motion in two-dimensional space combines translations with rotations, where the effect of a translation depends on the current heading.
        This structure is captured by a semidirect product of the translation and rotation groups.
        On square and triangular lattices this gives $C_n^2\rtimes C_4$ and $C_n^2\rtimes C_6$, respectively.
        In continuous space it gives the special Euclidean group $\mathrm{SE}(2)=\mathbb{R}^2\rtimes\mathrm{SO}(2)$.
    }
    \label{fig:planar-navigation-groups}
\end{wrapfigure}

\paragraph{Planar navigation group.}
For 2D navigation, a natural choice for the navigation group would be $C_n^2$, discussed in \cref{sec:task}, which describes translations on a periodic lattice.
However, translations alone cannot capture how movement in 2D space depends on heading direction: moving forward while facing east produces a different displacement than moving forward while facing north.
We therefore model two-dimensional path integration with the semidirect product group $G = C_n^2 \rtimes C_m$, where $C_n^2$ represents translations, $C_m$ represents heading, and the semidirect product $\rtimes$ captures how headings act on translations through the composition rule
\begin{equation}
    (\tau_1,\theta_1)\cdot(\tau_2,\theta_2)
    =
    \bigl(\tau_1+R^{\theta_1}\tau_2,\,[\theta_1+\theta_2]_m\bigr).
\end{equation}
Here $R$ is a rotation associated with $C_m$, and $[\cdot]_m$ denotes modulo $m$.
While $n$ can be any natural number determining the lattice resolution, $m$ is restricted to $m\in\{2,3,4,6\}$ such that $R$ preserves the lattice.
%
This group is the finite analogue of $\mathrm{SE}(2)=\mathbb{R}^2\rtimes \mathrm{SO}(2)$, the continuous group of 2D rigid motions, as illustrated in \cref{fig:planar-navigation-groups}.
%
%
In this work, we will use a triangular lattice with $m\in\{3,6\}$.

\paragraph{Why a triangular lattice.}
Two normative criteria motivate our choice of a triangular lattice when considering discretizations of $\mathrm{SE}(2)$.
First, minimizing the total number of neurons in our construction favors smaller $m$: generic spatial irreps have dimension $m$, and each requires $O(m^3)$ neurons (\cref{app:semidirect,app:rnn-proof}).
With only two opposite headings, forward steps and turns restrict movement to a single axis, making $m=3$ the smallest choice that supports navigation throughout the plane.
Second, maximizing angular resolution favors $m=6$, the largest lattice-preserving choice.
These criteria parallel earlier efficient-coding accounts that derive triangular arrangements of grid fields by minimizing neuron number \citep{wei2015principle} or maximizing spatial resolution \citep{mathis2015probable}.
More broadly, triangular sampling minimizes sampling density among lattice schemes for a fixed circular bandwidth \citep{mersereau1979processing}, while regular hexagonal tilings minimize average perimeter at fixed cell area \citep{hales2001honeycomb}.
See \cref{app:SE2-grid} for further details on these normative arguments.

\begin{figure}[H]
    \centering
    \vspace{-0.25cm}
    \includegraphics[width=\linewidth]{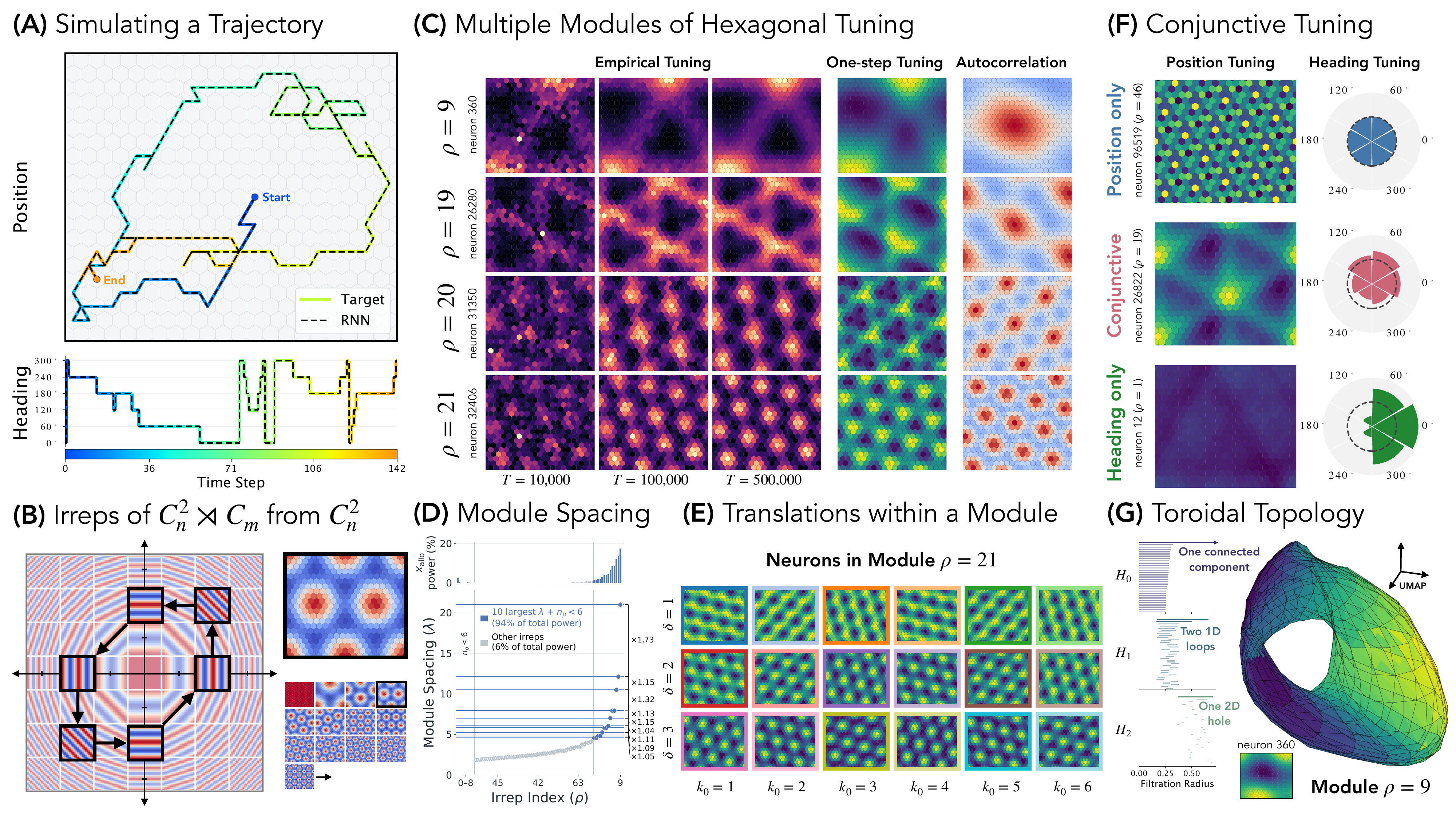}
    \vspace{-0.5cm}
    \caption{\textbf{Grid-cell phenomenology from group structure.}
    Our RNN constructed for $G=C_n^2\rtimes C_6$ captures key features of grid-cell phenomenology.
    \textbf{(A)} It tracks position (top) and heading (bottom) along a simulated trajectory over long sequence lengths.
    \textbf{(B)} Hexagonal firing patterns reflect the geometry of the irreps of $C_n^2\rtimes C_6$, which are built from Fourier modes of $C_n^2$ related by $C_6$ rotations.
    %
    \textbf{(C)} As trajectory length increases, empirical spatial tuning converges toward directly computable one-step transition averages.
    Different irreps (rows) exhibit distinct spatial scales.
    %
    %
    \textbf{(D)} Modules at the ten largest spacings and irreps with $n_\rho<6$ together account for $94\%$ of the power in $x_{\mathrm{allo}}$ (blue).
    Brackets show adjacent module spacing ratios.
    \textbf{(E)} Neurons within an irrep module share spatial scale and lattice orientation but differ in spatial offset, as illustrated for $\rho=21$.
    \textbf{(F)} Spatial tuning (left) and heading-tuning curves (right) show three classes of cells: those selective for position alone (top), both position and heading (middle), or heading alone (bottom).
    %
    \textbf{(G)} A UMAP embedding visualizes population activity within an irrep module (right), while persistent homology provides evidence of toroidal topology (left).
    See \cref{app:experiment-planar} for additional experimental details.
    }
    \vspace{-0.5cm}
    \label{fig:grid-cell-phenomenology}
\end{figure}

\clearpage
\paragraph{Simulating a random walk.}
With the navigation group $G=C_n^2\rtimes C_m$, we can now place our RNN in a simulated arena and study its activity in the same way an experimental neuroscientist would analyze neural recordings from a navigating animal.
We set $m=6$, corresponding to a triangular lattice, and $n=21$, which sets the resolution.
We choose $x_{\mathrm{allo}}^{\mathrm{ref}}$ as a localized Gaussian bump, whose orbit under the group produces tuning resembling that of place cells across the arena.
We choose $x_{\mathrm{ego}}^{\mathrm{ref}}$ as a generic reference population code with support across the same irreps as $x_{\mathrm{allo}}^{\mathrm{ref}}$.
%
We generate a random walk by repeatedly sampling and composing local egocentric movements from a small subset of translations and rotations $\mathcal{M}\subseteq G$, as shown in \cref{fig:grid-cell-phenomenology}.
With $G$, $x_{\mathrm{allo}}^{\mathrm{ref}}$, and $x_{\mathrm{ego}}^{\mathrm{ref}}$, we instantiate the exact RNN construction of \cref{thm:explicit-rnn-construction}.
%
Along the trajectory, we track the RNN's predicted allocentric state and record the activity of its recurrent neurons.
This allows us both to verify accurate path integration and to ask whether the resulting neural activity exhibits the characteristics of grid cells.
This simulated-experiment approach follows prior task-driven RNN studies of path integration \citep{banino2018vector,cueva2018emergence,sorscher2023unified,schaeffer2023self}, and when possible we use similar hyperparameter choices. 
See \cref{app:experiment-planar} for details.

\paragraph{Single-cell tuning.}
In spatial neuroscience, neurons such as place cells, grid cells, and head-direction cells are characterized by their \emph{tuning curves}: average firing rate as a function of a spatial variable \citep{moser2017spatial}.
We can analyze the recurrent neurons in our model in the same way.
For neuron $i$, we define its tuning curve $r_i(g)$ as its average activity when the allocentric state is $g\in G$, estimated over repeated visits to that state along the simulated trajectory.
For sufficiently long trajectories, these empirical averages converge to one-step transition averages that can be computed directly (see \cref{app:tuning-curves}).
For planar navigation, because $g\in C_n^2\rtimes C_m$ specifies both position and heading, positional tuning is obtained by averaging $r_i(g)$ over heading, while heading tuning is obtained by averaging over position.
These tuning curves inherit the structure of each neuron's associated irrep of $G$, giving rise to characteristics of grid-cell phenomenology, as shown in \cref{fig:grid-cell-phenomenology}.

\clearpage
\begin{enumerate}[itemsep=1pt, topsep=2pt, leftmargin=*]
\item \emph{Hexagonal spatial tuning.}
Grid cells have positional tuning curves arranged on an approximately hexagonal lattice \citep{hafting2005microstructure}.
For $C_n^2\rtimes C_m$, the irreps are built from Fourier modes of $C_n^2$ related by rotations in $C_m$, producing superpositions of rotated spatial waves (\cref{app:semidirect}).
%
Hexagonal tuning arises in our model from the combination of a triangular lattice and the irrep structure of our circuit (\cref{fig:grid-cell-phenomenology}B).
The triangular lattice alone is \emph{not sufficient}: the same SGC task admits other RNN solutions that lack hexagonal tuning.
Prior group-theoretic models of grid cells likewise obtain hexagonal tuning through either explicit loss terms or efficient packing arguments favoring triangular over square lattices \citep{gao2018learning,gao2021path,dorrell2023actionable}.
 
\item \emph{Multiple modules with distinct spatial scales.}
The entorhinal grid code contains discrete modules with different characteristic spatial scales \citep{stensola2012entorhinal}.
In our construction, different irreps correspond to different spatial frequencies and therefore different spatial scales.
Which modules are expressed is determined by the Fourier content of $x_{\mathrm{allo}}^{\mathrm{ref}}$.
For the reference code used here, modules at the top ten largest distinct spacings and irreps with $n_\rho<6$ together account for $94\%$ of its power (\cref{fig:grid-cell-phenomenology}D).
The spacing ratios are independent of $n$ and average $1.403$ among the four largest scales, close to experimental estimates (\cref{app:SE2-grid}).
The block-diagonal recurrent connectivity across irreps keeps these modules dynamically distinct.
This separation of the recurrent dynamics parallels the anatomical clustering of modules in MEC \citep{gu2018map}.

\item \emph{Translated tuning curves within a module.}
Grid cells within a module share spatial scale and lattice orientation while differing primarily in spatial phase \citep{hafting2005microstructure,yoon2013specific}.
The same structure appears in our RNN: neurons associated with a common irrep share the same hexagonal tuning pattern in spacing and orientation, while the phase parameters of the construction translate that pattern across the arena.
A single irrep therefore gives rise to a module of neurons with matched lattice geometry but different spatial offsets, as illustrated in \cref{fig:grid-cell-phenomenology}E.
 
\item \emph{Conjunctive position--heading tuning.}
Many medial entorhinal neurons are jointly selective for position and heading direction (e.g., \cite{sargolini2006conjunctive,gerlei2020grid}).
This dependence appears naturally in the full tuning curve $r_i(g)$.
Because the irreps of the non-Abelian group $C_n^2\rtimes C_m$ jointly encode translation and rotation, a neuron's response to position can depend on heading, as illustrated in \cref{fig:grid-cell-phenomenology}F.
Conjunctive position--heading tuning therefore emerges directly from the coupled representation of position and orientation in the planar navigation group.

\item \emph{Toroidal population topology.}
The same irrep structure that organizes single-cell tuning also shapes the joint activity of the population.
Within a grid-cell module, population activity traces a low-dimensional toroidal manifold as the animal moves through space \citep{gardner2022toroidal}.
In our construction, neurons within an irrep module differ in spatial phase while sharing the same underlying periodic structure.
As position varies over the two periodic coordinates of $C_n^2$, their joint activity traces a two-dimensional periodic orbit that approaches a torus, $\mathbb{T}^2$, in the continuous limit.
This topology is illustrated in \cref{fig:grid-cell-phenomenology}G and confirmed with persistent homology.
\end{enumerate}




\section{Predictions for the Grid-Cell Code in 3D Navigation}
\label{sec:3d-navigation}

\begin{wrapfigure}{r}{0.45\textwidth}
    \centering
    \vspace{-8mm}
\includegraphics[width=\linewidth]{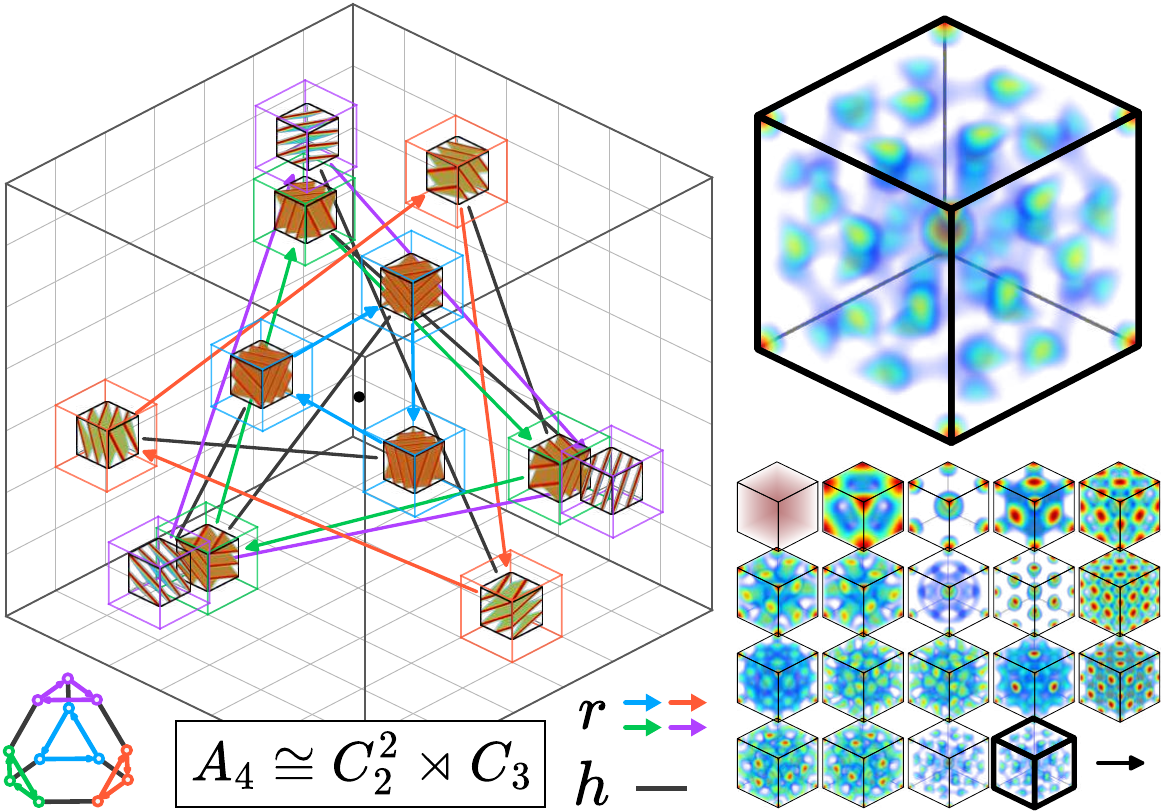}
    \caption{\textbf{Irrep of $C_n^3 \rtimes A_4$.}
    An $A_4$-orbit of 3D plane waves generated by rotation $r \in C_3$ and half turn $h \in C_2^2$, with Cayley graph as reference (left) gives a 3D spatial pattern through superposition (top right). Different orbits yield distinct patterns (bottom right). See \cref{app:semidirect} for mathematical details.}
    \vspace{-6mm}
    \label{fig:3d-irreps}
\end{wrapfigure}
The grid-cell code for 3D navigation remains substantially less understood than in two dimensions.
Early theories based on efficient coding predicted that 3D grid fields would form regular close-packed lattices \citep{wei2015principle,mathis2015probable}.
%
Experimental findings have instead revealed a complex picture.
In rats exploring a volumetric lattice, grid cells exhibit stable 3D firing fields, but these fields are larger, sparser, and more irregularly arranged than in two dimensions \citep{grieves2021irregular}.
Recordings from freely flying bats similarly found multifield neurons with characteristic local spacing but no global 3D lattice \citep{ginosar2021locally}.
Recently, large-scale recordings from freely flying bats found that co-modular grid-cell populations retain a 2D toroidal organization during 3D navigation, with activity aligned to approximately planar flight trajectories \citep{qi2026two}.
Together, these findings suggest that the grid-cell code remains highly structured in 3D navigation despite the absence of a fixed global 3D lattice of firing fields.
This raises a natural question: what determines the spatial organization of these fields?
Our framework predicts it should reflect the symmetries of 3D space.

Volumetric navigation is associated with the rigid motion group $\mathrm{SE}(3)=\mathbb{R}^3\rtimes\mathrm{SO}(3)$.
We consider finite analogues $C_n^3\rtimes A_4$ and $C_n^3\rtimes S_4$, which couple discrete translations to the rotational symmetries of the tetrahedron and octahedron, respectively.
As in two dimensions, the structure of each irrep is built from an orbit of plane waves under the rotation group.
Superposing these waves produces spatial patterns whose geometry depends on their wavevectors, amplitudes, and phases, as shown in \cref{fig:3d-irreps}.
Our framework predicts that the grid-cell code should reflect these patterns.
While some superpositions produce lattice-like patterns, others yield more irregular firing fields resembling those observed in rats and bats \citep{grieves2021irregular,ginosar2021locally}.
Whether this construction can also capture the 2D toroidal population topology
observed in bats remains open \citep{qi2026two}.
Nevertheless, it provides a concrete mathematical target for experimental analysis: spatial tuning of 3D grid cells is organized around the irreducible representations of finite analogues of $\mathrm{SE}(3)$.
In the next section, we introduce a proposal for how to detect this structure in neural activity.

\vspace{-0.1cm}
\section{Discussion}
\label{sec:discussion}
\vspace{-0.1cm}

In this work, we used a \emph{group-theoretic perspective on path integration} to construct an RNN that solves sequential group composition with asymptotically optimal hidden width (\cref{sec:model}), relate its organization to head-direction and grid-cell phenomenology (\cref{sec:head-direction,sec:grid-cell-phenomenology}), and predict properties of the grid-cell code in three-dimensional navigation (\cref{sec:3d-navigation}).
Here we situate our framework among existing theoretical models of path integration, discuss its limitations and extensions, and consider a proposed measure for exploring group-theoretic structure in neural data.


\paragraph{Relationship to existing models.}
Existing models of grid cells and path integration broadly emphasize one of three complementary perspectives: mechanistic, normative, or task-driven.
\emph{Mechanistic models} specify connectivity and dynamics that support path integration and grid-like activity.
For example, continuous attractor networks use recurrent dynamics to maintain stable estimates of heading direction or allocentric position~\citep{fuhs2006spin,burak2009accurate,yoon2013specific,khona2022attractor}.
However, because their connectivity is typically hand-designed, these models do not by themselves explain why a particular circuit should arise or if it is optimal in some way.
\emph{Normative models} explain grid-cell representations as optimal solutions to spatial coding and path integration tasks under biological constraints.
They provide general requirements for path-integrating systems~\citep{issa2012universal}, relate grid-cell codes to algebraic structure~\citep{gao2018learning,dorrell2023actionable,xu2025on,xu2025principle}, and analyze their spatial coding efficiency~\citep{fiete2008grid,mathis2012resolution,sreenivasan2011grid,kymn2024binding}.
These models explain the advantages of certain representations, but often leave their circuit dynamics unspecified.
Our approach is closely related to prior normative models that use group representation theory to derive neural codes supporting navigation \citep{gao2018learning,gao2021path,dorrell2023actionable}.
\emph{Task-driven models} train RNNs on simulated path integration tasks and study when grid-like representations emerge~\citep{banino2018vector,cueva2018emergence,sorscher2023unified,schaeffer2023self,chu2025unfolding,redman2024not,acosta2024global}.
These models link emergent representations to behavioral objectives and create candidate circuits.
However, their learned solutions are often difficult to study analytically, obscuring which features reflect the task versus modeling choices \citep{schaeffer2022no}.
Our model combines aspects of each: it provides an explicit circuit construction (mechanistic), establishes its asymptotically optimal hidden width (normative), and connects its irrep-modular organization to networks found via gradient-based training (task-driven).
By unifying these perspectives, our framework avoids key limitations of each approach in isolation.

\paragraph{Limitations and extensions of our model.}
Our framework has three main limitations, each suggesting a natural direction for future work.
\emph{Continuous navigation.}
Our analysis focuses on finite navigation groups, whereas natural navigation unfolds over continuous transformation groups such as $\mathrm{SO}(2)$, $\mathrm{SE}(2)$ and $\mathrm{SE}(3)$.
For planar navigation, this limitation required us to rely on a triangular lattice to obtain hexagonal tuning, which leaves open how this structure might emerge without imposing a lattice on the task.
One extension is to retain the continuous group while replacing its regular representation with a finite spectral representation supported on selected irreps. 
\emph{Neural heterogeneity and gain modulation.}
We model allocentric tuning maps as group-transformed copies of a shared profile and egocentric self-motion as discrete group elements.
This omits observed heterogeneity in tuning shape and amplitude~\citep{muller1987spatial,schaeffer2022no}, as well as magnitude-dependent gain modulation by speed or angular velocity~\citep{kropff2015speed,spalla2022angular}.
Prior work has shown that heterogeneity can augment neuronal computation \citep{dahmen2026heterogeneity} and be productively related to idealized models \citep{clark2025symmetries,hulse2026hidden}.
Therefore, extending our theory to incorporate these neural phenomena remains an exciting area for future work.
%
\emph{Naturalistic trajectories.}
Our construction solves path integration for any arbitrary sequence of group elements, whereas natural trajectories are structured, nonuniform, and constrained by the animal's body and environment.
Thus, our construction may require greater representational capacity than animals need for path integration.
Indeed, prior work suggests that trajectory statistics can predict the allocation of grid cells to modules \citep{mosheiff2017efficient}.
Thus, training networks on the statistics of empirically observed trajectories (e.g., as in \cite{george2024ratinabox}) could reveal whether fewer irrep modules suffice and how experiential biases reshape neural tuning and connectivity.

\paragraph{Irrep selectivity as an exploratory analysis.}
\label{sec:irrep-selectivity}

Our group-theoretic perspective also suggests a natural way to connect our theory to neural recordings.
Neurons in navigational circuits are commonly identified by their selectivity: head-direction cells by heading, place cells by position, grid cells by periodic spatial location.
Our construction motivates looking for neurons whose neural activity concentrates on irreps of the group describing the navigation task.
This could provide a common language for neural tuning across navigational and potentially conceptual settings.

\begin{wrapfigure}{l}{0.45\textwidth}
    \centering
    \vspace{-4mm}
    \includegraphics[width=\linewidth]{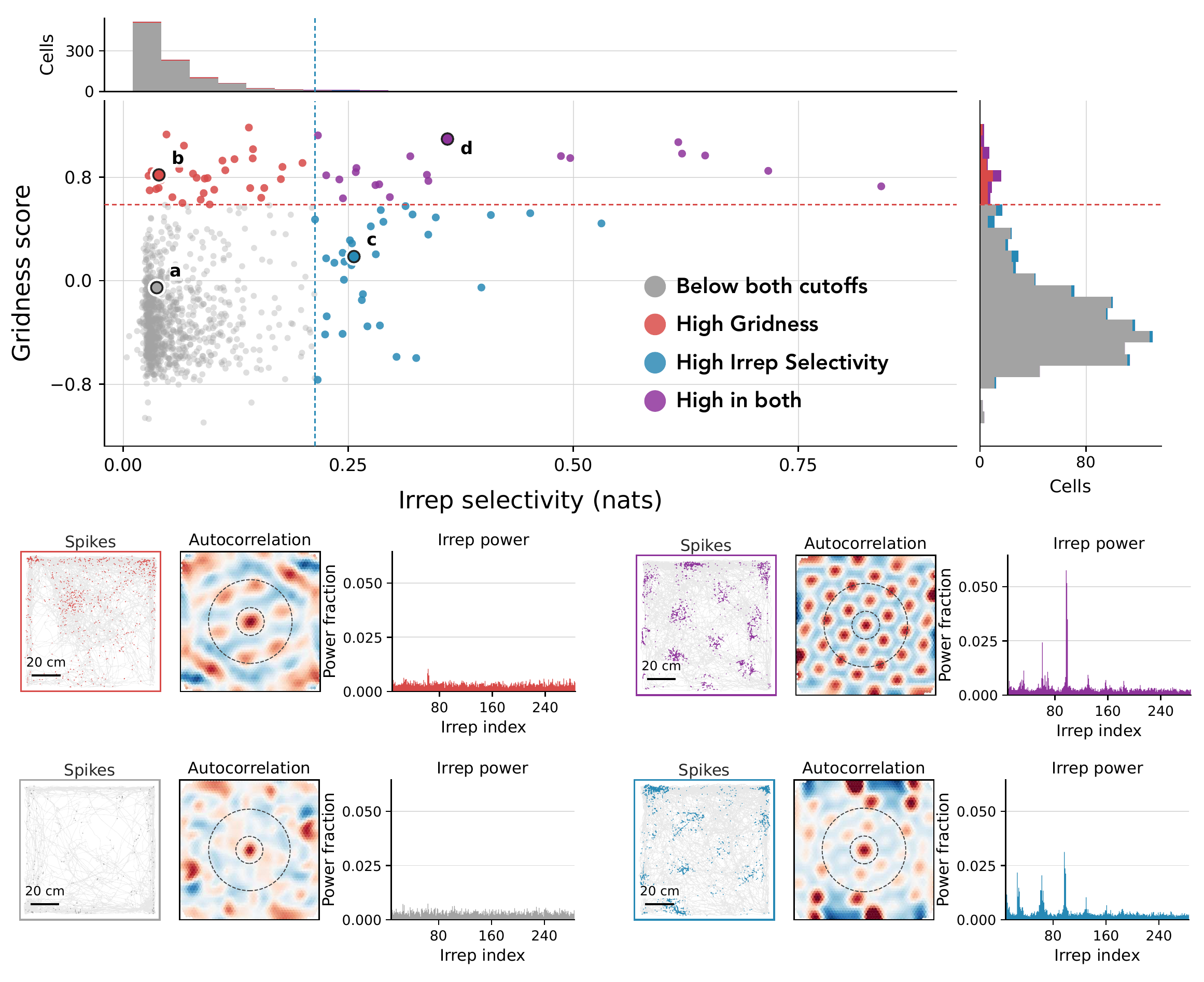}
    \vspace{-6mm}
    \caption{\textbf{Irrep selectivity versus gridness in freely moving MEC recordings.}
        Each point represents one neuron, plotted by its irrep selectivity
        (horizontal axis) and gridness score (vertical axis).
        Dashed lines mark the empirical 95th percentiles across neurons,
        defining descriptive groups: below both cutoffs (grey), high
        gridness only (red), high irrep selectivity only (blue), and
        high in both (purple).
        These cutoffs are not significance thresholds.
        Outlined points (a--d) identify example neurons.
        For each example, we show the trajectory (grey), spike locations
        (color), spatial autocorrelogram, and normalized
        power over the included irreps.
        See \cref{app:experiment-irrep-selectivity} for analysis details
        and limitations.
    }
    \vspace{-6mm}
    \label{fig:irrep-selectivity}
\end{wrapfigure}

To explore this possibility, we propose \emph{irrep selectivity (IS)}.
We treat a neuron's tuning as a signal on a navigation group and use the group Fourier transform to decompose its power across irreps.
Normalizing power over the included irreps gives a probability distribution $p$, from which we define
\begin{equation}
    \mathrm{IS}=H_{\max}-H(p).
\end{equation}
Here $H(p)$ is the entropy and $H_{\max}=\log K$ its maximum over the $K$ included irreps.
The score is high when power concentrates in a few irreps and low when it is broadly distributed.

As an exploratory application, we analyze MEC recordings from freely moving rodents \citep{mallory2021mouse}, mapping position and heading bins to elements of $C_n^2\rtimes C_m$.
Some neurons show grid-like tuning and score highly on both irrep selectivity and gridness, while others score highly on only one measure (\cref{fig:irrep-selectivity}).
These observations suggest that IS captures aspects of spatial organization, but further validation is needed to assess its robustness and clarify its biological interpretation.
Synthetic controls show that bands, single fields, and smooth random maps can also have high IS, while estimates depend on the chosen group, coordinates, retained irreps, and sampling (\cref{app:experiment-irrep-selectivity}).
%
%
Turning our group-theoretic framework into concrete predictions and reliable methods for analyzing neural data remains a promising direction for future work.

\paragraph{Conclusion.}
Overall, our work points toward a general organizing principle for understanding neural navigation.
Path integration is fundamentally a problem of composing transformations, and the algebraic structure of those transformations provides a principled starting point for understanding the neural representations and circuits that support it.
Our construction shows how irreducible representations and the group Fourier transform can support exact path integration over discretizations of space while capturing sinusoidal head-direction connectivity and key features of the grid-cell code.
The same framework yields predictions for spatial tuning in 3D and motivates future methods for relating neural activity to the structure of the space being navigated.



\clearpage
\subsection*{AI use statement}

We used generative AI tools for the following tasks with required disclosure: helping develop theoretical models or conceptual frameworks, assisting with proof writing, implementing methods, and cleaning and reformatting datasets.
We did not use generative AI tools for the following tasks with required disclosure: formulating mathematical claims, providing critical ingredients for proving mathematical claims, proposing or refining hypotheses, designing or providing feedback on research methodology or experiments, supporting qualitative and thematic data analysis, or interpreting results.
The tasks of generating synthetic datasets and assisting with translation are not applicable to this work.
Additionally, we used generative AI tools for the following tasks with recommended disclosure: creating or modifying scientific figures or images, suggesting experimental parameters, creating or editing software code, creating artifacts, summarizing or analyzing existing literature, and drafting parts of the research paper.
We have reviewed all AI-assisted work.
We have reviewed every LLM-generated sentence and performed several rounds of human text editing.
All LLM-generated code was reviewed by at least one researcher.
We take responsibility for the final content of this work, including text, claims, and artifacts produced with the aid of generative AI.




\subsection*{Reproducibility statement}

The code for reproducing all experiments and figures is available in a public repository at \url{https://github.com/geometric-intelligence/grids-and-groups}.
Details on the theory, including proofs, are given in the appendices.

\subsubsection*{Author Contributions}


DK conceived and supervised the project and led manuscript writing.
GLM and DK developed the theory, building on their prior joint work, with GLM leading the writing of the theoretical appendices.
FA developed the computational implementation and contributed to the SGC formulation.
CJK led the literature review and contributed to scientific framing, experimental design, biologically motivated constructions, and manuscript writing.
NM helped formulate the project and contributed to the computational implementation, supervision of experimental analyses, and manuscript writing.
DK, FA, and NM prepared figures and ran analyses.

\subsubsection*{Acknowledgments}
We thank William Dorrell, Ila Fiete, Yvette Fisher, Kylie Morgan Huch, Brad K Hulse, Adam Lowet, Kevin Qi, Rajat Saxena, and Michael Yartsev for helpful conversations.
DK is supported by the Miller Institute for Basic Research in Science, University of California, Berkeley.
CJK is supported by the Swartz Foundation and the Center for the Co-Design of Cognitive
Systems (CoCoSys), one of seven centers in JUMP 2.0, a Semiconductor Research Corporation (SRC) program sponsored by DARPA.
FA is supported by NSF grant 2313150.
GLM is supported by the AI4S initiative funded by the Knut and Alice Wallenberg Foundation.
NM is partially supported by NSF grant 2313150 and the
NSF CAREER Award 240158.


\bibliography{iclr2027_conference}
\bibliographystyle{iclr2027_conference}

\clearpage
\appendix

\section{Groups and Their Fourier Transform}
\label{app:intro-group-theory}

Groups formalize the idea of a set of (invertible) transformations or symmetries that can be composed.
For further background, see \citet[Section~3.1 and Appendix~A]{marchetti2026sequential} for a concise introduction, and \citet{serre1977linear,folland2016course} for detailed treatments of representation theory and harmonic analysis.
\begin{definition}\label{groupdef}
    A \emph{group} is a set $G$ equipped with a binary operation $G \times G \to G$ denoted by $(g,h) \mapsto gh$, with an \emph{inverse element} $g^{-1} \in G$ for each $g \in G$ and an \emph{identity element} $1 \in G$ such that for all $g,h,k \in G$:
    \begin{center}
        \vspace{-1.2em}
        \begin{tabular}{ccc}
            \emph{Associativity} &   \emph{Inversion} & \emph{Identity}  \\
             $g(hk) = (gh)k$ & \hspace{.2cm} $g^{-1}g = g g^{-1} = 1$  \hspace{.2cm} & $g1 = 1g = g$ 
        \end{tabular}
    \end{center}
\end{definition}
A group is \emph{Abelian} if its elements commute ($gh=hg$ for all $g,h\in G$) and otherwise it is \emph{non-Abelian}.
Abelian groups model order-insensitive transformations, such as the \emph{cyclic group} $C_p = \mathbb{Z}/p\mathbb{Z}$, which consists of integers modulo $p$ with addition modulo $p$ as the group operation.
Non-Abelian groups capture order-sensitive transformations, such as the \emph{dihedral group} $D_p$, which consists of all rotations and reflections of a regular $p$-gon.

Elements of any group can be \emph{represented} concretely as invertible matrices, where composition corresponds to matrix multiplication. 
This allows group operations to be analyzed through linear algebra.
We focus on representations with $n$-dimensional \emph{unitary} matrices, which form the unitary group $\mathrm{U}(n) = \{A \in \mathbb{C}^{n \times n} \mid A^\dagger A = I\}$, where $\dagger$ denotes the conjugate transpose.

\begin{definition} 
    An $n$-dimensional \emph{unitary representation} of $G$ is a map $\rho \colon G \rightarrow \textnormal{U}(n)$ such that $\rho(gh) = \rho(g) \rho(h)$ for all $g, h \in G$, i.e., a homomorphism between $G$ and $\textnormal{U}(n)$.
\end{definition}

Representations that cannot be decomposed as a direct sum of two nonzero representations are called irreducible (\emph{irreps}, for short) and serve as the fundamental building blocks of every other unitary representation.
For Abelian groups, the irreps are one-dimensional, while non-Abelian groups necessarily include higher-dimensional irreps that capture their order-sensitive structure.
Every group has a one-dimensional \emph{trivial} irrep, which maps each $g \in G$ to the scalar $1$.
For a finite group $G$, there exists a finite number of irreps up to isomorphism.  We denote by $\irr{G}$ the set of irreps up to isomorphism, and by $n_\rho$ the dimension of $\rho \in \irr{G}$.
%


The traditional discrete Fourier transform (DFT) can be generalized over arbitrary finite groups. The idea is that irreps play the role of harmonics. These harmonics are (unitary) matrix-valued, especially for non-Abelian groups. The Fourier transform then assigns to an arbitrary (complex) signal over $G$ -- i.e., an element of $\mathbb{C}^{|G|}$ -- coefficients indexed by $\irr{G}$.    

\begin{definition}
    \label{def:fourier_app}
    The \emph{Fourier transform} over a finite group $G$ is the map $\mathbb{C}^{|G|} \rightarrow \bigoplus_{\rho \in \irr{G}} \mathbb{C}^{n_\rho \times n_\rho}$, $x \mapsto \widehat{x}$, defined as:
    \begin{equation}
        \label{fouriernc_app}
        \widehat{x}[\rho] = \sum_{g \in G}
        \rho(g)^{\dagger} x[g] \quad \in \mathbb{C}^{n_\rho \times n_\rho}, 
    \end{equation}
    where $x[g] \in \mathbb{C}$ indexes the $g$-th element of $x$.
\end{definition}

The classical DFT can be recovered for the cyclic group $C_p$.
The irreps of $C_p$ are one-dimensional and correspond to the $p$ roots of unity, $\rho_k(g) = \exp(2\pi\mathfrak{i} g k / p)$ for $k \in \{0,\dots,p-1\}$.
Substituting these irreps into Definition~\ref{def:fourier_app} yields exactly the standard DFT.

The Fourier transform enjoys several properties. It is an invertible change of coordinates that block-diagonalizes the regular actions, turning them into matrix multiplication of Fourier coefficients. \emph{Fourier inversion} reconstructs the original signal, while
\emph{Plancherel's Theorem} states that the Fourier transform is an isometry (i.e., a unitary operator) with respect to appropriate inner products. 

\section{Representation Theory of Semidirect Products}
\label{app:semidirect}

Here, we discuss the representation theory of semidirect products. In particular, we explain how the real parts of matrix entries of some irreps exhibit grid patterns.   

Let $A$ and $B$ be groups and let $\varphi \colon B \to \operatorname{Aut}(A)$ be a homomorphism, where $ \operatorname{Aut}(A)$ is the automorphism group of $A$.
\begin{definition}   
The \emph{semidirect product} $A \rtimes B$ is the group with underlying set $A \times B$ and multiplication
\begin{equation}
    (a,b)(a',b') = \bigl(a\,\varphi(b)(a'),\,bb'\bigr).
\end{equation}
\end{definition}
Intuitively, taking $A$ as translations and $B$ as rotations captures spatial navigation because the current orientation determines how a subsequent local displacement changes position.

Consider a semidirect product $G = A \rtimes B$ between a finite Abelian group $A$ and another finite group $B$ (induced by some homomorphism $\varphi$). Note that $B$ also acts on the set of (one-dimensional) irreps $\chi \colon A \rightarrow \uu(1)$ of $A$ via $(b \cdot \chi)(a) := \chi(b^{-1} \cdot a)$. 
The irreps of $G$ can be constructed as follows. Let $\chi$ be a (one-dimensional) irrep of $A$, and consider its stabilizer $K = \{ b \in B \colon b \cdot \chi = \chi \} \subseteq B$. Given an irrep $\tau \colon K \rightarrow \uu(m)$ of $K$ (of some dimension $m$), the tensor product $\chi \otimes \tau \colon (a, k) \mapsto \chi(a) \tau(k)$ defines an irrep of $A \rtimes K \subset G$. The induced representation $\rho = \textnormal{Ind}^G_{A \rtimes K} (\chi \otimes \tau)$ on $G$ is irreducible, and has dimension $m |B| / |K|$, i.e., the index of $K$ in $B$ times the dimension of $\tau$. These irreps are non-isomorphic for $\chi$'s in distinct $B$-orbits, and any irrep of $G$ is isomorphic to an irrep of this form -- see \cite[Chapter 8.2]{serre1977linear}. 

More explicitly, this representation takes the following form. Given a set of representatives $\{c_1, \ldots, c_t \} \subseteq B$ of cosets of $K$ in $B$, where $t = |B| / |K|$, the unitary matrix associated to the irrep can be constructed via $m \times m$ blocks $\rho_{i,j}$, $i,j = 1, \ldots, t$, where:
\begin{equation}
    \rho_{i,j}(a,b) = \begin{cases}
        \chi( c_i^{-1} \cdot a ) \ \tau( c_i^{-1} b c_j) & \textnormal{ if } c_i^{-1} b c_j \in K, \\
        0 & \textnormal{otherwise.}
    \end{cases}
\end{equation}
Thus, $\rho$ is a block-monomial matrix. 

An interesting case is where the auxiliary irrep $\tau$ is chosen to be trivial. Then the above construction specializes to a monomial (i.e., generalized permutation) matrix. Now, if we express the entries of $\rho$ in another (orthonormal) basis of $\mathbb{C}^t$ containing two vectors $z_1, z_2 \in \mathbb{C}^t$, they will take the form: 
\begin{equation}
\label{eq:absmatrix}
   z_1^\dagger \rho(a,b) \ z_2  =  \sum_{i, j \colon c_i^{-1}bc_j \in K }^t \overline{z_1[i]} \ \chi(c_i^{-1}a) \  z_2[j] = \sum_{i=1}^t \overline{z_1[i]}z_2[j_i] \ \chi(c_i^{-1}a),  
\end{equation}
where $j_i$ is the unique coset index such that $c_i^{-1}bc_{j_i} \in K$. The right-hand side of \eqref{eq:absmatrix} can be interpreted as a linear combination of (one-dimensional) irreps of $A$, all related by the action of $B$, with coefficients given by $\overline{z_1[i]} z_2[j_i]$. For almost all bases, all the coefficients will be non-vanishing. The real part of this expression is a sum of cosine waves (with respect to $a \in A$), whose frequencies are related by $B$, and whose phases are determined by the coefficients. This superposition of cosine waves gives rise to the grid patterns.

\subsection{Specialization to Navigation Groups}\label{sec:spec_disc_iso}
In this section, we specialize the previous discussion to finite discretizations of the rigid motion groups $\mathrm{SE}(2)$ and $\mathrm{SE}(3)$.

\paragraph{Two dimensions.} We start with the two-dimensional case $G = C_n^2 \rtimes C_m$. Assuming, without loss of generality, that $C_m$ acts faithfully on $C_n^2$, this action is defined by a matrix $A \in \mathrm{GL}(2, \mathbb{Z}_n)$ of order $m$, meaning that $A^m = I$, and $A^i \not = I$ for $1 \leq i < m$. By the classical two-dimensional crystallographic theory, the only possible finite orders of elements in the arithmetic general linear group $\mathrm{GL}(2, \mathbb{Z})$ are $1,2,3,4,6$. Thus, only these values allow for an action by $C_m$ that is valid for all position resolutions $n$. For specific values of $n$, other values of $m$ are possible depending on the arithmetic properties of $n$.   

Recall that the (one-dimensional) irreps of $C_n^2$ take the form $\chi_{\xi}(a) = \exp(2\pi \mathfrak{i} \ \xi \cdot a \ / n)$, where $\xi \in C_n^2$ represents a two-dimensional frequency. The action by $C_m$ on such irreps corresponds to applying (powers of) the matrix $A^{-\top}$ to $\xi$. 
Then the real part of \eqref{eq:absmatrix} is a (real) linear combination of cosine waves of the form: 
\begin{equation}
\label{eq:cosgrid}
    \cos\left( \frac{2\pi }{n} \  \xi \cdot (A^{-i} a)  + \eta_i \right), 
\end{equation}  
where $\eta_i$ is an appropriate phase shift.
When $\xi$ is chosen so that the stabilizer $K$ of $\chi_\xi$ is trivial (i.e., the orbit $\{ (A^{-i})^{\top} \xi  \}_{i=1}^{m}$ consists of $m$ distinct elements), and for almost all bases, \eqref{eq:absmatrix} is a superposition of $m$ cosine waves, whose frequencies are rotated cyclically. This results in a grid pattern. Specifically, the maxima of \eqref{eq:cosgrid} are located among a triangular ($m=3,6$) or square ($m = 4$) lattice.   

\begin{figure}[H]
    \centering
    \includegraphics[width=1\linewidth]{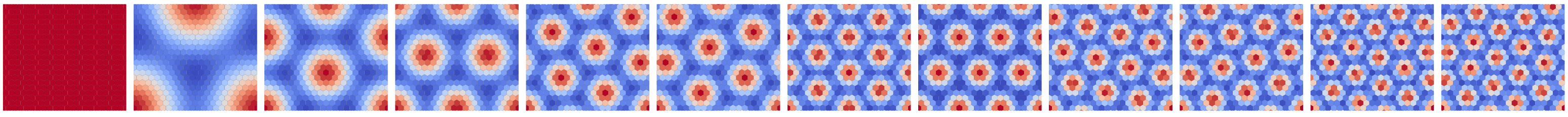}
    \caption{Predicted firing maps associated with irreps of $C_n^2 \rtimes C_3$ for $n=21$.}
    \label{fig:gridviz}
\end{figure}

Even more concretely, for $m=3$ set 
\begin{equation}
A := \begin{pmatrix} -1 & -1 \\ 1 & 0 \end{pmatrix} \in \mathrm{GL}(2, \mathbb{Z}_n).  
\end{equation}
Let $\xi \in C_n^2$ such that $\xi_1 + \xi_2 \not = 0$ or $3 \xi_2 \not = 0 \pmod{n}$, which guarantees trivial stabilizer. Then the cosine waves take the form \eqref{eq:cosgrid}: 
\begin{equation}
\label{eq:matrixentry}
    \cos \frac{2 \pi}{n} (a_1 \xi_1 + a_2 \xi_2), \hspace{1.5em} \cos \frac{2 \pi}{n} ((-a_1 - a_2)\xi_1 + a_1 \xi_2), \hspace{1.5em} \cos \frac{2 \pi}{n} (a_2 \xi_1 + (-a_1 -a_2)\xi_2). 
\end{equation}
The corresponding image gives rise to the triangular pattern reminiscent of grid cells -- see Figure \ref{fig:gridviz}.   

\paragraph{Three dimensions.} We now consider the three-dimensional case. We consider the group $C_n^3 \rtimes A_4$, where the alternating group $A_4$ corresponds to rotations of the tetrahedron. Concretely, the embedding of $A_4$ into $\mathrm{GL}(3, \mathbb{Z})$ is generated by two rotation matrices $h, r$ of order $2$ and $3$ respectively, for example: 
\begin{equation}
    h = \mathrm{diag}(1, -1, -1), \hspace{5em} r = \begin{pmatrix} 0 & 1 & 0 \\ 
    0 & 0 & 1 \\
    1 & 0 & 0
    \end{pmatrix}. 
\end{equation}
Since these matrices are orthogonal, their dual action on (one-dimensional) irreps amounts to applying them to frequencies $\xi \in C_n^3$. Thus, the cosine waves \eqref{eq:absmatrix} specialize to $\cos( 2 \pi \  \xi \cdot (A a)  / n + \eta_A)$ as $A \in A_4$ varies.  

\begin{figure}[H]
    \centering
    \includegraphics[width=\linewidth]{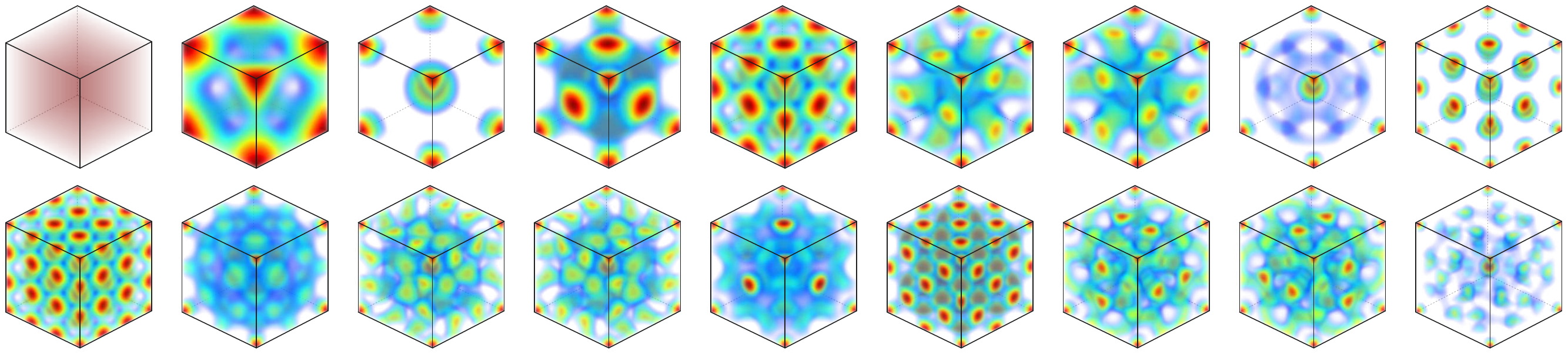}
    \caption{Predicted firing fields associated with irreps of $C_n^3 \rtimes A_4$ for $n=60$. Color and opacity encode normalized field amplitude.}
    \label{fig:3dgridviz}
\end{figure}

The corresponding 3D image gives rise to 3D firing fields that resemble those of some ``3D grid cells'' observed in practice -- see Figure~\ref{fig:3dgridviz}.

\section{An Explicit Solution for the RNN}
\label{app:rnn-proof}

In this section, we prove \cref{thm:explicit-rnn-construction}. Specifically, we construct an explicit RNN solution for the sequential group-composition task over arbitrary finite groups. 
We first state a binary composition solution using a two-layer MLP with squared ReLU nonlinearities\footnote{Squared ReLU combines a firing threshold with expansive gain, consistent with standard firing-rate models \cite{rubin2015stabilized}. Quadratic nonlinearities also appear in models of V1 complex cells \cite{adelson1985spatiotemporal,hyvarinen2000emergence}, and quadratic contrast responses have been observed in V1 simple cells \cite{felsen2005cortical}.} that is based on the quadratic computations studied in \citet{kunin2025alternating}.
We then lift this solution to an RNN by reusing the same Fourier-feature circuit, based on a construction first presented in \citet{marchetti2026sequential}.

\subsection{Binary composition with a two-layer MLP}
Let $H$ denote the hidden width and $|G|$ denote the order of the finite group $G$. 
The two-layer network has parameters $\Theta = (U,V,W)$ consisting of input weights $U,V\in\mathbb{R}^{H\times |G|}$ and output weights $W\in\mathbb{R}^{|G|\times H}$.
Given $g, h \in G$, it predicts
\begin{equation}
\label{eq:mlpdef}
    f(x_{\mathrm{allo}}(g),  x_{\mathrm{ego}}(h);\Theta)=W\,\sigma(U x_{\mathrm{allo}} (g) +V x_{\mathrm{ego}}(h)), 
\end{equation}
where $\sigma(z)=\left(\max\{0,z\}\right)^2$ is applied elementwise. We describe the solution neuronwise. 
Each of the $H$ hidden neurons is specified by vectors $u,v\in\mathbb{R}^{|G|}$ (rows of $U,V$) and $w\in\mathbb{R}^{|G|}$ (a column of $W$).
Each neuron is assigned to a single irrep $\rho$ of some dimension $n_\rho$.
Then the vectors $u, v, w$ take the following form for  $g \in G$: 
\begin{equation}
\label{eq:solscalar}
    u[g] =  \rel \ \textnormal{Tr} (  \rho(g) s_u),\quad 
    v[g] =  \rel \ \textnormal{Tr} (  \rho(g) s_v),\quad
    w[g] =  \rel \ \textnormal{Tr} (  \rho(g) s_w),
\end{equation}
where  $s_u, s_v, s_w \in \mathbb{C}^{n_\rho \times n_\rho} $ are complex matrices. Put simply, the weight vectors of the neuron are real parts of complex linear combinations of matrix entries of $\rho$. 

We will now explicitly describe the matrices $s_u, s_v, s_w$. Each nonzero irrep $\rho$ is implemented by a circuit containing $4 q_\rho n_\rho^3$ neurons, indexed by $\{\pm 1\}^2  \times \{0,\ldots,q_\rho - 1\}\times \{1, \ldots, n_\rho\}^3$. Given $a,b \in \{1, \ldots, n_\rho\}$, denote by $E_{a,b}$ the $n_\rho \times n_\rho$ matrix with $1$ in the entry $(a,b)$, and $0$ elsewhere. Then the neuron indexed by $i:=(\epsilon_1, \epsilon_2 ,\delta,k_0, k_1, k_2)$, with $\epsilon_1, \epsilon_2 \in \{ \pm 1\}, \delta \in  \{0,\ldots,q_\rho - 1\}, k_0, k_1, k_2 \in \{1, \ldots, n_\rho \}$, satisfies:
\begin{equation}
\label{eq:solmatrix}
\begin{aligned}
 s^{(i)}_u &=  \epsilon_1 A_u \ e^{\pi \mathfrak{i} \delta / q_\rho} \ E_{k_0, k_2}, \\          
 s^{(i)}_v &= \epsilon_1 \epsilon_2  A_v \ e^{\pi \mathfrak{i} \delta / q_\rho}  \ \widehat{x}_{\mathrm{ego}}^{\mathrm{ref}}[\rho]^{-\dagger} E_{k_2, k_1} , \\ 
   s^{(i)}_w &= \epsilon_2  A_w \ e^{2\pi \mathfrak{i} \delta / q_\rho}  \ E_{k_0, k_1}  ,
\end{aligned}
\end{equation}
where $\mathfrak{i} = \sqrt{-1} \in \mathbb{C}$ is the imaginary unit, and $A_u, A_v, A_w \in \mathbb{R}$ are coefficients such that $A_u A_v A_w = n_\rho / ( q_\rho |G|)$. The above construction assumes that $\widehat{x}_{\mathrm{ego}}^{\mathrm{ref}}[\rho]$ is an invertible matrix. 

Note that the matrices $s_u^{(i)}$ and $s_w^{(i)}$ have a single non-vanishing entry. Thus, by plugging \eqref{eq:solmatrix} into \eqref{eq:solscalar}, we see that the weight vectors of $u$ and $w$ correspond to the real part of a specific matrix entry of an irrep $\rho$, up to a phase shift and an amplitude. More precisely, if $\theta_{a,b}(g)$ is the phase of $\rho(g)[a,b]$, then $u[g]$ coincides, up to multiplicative constant, with $\cos( \theta_{k_2, k_0}(g) +  \pi \delta / q_\rho)$, and similarly for $w[g]$. For $v[g]$, the expression is more complicated, due to the Fourier coefficient $\widehat{x}_{\mathrm{ego}}[\rho]$, resulting in a superposition of multiple matrix entries. 

\begin{theorem}
\label{thm:binaryweights}
Denote $\mathcal{S} = \{\rho \in \mathcal{I}(G) \colon \widehat{x}_{\mathrm{allo}}^{\mathrm{ref}}[\rho] \neq0 \}$, and assume that $\widehat{x}_{\mathrm{ego}}^{\mathrm{ref}}[\rho]$ is an invertible matrix for all $\rho \in \mathcal{S}$. Consider the weights $\Theta$ with neurons in the form of \eqref{eq:solscalar} and \eqref{eq:solmatrix} for every irrep $\rho \in \mathcal{S} $. Then the corresponding two-layer MLP with activation $\sigma(z) = \left(\max\{0,z\}\right)^2$ solves exactly the binary group composition task, i.e.
\begin{equation}
f(x_{\mathrm{allo}}(g), x_{\mathrm{ego}}(h);\Theta) = x_{\mathrm{allo}}(gh)
\end{equation}
for all $g,h \in G$.
\end{theorem}

\begin{proof}
Given $r \in G$, express the corresponding output of the MLP \eqref{eq:mlpdef} neuron-wise:
\begin{equation}\label{eq:bigsum}
    f(x_{\mathrm{allo}}(g),  x_{\mathrm{ego}}(h);\Theta)[r] = \sum_{i=1}^H w_i[r] 
      \ \sigma \left(u_i^\top  x_{\mathrm{allo}}(g) + v_i^\top  x_{\mathrm{ego}}(h) \right)
\end{equation}
where each $u_i, v_i, w_i$ is in the form of \eqref{eq:solscalar} and \eqref{eq:solmatrix} for the corresponding irrep $\rho \in \mathcal{S}$ and index $(\epsilon_1, \epsilon_2,\delta,k_0, k_1, k_2) \in \{\pm 1\}^2  \times \{0,\ldots, q_\rho - 1\}\times \{1, \ldots, n_\rho \}^3$. First, note that for a neuron in the form of \eqref{eq:solmatrix}, Plancherel's Theorem implies that 
\begin{equation}\label{eq:tripleprod}
\begin{aligned}
    u^\top x_{\mathrm{allo}}(g) &= \rel \ \textnormal{Tr} \left(   \rho(g)  s_u^\dagger \widehat{x}_{\mathrm{allo}}^{\mathrm{ref}} [\rho] \right) = \epsilon_1 A_u \ \rel  \left(e^{- \pi \mathfrak{i}  \delta / q_\rho} (\widehat{x}_{\mathrm{allo}}^{\mathrm{ref}}[\rho]\rho(g))[k_0, k_2] \right),   \\
    v^\top  x_{\mathrm{ego}}(h) &= \rel \ \textnormal{Tr} \left( \rho(h)  s_v^\dagger \widehat{x}_{\mathrm{ego}}^{\mathrm{ref}}[\rho] \right) = \epsilon_1\epsilon_2 A_v \   \rel  \left(e^{- \pi \mathfrak{i} \delta / q_\rho} \rho(h)[k_2, k_1] \right).
\end{aligned}
\end{equation}
By using the identity $z^2 = \sigma(z) + \sigma(-z)$ and the polarization identity $4\alpha \beta = (\alpha + \beta)^2 - (\alpha - \beta)^2$, the choice of the signs $\epsilon_1, \epsilon_2$ in \eqref{eq:solmatrix} implies that, after summing over $(\epsilon_1, \epsilon_2) \in \{ \pm 1\}^2$,  \eqref{eq:bigsum} reduces to a sum of expressions in the form: 
\begin{equation}
\label{eq:threereal}
   \frac{4n_\rho }{q_\rho |G|} \  \rel  \left(e^{2\pi \mathfrak{i} \delta / q_\rho} \rho(r)[k_1, k_0] \right)  
      \rel  \left(e^{- \pi \mathfrak{i} \delta / q_\rho} (\widehat{x}_{\mathrm{allo}}^{\mathrm{ref}}[\rho]\rho(g))[k_0, k_2] \right) 
        \rel  \left(e^{- \pi \mathfrak{i} \delta / q_\rho} \rho(h)[k_2, k_1] \right).
\end{equation}
Recall that for complex numbers $\alpha, \beta, \gamma \in \mathbb{C}$, we have $4 \rel(\alpha)\rel(\beta)\rel(\gamma) = \rel(\alpha \beta \gamma + \alpha \beta \overline{\gamma} + \alpha \overline{\beta} \gamma + \overline{\alpha} \beta \gamma)$. After applying this identity, and summing over the index $\delta$, the imaginary exponentials in \eqref{eq:threereal} will give rise to four cyclic sums of roots of unity. Since these cyclic sums vanish for non-trivial roots of unity, the only surviving term is: 
\begin{equation}\label{eq:finalprod}
    \frac{n_\rho }{|G|} \ \rel \left( \rho(r)[k_1, k_0] \ (\widehat{x}_{\mathrm{allo}}^{\mathrm{ref}}[\rho]\rho(g))[k_0, k_2] \   \rho(h)[k_2, k_1]  \right) . 
\end{equation}
By summing the above expression over the indices $(k_0, k_1, k_2)$, we obtain: 
\begin{equation}\label{eq:finalstep}
      \frac{n_\rho}{|G|} \   \rel \ \textnormal{Tr} \left(  \rho(r)  \widehat{x}_{\mathrm{allo}}^{\mathrm{ref}}[\rho]\rho(g)\rho(h) \right) =    \frac{n_\rho}{|G|} \  \rel \ \textnormal{Tr} \left( \widehat{x}_{\mathrm{allo}}^{\mathrm{ref}}[\rho]\ \rho(ghr) \right) 
\end{equation}
Finally, the properties of the Fourier transform imply that the sum over $\rho \in \mathcal{S}$ of the right-hand side of the above expression equals $x_{\mathrm{allo}}^{\mathrm{ref}}[ghr] =  x_{\mathrm{allo}}(gh)[r]$, as desired.  
\end{proof}

\paragraph{Intuition on the $7$-tuple indexing.}
Each element in the tuple $(\rho,\epsilon_1,\epsilon_2,\delta,k_0,k_1,k_2)$ indexing hidden neurons in \cref{thm:explicit-rnn-construction}
plays a concrete computational role in implementing group composition.
Here we explain the main idea behind each element:  
\begin{itemize}
    \item \textit{$\rho$ separates composition into independent blocks.}
    The Fourier transform diagonalizes group composition: Each irrep provides a separate matrix-valued Fourier component, within which group composition becomes matrix multiplication. The circuit computes these components independently and combines
    them through Fourier inversion to recover the output, as shown
    in \eqref{eq:finalstep} and the concluding step of the proof.

    \item \textit{$k_0,k_1,k_2$ implement matrix multiplication.}
    The indices $k_0,k_1$ select an entry of the matrix product,
    while $k_2$ selects an intermediate coordinate. Summing over $k_2$ forms the matrix product; summing over $k_0,k_1$ combines it with the output weights to form the trace
    in \eqref{eq:finalstep}.

    \item \textit{$\epsilon_1,\epsilon_2$ implement real multiplication.}
    The four sign choices allow squared-ReLU neurons to multiply
    two real inputs. Summing over $\epsilon_1$ pairs opposite
    preactivations to recover a square, while summing over
    $\epsilon_2$ subtracts the squared difference from the squared
    sum via the polarization identity, leading to \eqref{eq:tripleprod}.
    \item \textit{$\delta$ implements complex multiplication.}
    The phase index selects different real projections of the
    complex inputs. Averaging their products over these phases
    cancels unwanted conjugated terms and retains the desired
    complex product in the real-valued output.
    The condition $q_\rho \geq 3$ ensures this cancellation,
    yielding \eqref{eq:finalprod}.
\end{itemize}

\subsection{Sequential composition with an RNN}
We now lift the MLP solution for the binary task constructed in the previous section to an RNN solution for the sequential task. Consider weights $\Theta = (U, V, W)$ as in Theorem \ref{thm:binaryweights}. Set the weights of the RNN as: 
\begin{equation}\label{eq:rnn-weights}
    {\color{rnnOrange}\mathbf{W}_{\text{in}}} =U,\qquad
   {\color{rnnRed}\mathbf{W}_{\text{drive}}} = V,\qquad
    {\color{rnnGreen}\mathbf{W}_{\text{out}}} =W,\qquad
    {\color{rnnBlue}\mathbf{W}_{\text{mix}}} =UW.
\end{equation}


\begin{theorem}
\label{thm:sequentweights}
Assume that $\widehat{x}_{\mathrm{ego}}^{\mathrm{ref}}[\rho]$ is an invertible matrix for all $\rho \in \mathcal{S}$. Consider the weights $\Theta$ with neurons in the form of \eqref{eq:rnn-weights}. Then the corresponding RNN with activation $\sigma(z) = \left(\max\{0,z\}\right)^2$ solves exactly the sequential group composition task, i.e., in the notation of \eqref{eq:rnn},
\begin{equation}
y^{(t)} =  x_{\mathrm{allo}}(g_0 \cdots g_t) 
\end{equation}
for all $g_0, \ldots, g_t \in G$.
\end{theorem}

\begin{proof}
    Recall that group composition is associative, implying that 
    \begin{equation}\label{eq:sequent}
        g_0 \cdots g_t = ((((g_0 \cdot g_1) \cdot g_2)  \cdots g_{t-1}) \cdot g_t).
    \end{equation}
    Since the RNN weights \eqref{eq:rnn-weights} are constructed from the ones of the MLP solving the binary task, the associativity property \eqref{eq:sequent} implies inductively that, after $t $ iterations, the RNN outputs $ y^{(t)} = x_{\mathrm{allo}}(g_0 \cdots g_t)$, as desired. 
\end{proof}

This concludes the proof of \cref{thm:explicit-rnn-construction}. 
As anticipated in \cref{sec:model}, the mixing matrix exhibits an interesting block structure.

\begin{corollary}
\label{cor:w-mix-structure}
Consider the construction in \cref{thm:explicit-rnn-construction} and assume $q_{\bar{\rho}}=q_\rho$.
For hidden neurons $i=(\rho,\epsilon_1,\epsilon_2,\delta,k_0,k_1,k_2)$ and $j=(\rho',\epsilon_1',\epsilon_2',\delta',k_0',k_1',k_2')$, the recurrent weight is
\begin{equation}
\label{eq:wmix-entry-inner-product}
{\color{rnnBlue}\mathbf{W}_{\mathrm{mix}}}[i,j]
=
\frac{|G|A_uA_w}{2n_\rho}\,
\epsilon_1\epsilon_2'\,
\mathbf{1}_{\{k_0=k_0'\}}\mathbf{1}_{\{k_2=k_1'\}}
\left[
\mathbf{1}_{\{\rho'=\rho\}}
\cos\!\left(\tfrac{\pi(\delta-2\delta')}{q_\rho}\right)
+
\mathbf{1}_{\{\rho'=\bar{\rho}\}}
\cos\!\left(\tfrac{\pi(\delta+2\delta')}{q_\rho}\right)
\right],
\end{equation}
where $A_u$ and $A_w$ are the amplitudes of $u_i$ and $w_j$, respectively.
For self-conjugate irreps, both cosine terms contribute.
Consequently, grouping neurons by conjugate-irrep class makes ${\color{rnnBlue}\mathbf{W}_{\mathrm{mix}}}$ block diagonal.
\end{corollary}

\begin{proof}
By construction, ${\color{rnnBlue}\mathbf{W}_{\mathrm{mix}}}[i,j]=\langle u_i,w_j\rangle$, where $u_i$ is row $i$ of $U$ and $w_j$ is column $j$ of $W$.
Using $2\rel(z)\rel(w)=\rel(\bar{z}w)+\rel(zw)$ and Schur orthogonality, this inner product vanishes unless $\rho'\in\{\rho,\bar{\rho}\}$.
For these remaining cases,
\begin{equation}
{\color{rnnBlue}\mathbf{W}_{\mathrm{mix}}}[i,j]
=
\frac{|G|}{2n_\rho}
\left[
\mathbf{1}_{\{\rho'=\rho\}}\,
\rel\operatorname{Tr}\!\left((s_u^{(i)})^\dagger s_w^{(j)}\right)
+
\mathbf{1}_{\{\rho'=\bar{\rho}\}}\,
\rel\operatorname{Tr}\!\left((s_u^{(i)})^\top s_w^{(j)}\right)
\right].
\end{equation}
Using \eqref{eq:solmatrix}, we can expand the two terms as
\begin{equation}
\begin{aligned}
\rel\operatorname{Tr}\!\left((s_u^{(i)})^\dagger s_w^{(j)}\right)
&=
\epsilon_1\epsilon_2' A_uA_w\,
\mathbf{1}_{\{k_0=k_0'\}}\mathbf{1}_{\{k_2=k_1'\}}
\cos\!\left(\frac{\pi(\delta-2\delta')}{q_\rho}\right),
\\
\rel\operatorname{Tr}\!\left((s_u^{(i)})^\top s_w^{(j)}\right)
&=
\epsilon_1\epsilon_2' A_uA_w\,
\mathbf{1}_{\{k_0=k_0'\}}\mathbf{1}_{\{k_2=k_1'\}}
\cos\!\left(\frac{\pi(\delta+2\delta')}{q_\rho}\right).
\end{aligned}
\end{equation}
Substituting these expressions gives \eqref{eq:wmix-entry-inner-product}.
Thus, each block is sparse, with its nonzero entries governed by phase-dependent cosine kernels.
\end{proof}

\subsection{On the Optimality of the Solution}
\label{app:optimal-width}
We now ask to what extent our construction from \cref{thm:explicit-rnn-construction} is optimal in terms of hidden width $H$. 
To this end, we define the dimension of the orbit span of the allocentric code as
\begin{equation}
d_{\mathrm{allo}}:=\dim \left(\operatorname*{span}_{g\in G}{x_{\mathrm{allo}}(g)}\right) = \sum_{\rho\in \mathcal{S}}
n_\rho \operatorname{rank}\widehat x_{\rm allo}^{\mathrm{ref}}[\rho].
\end{equation} 
The second equality follows from the decomposition of the regular representation into irreducible representations.
The following simple observation provides a lower bound for any two-layer MLP solving binary group composition.
\begin{proposition}
Any two-layer MLP of the form in \eqref{eq:mlpdef} that exactly solves binary group composition has hidden width
\begin{equation}
H\ge d_{\mathrm{allo}}.
\end{equation}
\end{proposition} 
\begin{proof}
 The output of the network lies in the column space of $W\in\mathbb{R}^{|G|\times H}$, which has dimension at most $H$. On the other hand, exactness implies that, as $g,h\in G$ vary, the outputs contain every vector $x_{\mathrm{allo}}(k)$ for $k\in G$. Hence
\begin{equation}
\operatorname*{span}_{k\in G}{x_{\mathrm{allo}}}(k)\subseteq \operatorname{Im}(W),
\end{equation}
and therefore $d_{\mathrm{allo}}\le \operatorname{rank}(W)\le H$.
\end{proof}

If every nonzero Fourier coefficient $\widehat x_{\mathrm{allo}}^{\mathrm{ref}}[\rho]$ is invertible, then $d_{\mathrm{allo}}=\sum_{\rho\in \mathcal{S}}n_\rho^2$. Thus any exact MLP must satisfy $H\ge \sum_{\rho\in \mathcal{S}}n_\rho^2$. By comparison, choosing $q_\rho=3$ in the construction from \cref{thm:explicit-rnn-construction} requires a width of $12\sum_{\rho\in \mathcal{S}}n_\rho^3 \le
12n_{\mathrm{max}}\sum_{\rho\in \mathcal{S}}n_\rho^2 $, where $n_{\mathrm{max}}=\max_{\rho\in \mathcal{S}}n_\rho$. 
Hence the construction is $O(n_{\mathrm{max}})$-optimal in width. In particular, whenever the dimensions of the relevant irreps remain uniformly bounded, the construction is asymptotically optimal up to a constant factor. 

This is precisely the case for the semidirect-product groups considered in \cref{app:semidirect}. For $G=A\rtimes B$ with $A$ Abelian, every irrep is induced from a character of $A$ and an irrep $\tau$ of a stabilizer $K$, and has dimension
\begin{equation}
n_\rho=\frac{|B|}{|K|}\dim\tau\le |B|.
\end{equation}
Thus $n_{\mathrm{max}}$ depends only on the rotational factor $B$, and not on the size of the Abelian translation group $A$. For the discrete isometry groups considered in \cref{sec:spec_disc_iso}, $B$ is fixed while the spatial resolution $n$ grows. Consequently, the width of our construction has asymptotically optimal scaling in the spatial resolution, both for the two-dimensional groups $C_n^2\rtimes C_m$ and for the three-dimensional group $C_n^3\rtimes A_4$.

\subsection{Relation to Continuous Attractor Networks}
\label{app:attracting-dynamics}

Here we explore the relationship between continuous attractor networks (CANs) and a continuous-time version of our construction.
Like CANs, our circuit supports persistent activity within an attracting, continuous family of fixed points.
However, unlike CANs, its attraction leaves the decoded activity unchanged and therefore does not correct deviations from a low-dimensional navigation manifold.

CANs are widely used to model path integration (e.g., \cite{seung1996brain,zhang1996representation,burak2009accurate,noorman2024maintaining,cotteret2025high}). 
They support a continuous family of stable activity patterns representing variables such as head direction or spatial position, often with ring or toroidal topology. 
Recurrent dynamics restore activity toward this family following perturbations, while self-motion inputs move activity along it to update the represented state. 
Typically, CANs with ring topology implement this mechanism with a circulant connectivity matrix. More specifically, neurons are arranged along a ring, where connection weight is only a function of distance. Nearby neurons form excitatory connections, while distant neurons inhibit each other. Prior works (e.g., \cite{zhang1996representation,noorman2024maintaining}) make mathematically precise how to choose weights that faithfully implement attractor dynamics. 
In contrast, our construction takes the form of a discrete-time RNN organized into irrep modules, without explicitly imposing an attractor manifold.
To clarify its relation to CANs, we examine a continuous-time relaxation of our circuit. 
We show that, under identity drive, it preserves the decoded allocentric state while attracting hidden activity toward a continuous family of fixed points.
This family, however, is parameterized by all representable allocentric activity patterns and thus has the topology of a vector space, rather than a ring or torus reflecting the navigational variable.


For this analysis, we retain all irreps, so the represented allocentric activity space is $\mathbb{R}^{|G|}$.
Consider the continuous-time dynamics
\begin{equation}
    \tau \dot{h}
    =
    -h + \sigma\!\left({\color{rnnBlue}\mathbf{W}_{\mathrm{mix}}}h + b\right),
    \qquad h(0)=h_0,
    \label{eq:continuous-hidden-dynamics}
\end{equation}
where ${\color{rnnBlue}\mathbf{W}_{\mathrm{mix}}} \in \mathbb{R}^{H \times H}$ and $b\in\mathbb{R}^H$ is a fixed drive. 
A forward-Euler discretization with step-size $\tau$ recovers the RNN update equations in \cref{eq:rnn} with the drive clamped to $b$, making \cref{eq:continuous-hidden-dynamics} a continuous-time relaxation of the RNN. 
We use this system as a probe of the recurrent circuit to ask which hidden states are self-consistent and in what sense these states are stable to perturbations under fixed drive.

Let ${\color{rnnBlue}\mathbf{W}_{\mathrm{mix}}}$ be defined as in \cref{thm:explicit-rnn-construction} and fix the drive to the identity update,
$b = {\color{rnnRed}\mathbf{W}_{\mathrm{drive}}} \ x_{\mathrm{ego}}^{\mathrm{ref}}$.
Under this drive, a hidden state representing an allocentric code should remain unchanged, because composing with the identity element leaves the allocentric state fixed. 
Indeed, if we define the map $\Phi: \mathbb{R}^{|G|} \to \mathbb{R}^H$ by
\begin{equation}
    \Phi(x)
    =
    \sigma\!\left(
    {\color{rnnOrange}\mathbf{W}_{\mathrm{in}}}x
    +
    {\color{rnnRed}\mathbf{W}_{\mathrm{drive}}} \ x_{\mathrm{ego}}^{\mathrm{ref}}
    \right),
    \label{eq:identity-fixed-point-map}
\end{equation}
then by construction ${\color{rnnGreen}\mathbf{W}_{\mathrm{out}}}\Phi(x) = x$ for all $x \in \mathbb{R}^{|G|}$.
This implies that the image $\textnormal{Im}(\Phi) = \left\{ \Phi(x):x\in\mathbb{R}^{|G|}\right\}$ forms a family of fixed points of the identity-drive recurrence. 
Moreover, this family is attracting: from any initial hidden state, the dynamics converge exponentially to the unique point in $\textnormal{Im}(\Phi)$ with the same decoded allocentric state.
In other words, under identity drive, the recurrent circuit behaves like an attracting memory scaffold: the decoded state ${\color{rnnGreen}\mathbf{W}_{\mathrm{out}}}h_0$ is conserved, while the hidden activity contracts to a canonical representation of that decoded state $\Phi({\color{rnnGreen}\mathbf{W}_{\mathrm{out}}}h_0)$.

\begin{proposition}[Exponential attraction under identity drive]
    \label{cor:fixed-point-family-attraction}
    Consider the RNN constructed in \cref{thm:explicit-rnn-construction} and the continuous-time dynamics \cref{eq:continuous-hidden-dynamics} with identity drive $b ={\color{rnnRed}\mathbf{W}_{\mathrm{drive}}}\ x_{\mathrm{ego}}^{\mathrm{ref}}$.
    Then ${\color{rnnGreen}\mathbf{W}_{\mathrm{out}}}h(t)={\color{rnnGreen}\mathbf{W}_{\mathrm{out}}}h_0$, and
    \begin{equation}
        h(t)
        =
        h^*
        +
        e^{-t/\tau}
        \left[
        h_0-h^*
        \right],
        \qquad
        h^*
        =
        \Phi\!\left({\color{rnnGreen}\mathbf{W}_{\mathrm{out}}}h_0\right)
        \in
        \textnormal{Im}(\Phi).
    \end{equation}
\end{proposition}
\begin{proof}
    Since ${\color{rnnBlue}\mathbf{W}_{\mathrm{mix}}} ={\color{rnnOrange}\mathbf{W}_{\mathrm{in}}}{\color{rnnGreen}\mathbf{W}_{\mathrm{out}}}$, the continuous-time dynamics in \cref{eq:continuous-hidden-dynamics} can be written as
    \begin{equation}
                \tau \dot{h}
        =
        -h+
        \Phi\!\left(
        {\color{rnnGreen}\mathbf{W}_{\mathrm{out}}}h
        \right).
     \end{equation}
    Because the construction solves the identity-update task for every allocentric input, ${\color{rnnGreen}\mathbf{W}_{\mathrm{out}}}
        \Phi(x) = x $ for all $x\in\mathbb{R}^{|G|}$. Applying ${\color{rnnGreen}\mathbf{W}_{\mathrm{out}}}$ to both sides of the dynamics gives
     \begin{equation}
        \tau \frac{d}{dt}
        \left(
        {\color{rnnGreen}\mathbf{W}_{\mathrm{out}}}h
        \right)
        =
        -{\color{rnnGreen}\mathbf{W}_{\mathrm{out}}}h
        +
        {\color{rnnGreen}\mathbf{W}_{\mathrm{out}}}
        \Phi\!\left(
        {\color{rnnGreen}\mathbf{W}_{\mathrm{out}}}h
        \right)
        =
        0.
     \end{equation}
    Thus ${\color{rnnGreen}\mathbf{W}_{\mathrm{out}}}h(t)
    =
    {\color{rnnGreen}\mathbf{W}_{\mathrm{out}}}h(0)$ for all $t\ge 0$.
    Substituting this conserved quantity back into the hidden dynamics yields $\tau \dot{h} = -h+ \Phi\!\left( {\color{rnnGreen}\mathbf{W}_{\mathrm{out}}}h(0) \right)$, a linear differential equation with constant forcing. Solving gives
     \begin{equation}
        h(t)
        =
        \Phi\!\left({\color{rnnGreen}\mathbf{W}_{\mathrm{out}}}h(0)\right)
        +
        e^{-t/\tau}
        \left[
        h(0)
        -
        \Phi\!\left({\color{rnnGreen}\mathbf{W}_{\mathrm{out}}}h(0)\right)
        \right],
     \end{equation}
    as claimed.
\end{proof}

\section{Tuning Curves}
\label{app:tuning-curves}

In neuroscience, the \emph{tuning curve} $r_i(s)$ of neuron $i$ is its average firing rate as a function of a stimulus $s$.
Tuning curves are used to identify neurons \emph{selective} for particular variables or behaviors.
For example, in spatial neuroscience, place cells and grid cells are characterized by the structure of their tuning curves over the animal's position in space \cite{moser2017spatial}.
We use the same idea to characterize hidden neurons in our RNN construction.
Because different trajectories can produce different hidden activities at the same cumulative state, these tuning curves depend on the statistics generating the trajectories.
We make this dependence explicit in the following definition.

\begin{definition}[RNN tuning curve]
    \label{def:tuning-curve}
    Let $\mathbb{P}$ be a distribution over trajectories
    $\gamma=(g_0,g_1,\ldots,g_k)\in G^{k+1}$,
    where $g_0$ is the initial state and $g_1,\ldots,g_k$ are the updates.
    Let $c_t(\gamma)=g_0g_1\cdots g_t$ denote the cumulative group state and
    $h_i^{(t)}(\gamma)$ the activation of hidden neuron $i$ at time $t$.
    The \emph{tuning curve} of neuron $i$ under $\mathbb{P}$ is
    \begin{equation}
        r_i(g;\mathbb{P})
        =
        \mathbb{E}_{\gamma\sim\mathbb{P},\,t}\!\left[
            h_i^{(t)}(\gamma)
            \,\middle|\,
            c_t(\gamma)=g
        \right],
    \end{equation}
    where $t$ is sampled independently and uniformly from
    $\{1,\ldots,k\}$.
    The curve is defined for states with positive sampling probability.
\end{definition}

Thus, $r_i(g;\mathbb{P})$ is the average activation of neuron $i$ over paths and time points at which the network represents cumulative state $g$, weighted by their sampling probabilities.
Unless otherwise specified, we sample the initial state uniformly from $G$ and each update independently and uniformly from an allowed movement set $\mathcal{M}\subseteq G$, so that $\mathbb{P}$ is uniform on $G\times\mathcal{M}^k$.
We abbreviate $r_i(g;\mathbb{P})$ as $r_i(g)$ when the trajectory distribution is clear.
When all states have positive sampling probability, the tuning curve can equivalently be viewed as a vector $r_i(G)\in\mathbb{R}^{|G|}$ indexed by group elements.

\subsection{Computing Tuning Curves}

We can compute tuning curves for our construction either by averaging activity along sampled trajectories or by averaging over one-step transitions.

\paragraph{Empirical estimation.}
For trajectories sampled from $\mathbb{P}$, we estimate the tuning curve by the occupancy-normalized average
\begin{equation}
    \widehat r_i(g;\mathbb{P})
    =
    \frac{
        \sum_t h_i^{(t)}\mathbf{1}_{\{c_t=g\}}
    }{
        \sum_t \mathbf{1}_{\{c_t=g\}}
    },
\end{equation}
where the sums run over all sampled updates across trajectories.
States with no observations are left undefined.

\paragraph{Exact one-step computation.}
In our construction, exact decoding and
${\color{rnnBlue}\mathbf{W}_{\mathrm{mix}}} = {\color{rnnOrange}\mathbf{W}_{\mathrm{in}}}{\color{rnnGreen}\mathbf{W}_{\mathrm{out}}}$ imply that hidden activity depends only on the predecessor state and the current movement.
We can therefore compute tuning without simulating trajectories.
Under the sampling distribution defined above---a uniform initial state and independent uniform updates from $\mathcal{M}$---each movement $j\in\mathcal{M}$ is equally likely conditional on reaching a target state $g$.
Its unique predecessor is $gj^{-1}$, giving
\begin{equation}
    r_i(g;\mathbb{P})
    =
    \frac{1}{|\mathcal{M}|}
    \sum_{j\in\mathcal{M}}
    \left[
        \sigma\!\left(
            {\color{rnnOrange}\mathbf{W}_{\mathrm{in}}}x_{\mathrm{allo}}(gj^{-1})
            +
            {\color{rnnRed}\mathbf{W}_{\mathrm{drive}}}x_{\mathrm{ego}}(j)
        \right)
    \right]_i.
\end{equation}
This expression can be evaluated for selected neurons without constructing the full hidden activity vector.
For other trajectory distributions, the transitions must instead be weighted by their conditional probabilities given the target state.

\subsection{Provable Irrep Selectivity}

Each hidden neuron in our construction is associated with an irrep of the navigation group.
This organization suggests that its tuning should reflect the same irrep.
We make this connection exact under two conditions: trajectories are sampled uniformly from $G^{k+1}$, including the initial state, and tuning curves are summed over neurons differing only in the sign $\epsilon_1$.
The first condition gives uniform averaging over all transitions into a state. 
The second removes rectification through the identity $\operatorname{ReLU}(z)^2 + \operatorname{ReLU}(-z)^2=z^2$.

\begin{corollary}[Irrep-aligned paired tuning curves]
    \label{cor:irrep-aligned-tuning-curves}
    Consider the explicit RNN construction in \cref{thm:explicit-rnn-construction}, with trajectory distribution $\mathbb{P}$ uniform on $G^{k+1}$.
    Let $i_+$ and $i_-$ be two neurons whose labels agree except for $\epsilon_1=+1$ and $\epsilon_1=-1$, respectively, and let $\rho_i$ be their shared irrep.
    Define their paired tuning curve by $s_i(g) := r_{i_+}(g;\mathbb{P}) + r_{i_-}(g;\mathbb{P})$.
    Then, there exist $C_i\in\mathbb{R}$ and $M_i\in\mathbb{C}^{n_{\rho_i}\times n_{\rho_i}}$ such that
    \begin{equation}
        s_i(g)
        =
        C_i+
        \operatorname{Re}\operatorname{Tr}
        \!\left(\rho_i(g)M_i\right).
    \end{equation}
    Consequently, the centered paired tuning curve $\bar s_i(g) = s_i(g)-\frac{1}{|G|}\sum_{g'\in G}s_i(g')$ has Fourier support contained only in $\{\rho_i,\overline{\rho_i}\}$.
\end{corollary}

\begin{proof}
    Fix the pair
    $i_\pm=(\rho,\pm1,\epsilon_2,\delta,k_0,k_1,k_2)$.
    By \cref{eq:tripleprod}, the two contributions to the
    preactivation of $i_+$ are
    \begin{align}
        U_i(a)
        &:=
        {\color{rnnOrange}u_{i_+}}^\top x_{\mathrm{allo}}(a)
        =
        A_u\rel\!\left(
            e^{-\pi\mathfrak{i}\delta/q_\rho}
            \bigl(\widehat{x}_{\mathrm{allo}}^{\mathrm{ref}}[\rho]
            \rho(a)\bigr)[k_0,k_2]
        \right),\\
        V_i(b)
        &:=
        {\color{rnnRed}v_{i_+}}^\top x_{\mathrm{ego}}(b)
        =
        \epsilon_2 A_v\rel\!\left(
            e^{-\pi\mathfrak{i}\delta/q_\rho}
            \rho(b)[k_2,k_1]
        \right).
    \end{align}
    The preactivation of $i_-$ is the negative of that of $i_+$.
    Applying the exact one-step computation with $\mathcal{M}=G$
    and the identity
    $\operatorname{ReLU}(z)^2+\operatorname{ReLU}(-z)^2=z^2$
    gives
    \begin{equation}
        s_i(g)
        =
        \frac{1}{|G|}\sum_{a\in G}
        \left[U_i(a)+V_i(a^{-1}g)\right]^2
        =
        C_i+\frac{2}{|G|}
        \sum_{a\in G}U_i(a)V_i(a^{-1}g),
    \end{equation}
    where $C_i = \frac{1}{|G|}\sum_{a\in G} \left[U_i(a)^2+V_i(a)^2\right]$ is independent of $g$.
    Let $E_{k_1k_2}$ denote the matrix with a single unit entry
    at $(k_1,k_2)$.
    Using $\rho(a^{-1}g)=\rho(a^{-1})\rho(g)$ and cyclicity
    of the trace, the cross term becomes
    \begin{equation}
        \frac{2}{|G|}\sum_{a\in G}U_i(a)V_i(a^{-1}g)
        =
        \rel\operatorname{Tr}\!\left(\rho(g)M_i\right),
    \end{equation}
    with
    \begin{equation}
        M_i
        :=
        \frac{2\epsilon_2 A_v
        e^{-\pi\mathfrak{i}\delta/q_\rho}}{|G|}
        \sum_{a\in G}
        U_i(a)\,E_{k_1k_2}\rho(a^{-1}).
    \end{equation}
    Hence $s_i(g)=C_i+\rel\operatorname{Tr}(\rho(g)M_i)$.
    Centering removes the constant component, leaving Fourier
    support contained in $\{\rho,\overline{\rho}\}$.
\end{proof}

This corollary connects our RNN's irrep organization directly to the Fourier structure of its tuning curves.
It does not guarantee exact irrep support for individual squared-ReLU neurons or for nonuniform transition sampling.
Nevertheless, it motivates irrep selectivity as a quantitative test of whether the algebraic structure remains concentrated in neural tuning.

\section{Angular Path Integration}
\label{app:head-direction}

This appendix specializes the construction in \cref{thm:explicit-rnn-construction} to $G=C_n$ and develops the comparison with the head-direction circuit introduced in \cref{sec:head-direction}.

\subsection{Recurrence Through the Allocentric Population}

The construction admits an equivalent description in which the recurrence is expressed directly over the allocentric population activity.
Since $ {\color{rnnBlue}\mathbf{W}_{\mathrm{mix}}}
={\color{rnnOrange}\mathbf{W}_{\mathrm{in}}}
{\color{rnnGreen}\mathbf{W}_{\mathrm{out}}}$ and
$y^{(t-1)}={\color{rnnGreen}\mathbf{W}_{\mathrm{out}}}h^{(t-1)}$,
the recurrent input satisfies
$ {\color{rnnBlue}\mathbf{W}_{\mathrm{mix}}}h^{(t-1)}
={\color{rnnOrange}\mathbf{W}_{\mathrm{in}}}y^{(t-1)}$.
Consequently, \cref{eq:rnn} becomes the closed recurrence
\begin{equation}
    \label{eq:rnn-allocentric}
    \begin{aligned}
        y^{(0)} &= x_{\mathrm{allo}}(g_0),\\
        y^{(t)} &=
        {\color{rnnGreen}\mathbf{W}_{\mathrm{out}}}
        \sigma\!\left(
            {\color{rnnOrange}\mathbf{W}_{\mathrm{in}}}y^{(t-1)}
            +{\color{rnnRed}\mathbf{W}_{\mathrm{drive}}}
             x_{\mathrm{ego}}(g_t)
        \right),
        \qquad t=1,\ldots,T,
    \end{aligned}
\end{equation}
where $\sigma(z)=(\max\{0,z\})^2$ is applied elementwise.
This recurrence produces the same outputs, $y^{(t)}=x_{\mathrm{allo}}(g_0\cdots g_t)$, while expressing the computation as a feedback loop between the allocentric and hidden populations.
The matrix $ {\color{rnnBlue}\mathbf{W}_{\mathrm{mix}}}$ summarizes this loop; it is not an additional connection in this equivalent description.

\subsection{Fourier Computation on the Circle}

Write $C_n$ additively, with $n\geq3$, angular samples $\vartheta_r=2\pi r/n$, and characters $\rho_k(r)=e^{\mathrm{i}k\vartheta_r}$.
Under our encoding convention $x(g)[r]=x^{\mathrm{ref}}[(r+g)\bmod n]$, the Fourier coefficients satisfy
$\widehat{x(g)}[k]=\widehat{x}^{\mathrm{ref}}[k]e^{\mathrm{i}k\vartheta_g}$.
Let $z_k^{(t)}=\widehat{y^{(t)}}[k]$ and $b_k=\widehat{x}_{\mathrm{ego}}^{\mathrm{ref}}[k]\neq0$ on the retained modes.
For an angular increment $\Delta\theta_t=\vartheta_{g_t}$, composition becomes
\begin{equation}
    \label{eq:angular-fourier-update}
    z_k^{(t)}
    =z_k^{(t-1)}
      \frac{\widehat{x_{\mathrm{ego}}(g_t)}[k]}{b_k}
    =z_k^{(t-1)}e^{\mathrm{i}k\Delta\theta_t}.
\end{equation}
Thus angular path integration is a phase rotation in each Fourier mode.
If $B_1=\widehat{x}_{\mathrm{allo}}^{\mathrm{ref}}[1]\neq0$, the fundamental mode determines heading through
$\theta_t=\arg(z_1^{(t)}/B_1)$ modulo $2\pi$.
Retaining only $k=\pm1$ and projecting the initial code onto these modes therefore preserves heading, but the linear decoder reconstructs only the first-harmonic component.
The $k=0$ mode supplies a baseline; a sharper bump requires higher harmonics.

\paragraph{A direct-product realization.}
For the connectivity comparison, we use a simpler realization of the same Fourier multiplication.
The four sign branches in the squared-ReLU construction implement
\begin{equation}
    \label{eq:angular-product-identity}
    ab=\frac14\sum_{\epsilon_1,\epsilon_2\in\{\pm1\}}
       \epsilon_2\,\sigma\!\left(\epsilon_1(a+\epsilon_2b)\right).
\end{equation}
Thus each quartet can be replaced by one direct-product unit, with the factor four absorbed into its weights.
Writing tildes to distinguish this realization from \cref{eq:rnn-allocentric},
\begin{equation}
    \label{eq:angular-product-recurrence}
    \begin{aligned}
        \widetilde h^{(t)}
        &=\bigl(\widetilde{\mathbf W}_{\mathrm{in}}y^{(t-1)}\bigr)
          \odot\bigl(\widetilde{\mathbf W}_{\mathrm{drive}}
                    x_{\mathrm{ego}}(g_t)\bigr),\\
        y^{(t)}&=\widetilde{\mathbf W}_{\mathrm{out}}\widetilde h^{(t)}.
    \end{aligned}
\end{equation}
This removes the indices $\epsilon_1,\epsilon_2$ without changing the decoded update on the retained Fourier modes.

For $q\geq3$, the product units are indexed by $(k,\delta)$, with $\delta=0,\ldots,q-1$.
Writing $\phi_\delta=\pi\delta/q$ and $A=(4/(qn))^{1/3}$, their weights are
\begin{equation}
    \label{eq:angular-sinusoidal-weights}
    \widetilde u_{k,\delta}[r]=A\cos(k\vartheta_r+\phi_\delta),
    \qquad
    \widetilde w_{k,\delta}[r]=A\cos(k\vartheta_r+2\phi_\delta),
\end{equation}
where $\widetilde u_{k,\delta}^{\mathsf T}$ is a row of
$\widetilde{\mathbf W}_{\mathrm{in}}$ and
$\widetilde w_{k,\delta}$ is a column of
$\widetilde{\mathbf W}_{\mathrm{out}}$.
The scale $A$ is $4^{1/3}$ times the sign-free weight scale in the squared-ReLU construction.
For the figure, we choose $x_{\mathrm{ego}}^{\mathrm{ref}}[r]=\mathbf{1}_{\{r=0\}}$, so $b_k=1$ and
\begin{equation}
    \label{eq:angular-shared-encoder}
    \widetilde{\mathbf W}_{\mathrm{drive}}
    =\widetilde{\mathbf W}_{\mathrm{in}},
    \qquad
    x_{\mathrm{ego}}(g_t)[r]=\mathbf{1}_{\{r=-g_t\pmod n\}}.
\end{equation}
For $k=\pm1$, these input weights extract phase-shifted real projections of the heading coefficient, motivating the comparison with sinusoidal EPG-to-$\Delta7$ connectivity.

\subsection{A Proposed Circuit Correspondence}

The allocentric recurrence suggests the functional correspondence in \cref{tab:angular-correspondence}.
%

\begin{figure}[H]
    \vspace{-0.25cm}
    \centering
    \includegraphics[width=0.8\linewidth]{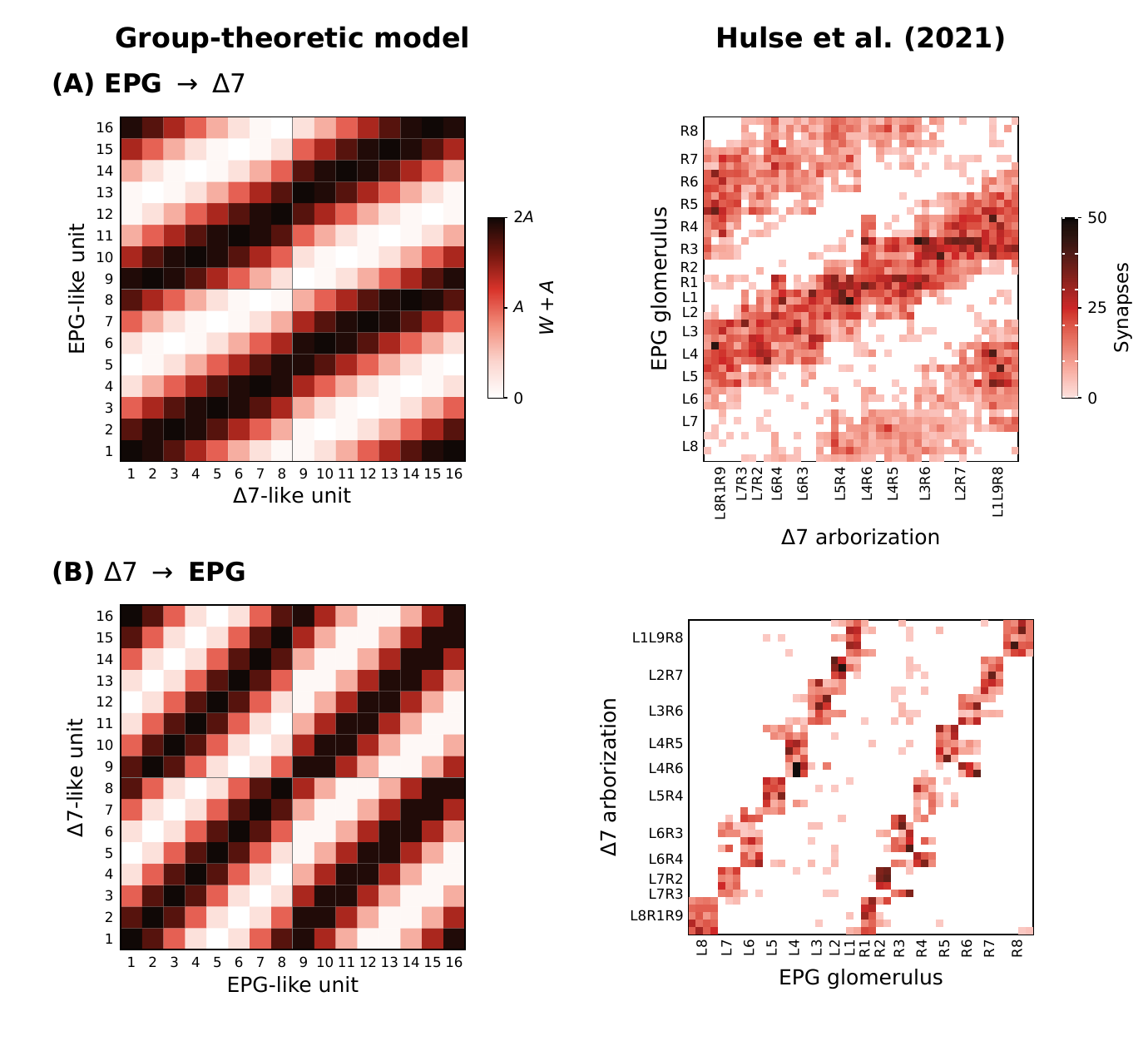}
    \vspace{-0.75cm}
    \caption{\textbf{Sinusoidal connectivity for angular path integration.}
    Model weights (left) and anatomical connectivity from \citet[Fig.~20C]{hulse2021connectome} (right).
    \textbf{(A)} EPG-to-$\Delta7$ input profiles.
    \textbf{(B)} Return connectivity: model weights are broad sinusoids, whereas anatomical $\Delta7$ outputs are more spatially targeted.
    Rows are presynaptic and columns postsynaptic.
    The model uses $n=16$, $q=8$, and $k=\pm1$, showing all $16$ direct-product units from \cref{eq:angular-product-recurrence} in place of the $64$ squared-ReLU units.
    Units are ordered as $(k,\delta)=(-1,0),\ldots,(-1,7),(1,7),\ldots,(1,0)$, and allocentric positions as $r=0,2,\ldots,14,1,3,\ldots,15$, consistently across both directions.
    Model tick labels $1$--$16$ denote display positions, not anatomical identities.
    Colors show $\widetilde{\mathbf W}_{\mathrm{in}}^{\mathsf T}+A$ (top) and $\widetilde{\mathbf W}_{\mathrm{out}}^{\mathsf T}+A$ (bottom); the offset $A$ is for display only, and the recurrence uses signed weights.
    Anatomical panels retain the original cell ordering and synapse-count colors.
    Scales are shared within each column.}
    \label{fig:angular-correspondence}
\end{figure}

\begin{table}[ht]
    \centering
    \renewcommand{\arraystretch}{1.15}
    \begin{tabular}{@{}p{0.27\linewidth}p{0.68\linewidth}@{}}
        \toprule
        Model component & Proposed interpretation\\
        \midrule
        $y^{(t)}$ & EPG-like allocentric heading code.\\
        $h^{(t)}$ or $\widetilde h^{(t)}$ & A $\Delta7$-like Fourier-processing population.\\
        $ {\color{rnnOrange}\mathbf{W}_{\mathrm{in}}}$ &
            EPG-to-$\Delta7$ input profiles.\\
        $ {\color{rnnGreen}\mathbf{W}_{\mathrm{out}}}$ &
            $\Delta7$-to-EPG output profiles.\\
        $ {\color{rnnRed}\mathbf{W}_{\mathrm{drive}}}x_{\mathrm{ego}}(g_t)$ &
            Effective PEN-mediated movement drive.\\
        \bottomrule
    \end{tabular}
    \caption{\textbf{Functional correspondence between the angular RNN and the head-direction circuit.}
    The same roles apply to the direct-product realization. These are functional assignments, not one-to-one identifications of model units or pathways with biological neurons and synapses.}
    \label{tab:angular-correspondence}
\end{table}
\vspace{-0.25cm}
The strongest anatomical correspondence is in the input weights: EPG inputs to $\Delta7$ neurons have broad, approximately cosine-shaped profiles \citep[Fig.~20C,D]{hulse2021connectome}.
Our return weights are also sinusoidal, whereas anatomical $\Delta7$ outputs target specific bridge glomeruli \citep[Fig.~20C]{hulse2021connectome}.
The direct-product realization uses signed activities and multiplicative interactions; it is a computational comparison, not a proposed biophysical mechanism for $\Delta7$ neurons.
The model input and return weights are compared with these anatomical profiles in \cref{fig:angular-correspondence}.

\section{Planar Path Integration}
\label{app:SE2-grid}
\label{app:planar-navigation}
\label{app:experiment-planar}

This appendix provides the geometric analysis and simulation details supporting the planar-navigation results in \cref{sec:grid-cell-phenomenology}.
We describe the navigation group and simulation setup (\cref{app:planar-group,app:planar-setup}), assess path-integration accuracy and robustness (\cref{app:planar-robustness}), and then examine module orientation and spacing, single-cell tuning, and population geometry (\cref{app:module-geometry,app:planar-cell-types,app:planar-population-geometry}).

\subsection{Navigation Group and Lattice Geometry}
\label{app:planar-group}

\begin{figure}[H]
    \centering
    \includegraphics[width=\linewidth]{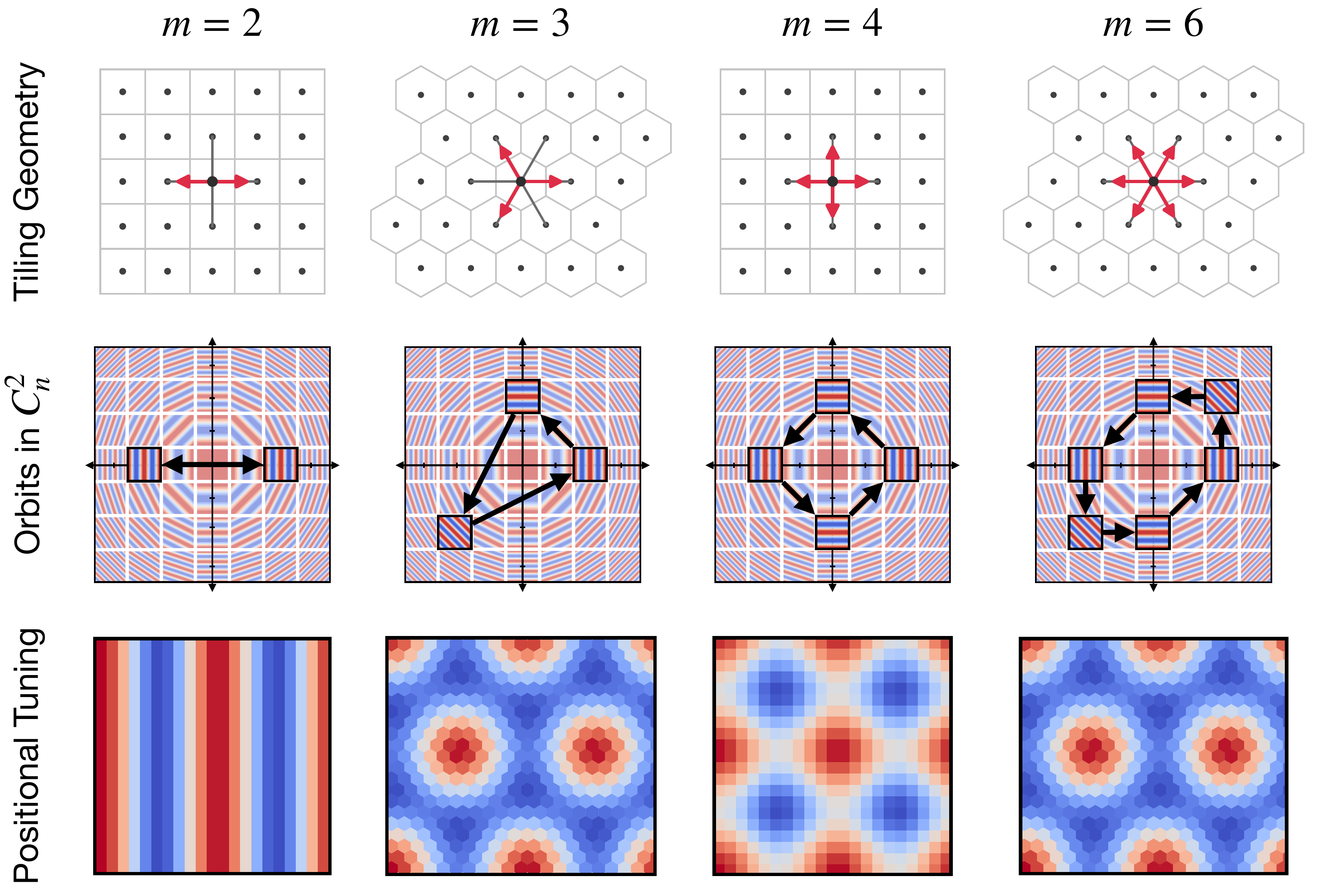}
    \caption{\textbf{Tiling geometry, heading order, and spatial tuning.}
        Columns compare $G=C_n^2\rtimes C_m$ for $m=2,3,4,6$.
        \textbf{Top row:} Local neighborhoods and forward directions.
        Dots mark position states, gray segments connect neighboring states, and red arrows show one-step forward translations.
        The cases $m=2,4$ share a square tiling, with two opposite or four forward directions, respectively.
        The cases $m=3,6$ share a hexagonal tiling, with three alternating or six forward directions, respectively.
        \textbf{Middle row:} Orbits of Fourier modes of $C_n^2$ under $C_m$ rotations, which underlie the irreps of $C_n^2\rtimes C_m$.
        Boxes highlight the modes in each selected orbit, and arrows indicate the action of the rotation generator.
        \textbf{Bottom row:} Corresponding spatial patterns, showing bands for $m=2$, square periodicity for $m=4$, and hexagonal periodicity for $m=3,6$.
    }
    \label{fig:tiling-geometry}
\end{figure}

For planar navigation we use the group $G=C_n^2\rtimes C_m$.
Here $C_n^2$ represents positions and $C_m$ represents headings, acting by lattice-preserving rotations.
The crystallographic restriction permits nontrivial heading orders $m\in\{2,3,4,6\}$.
\Cref{fig:tiling-geometry} compares lattice geometry and spatial tuning for different choices of $m$.
The top row shows square position lattices for $m=2,4$ and triangular position lattices for $m=3,6$, with arrows indicating the forward step at each heading.
The triangular lattices are drawn as the centers of hexagonal cells.

Spatial irreps are built from rotation orbits of Fourier modes of $C_n^2$ (\cref{app:semidirect}), shown in the middle row.
These modes have the same wavelength and directions related by heading rotations.
Their superposition produces the spatial patterns illustrated in the bottom row: bands for $m=2$, square periodicity for $m=4$, and hexagonal periodicity for $m=3,6$.
Unless otherwise stated, our experiments use $m=6$.

\subsection{Simulation Setup and Trajectory Generation}
\label{app:planar-setup}

In the two-dimensional path-integration experiments shown in Fig.~\ref{fig:grid-cell-phenomenology}, we use
\[
G=C_n^2\rtimes C_6,
\qquad n=21,
\]
with initial pose \(g_0 = (2,2,0)\). The resulting group contains \(6n^2=2{,}646\) position--heading states. We use the exact, fixed-weight RNN construction with \(q_\rho=3\), a squared-ReLU nonlinearity, and all irreps retained.
A public repository containing the code used to run these experiments is available at 
\url{https://github.com/geometric-intelligence/grids-and-groups}.

\paragraph{Reference population codes.}
We construct \(x_{\mathrm{allo}}^{\mathrm{ref}}\) as a periodic Gaussian bump on the triangular spatial lattice, centered at \((2,2)\) with width \(\sigma=1\). Its amplitudes across the six headings are $(1.0,\,0.8,\,0.4,\,0.2,\,0.4,\,0.8).$
Thus, the allocentric reference code is localized in position and nonuniform in heading.

\begin{figure}[H]
    \centering
    \includegraphics[width=\linewidth]{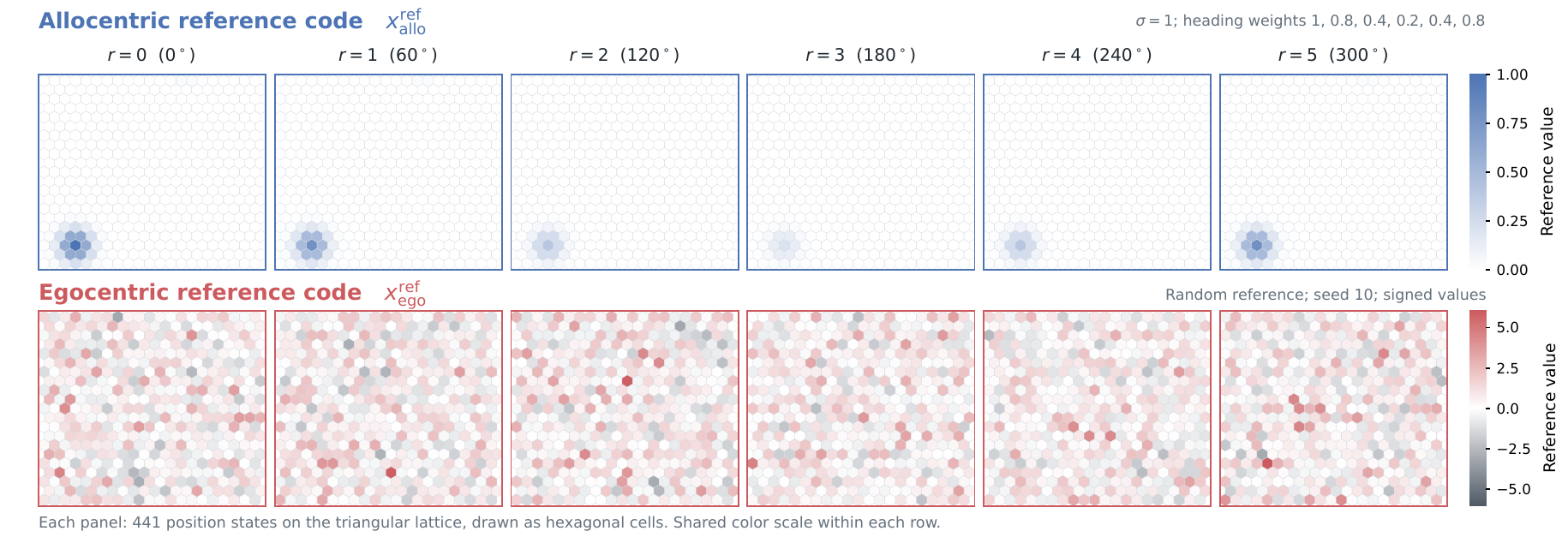}
    \caption{\textbf{Allocentric and egocentric reference population codes.}
    Each column corresponds to one of six headings, with hexagonal cells representing position states on the triangular lattice.
    \textbf{Top:} The allocentric reference code $x_{\mathrm{allo}}^{\mathrm{ref}}$ is a localized spatial bump with heading-dependent amplitude.
    \textbf{Bottom:} The egocentric reference code $x_{\mathrm{ego}}^{\mathrm{ref}}$ is a random signal chosen to have invertible Fourier blocks.
    Color scales are shared within each row; negative egocentric values are shown in gray.
    }
    \label{fig:reference-codes}
\end{figure}

We construct $x_{\mathrm{ego}}^{\mathrm{ref}}$ as a random signal using seed \(10\). Each candidate is sampled as the sum of a Gaussian vector and one half of a squared Gaussian vector. We resample until its Fourier coefficient \(\widehat{x}_{\mathrm{ego}}^{\mathrm{ref}}[\rho]\) is invertible for every retained irrep, using a minimum singular-value threshold of \(10^{-5}\). Invertibility is required by the closed-form construction of the drive weights. No spatial or directional interpretation is assigned to this reference vector.
We visualize these reference codes in \cref{fig:reference-codes}.

\paragraph{Trajectory generation.}
We use two trajectory distributions for different purposes. The illustrative trajectory is forward-biased and uses nonperiodic boundaries. At each step, the model samples a turn and then a body-relative translation. The translation probabilities are $0.05$ for staying still, $0.625$ for moving forward, $0.1175$ for each forward-oblique direction, $0.0125$ for each backward-oblique direction, and $0.065$ for moving backward. Left and right turns each have probability $0.12$, with turn persistence $0.275$. Candidate movements that leave the arena are excluded, and movements toward nearby walls are downweighted. The displayed trajectory uses $143$ updates and random seed $3$.

For the empirical tuning calculation, we instead use periodic boundaries and sample uniformly from the 21 local movements. Each trajectory contains $110$ updates, of which the first $10$ are discarded. Independent trajectories are accumulated until the requested numbers of retained samples,
\[
T\in\{10{,}000,\,100{,}000,\,500{,}000\},
\]
have been obtained. These empirical estimates are compared with the exact local one-step averages described below.

\subsection{Path-Integration Accuracy and Robustness}
\label{app:planar-robustness}

\paragraph{Integration accuracy.}
In the absence of noise, the exact RNN construction tracks the allocentric code associated with the cumulative group element.

\paragraph{Accumulated error of path integration over time.}

\begin{figure}[H]
    \centering
    \includegraphics[width=\linewidth]{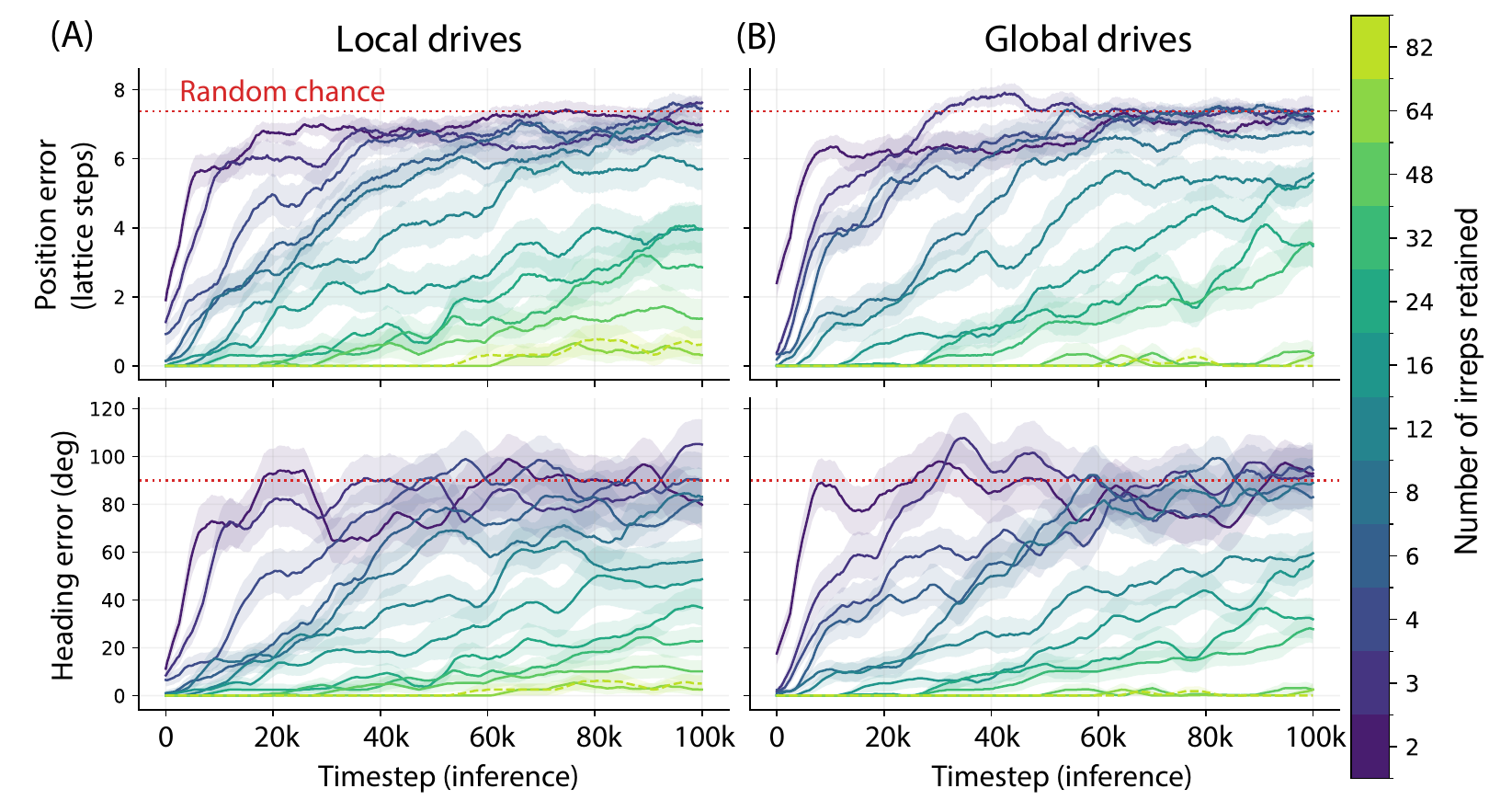}
    \caption{\textbf{Tracking accumulated error over time under hidden-state noise.} Position error (top) and heading error (bottom) over $100{,}000$ timesteps with local drives (A; sampled uniformly from 21 local movements) or global drives (B; sampled uniformly from all group elements). Colors indicate the number of irreps retained, selected by descending allocentric Fourier power. At every update, independent Gaussian noise is added to each hidden activation with standard deviation $0.5\%$ of the network's noiseless hidden root-mean-square (RMS). Curves and shading show the mean $\pm$ one SEM (standard error of the mean) across $24$ trajectories, smoothed by applying a centered 51-checkpoint moving average to each trajectory. Red dotted lines indicate expected errors for a uniformly random pose.}
    \label{fig:error-noise}
\end{figure}

We extend the planar navigation simulations discussed in Section~\ref{sec:grid-cell-phenomenology} by varying the number of retained irrep modules. Without noise, all tested networks with at least two irreps decode position and heading exactly over $100{,}000$ timesteps. Small hidden-state perturbations, in the form of isotropic Gaussian noise added independently at every timestep (standard deviation $0.5\%$ of the noiseless network's hidden state root-mean-square), reveal differences in tracking accuracy: retaining more irreps generally delays error accumulation under both local and global drives (Fig.~\ref{fig:error-noise}). Networks retaining fewer irreps approach chance performance, while those retaining more remain accurate for longer.

\subsection{Grid Module Orientation and Spacing}
\label{app:module-geometry}

\begin{figure}[!ht]
    \centering
    \includegraphics[width=\linewidth]{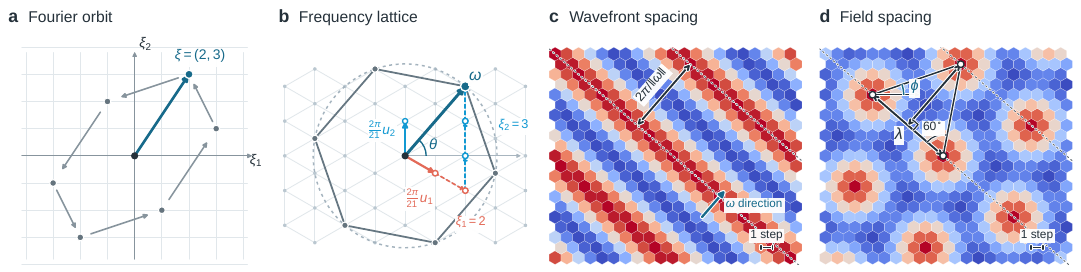}
    \caption{\textbf{From a Fourier orbit to grid orientation and spacing in $C_{21}^2\rtimes C_6$.}
    \textbf{a}, The orbit of $\xi=(2,3)$ in centered frequency labels (local view).
    \textbf{b}, Physical wavevectors on their frequency lattice (local view), generated by $(2\pi/n)u_1,(2\pi/n)u_2$. The highlighted path takes two red steps and three blue steps to reach $\omega$ at the node indexed by $(2,3)$. Every orbit vector ends on a frequency-lattice point.
    \textbf{c}, The norm of this same wavevector determines the wavefront period; the teal arrow indicates its direction.
    \textbf{d}, The phase-aligned six-wave sum, with field spacing $\lambda$ and grid orientation $\phi$; the triangle's altitude equals the period in \textbf{c}. Here $\theta=49.1^\circ$ and $\phi=\theta-30^\circ=19.1^\circ$.
    Both spatial maps show all $441$ positions as unit-spaced hexagonal cells, using the same normalized color scale. Outlined points mark exact field centers on this lattice.}
    \label{fig:module-geometry}
\end{figure}

As argued in \cref{sec:grid-cell-phenomenology}, a grid module in our framework corresponds to a group of neurons tuned to the same irrep of $G=C_n^2\rtimes C_m$ when $m \in \{3,6\}$.
Here we explain how the irrep determines the grid module's orientation and spacing, the two properties used by \citet{stensola2012entorhinal} to characterize grid modules.
Figure~\ref{fig:module-geometry} follows one example with $n=21$ and $m=6$ from its Fourier orbit to its firing fields.
Throughout this section we will assume $m = 6$.

\subsubsection{Orientation}
\label{app:grid-orientation}

Within a module, all neurons share the same orientation.
To see why, recall from \cref{sec:spec_disc_iso} that an irrep is specified by the orbit of a frequency $\xi\in C_n^2$, consisting of its rotated copies $R^j\xi$, $j=0,\dots,5$ (Fig.~\ref{fig:module-geometry}a).
Here $R=A^{-\top}$, where $A$ is the matrix through which the rotation generating $C_6$ acts on positions $a\in C_n^2$.
The tuning curve of every neuron in the corresponding module is built from these same six waves (cf.~\eqref{eq:cosgrid}), with phases $\eta_i$ that set the locations of the firing fields.

To relate this orbit to orientation in the plane, first fix the two unit movement steps $e_1=(1,0)$ and $e_2=(1/2,\sqrt3/2)$ of the triangular position lattice.
A position $a=(a_1,a_2)$ in $C_n^2$ then corresponds to the arena position $x=a_1e_1+a_2e_2$.
The frequency labels $\xi_i$ specify phase increments $2\pi\xi_i/n$ along these movement directions, so the physical wavevector must satisfy $\omega\cdot e_i=2\pi\xi_i/n$.
Writing $\xi$ as the integer pair $(\xi_1,\xi_2)$ giving the slowest wave,\footnote{Frequencies are defined modulo $n$. We choose the integer representative with the smallest physical wavevector norm and rotate this representative consistently. The choice is among equivalent representatives, not among the six rotated waves, which have equal norm.} this determines
\begin{equation}
    \label{eq:physical-wavevector}
    \omega=\frac{2\pi}{n}(\xi_1u_1+\xi_2u_2),
    \qquad u_i\cdot e_j=\delta_{ij}.
\end{equation}
Here $u_1,u_2$ are the dual vectors: $u_1$ is perpendicular to $e_2$, $u_2$ is perpendicular to $e_1$, and each is normalized by $u_i\cdot e_i=1$.
Both the movement vectors and their duals remain fixed across modules.

Mapping the orbit into the plane in this way gives six equally long wavevectors separated by $60^\circ$ (Fig.~\ref{fig:module-geometry}b).
The background points in this panel form the \emph{frequency lattice}: each point represents an allowed wave over the position lattice shown in panels \textbf{c,d}.
Viewed as a pattern in the plane, each tuning curve therefore repeats over a triangular lattice determined by the orbit, which sets the orientation.
The wavefronts run along rows of firing fields and are perpendicular to $\omega$.
Thus, if $\theta$ is the angle of $\omega$ from the horizontal, the grid orientation is $\phi=(\theta+\pi/2)\bmod(\pi/3)=(\theta-\pi/6)\bmod(\pi/3)$: the perpendicular relation appears as a $30^\circ$ offset because equivalent field rows occur every $60^\circ$.
Between modules, orientation is not shared in general: different irreps can give wavevectors pointing in different directions relative to the fixed movement axes, rotating the corresponding grids.

\subsubsection{Spacing}
\label{app:hexagonal_grid_spacing}

Besides its orientation, a grid module is characterized by its \emph{spacing}, defined as the distance between neighboring firing fields \citep{stensola2012entorhinal}.
Like the orientation, in our framework, since all neurons in a module share the same pattern up to a translation, the spacing is a property of the module, and hence of its irrep.

To compute it, first take the length of the physical wavevector.
The dual vectors $u_1,u_2$ have norm $2/\sqrt3$ and angle $2\pi/3$ between them, giving
\[
    \|\omega\|=\frac{4\pi\sqrt{q(\xi)}}{\sqrt3\,n},
    \qquad
    q(\xi):=\xi_1^2-\xi_1\xi_2+\xi_2^2.
\]
Since applying $R$ rotates the physical wavevector without changing its length, $q(R^j\xi)=q(\xi)$ for $j=0,\ldots,5$.
Thus $q$ is constant on each Fourier orbit, and all six waves in the corresponding irrep have the same wavelength.
One full phase cycle therefore spans a distance $2\pi/\|\omega\|=\sqrt3\,n/(2\sqrt{q(\xi)})$ in the direction normal to the wavefronts (Fig.~\ref{fig:module-geometry}c).
This wavelength is the separation between neighboring rows of firing fields.

To obtain the distance between the fields themselves, consider three neighboring field centers, which form an equilateral triangle of side $\lambda$ (Fig.~\ref{fig:module-geometry}d).
Its altitude is the distance between neighboring rows, namely $(\sqrt3/2)\lambda$.
Equating this distance with the wavelength gives
\begin{equation}
    \label{eq:grid-spacing}
    \lambda=\frac{n}{\sqrt{q(\xi)}}.
\end{equation}
For the illustrated example, $q(2,3)=7$, so the wavefront separation is approximately $6.87$ movement steps and the field spacing is $21/\sqrt7\approx7.94$ steps.
Mathematically, $q$ is the Eisenstein norm of $\xi$.
It can attain only certain positive values: $1,3,4,7,9,12,13,\ldots$
The spacings available to grid modules therefore form a discrete set, determined only by the geometry of the triangular lattice and the spatial resolution $n$.
We restrict this description to grids that are coarse compared to the position lattice, with spacing greater than two movement steps: $q<n^2/4$.
Finer grids approach the resolution of the lattice, where the counts below no longer apply.

\paragraph{Modules with equal spacing.}
So far, we have counted each spacing once.
However, $q$ need not distinguish different orbits, so a spacing can be shared by more than one irrep, and hence by more than one module.

\begin{wraptable}{r}{0.36\textwidth}
    \centering
    \small
    \setlength{\tabcolsep}{3pt}
    \renewcommand{\arraystretch}{1.15}
    \begin{tabular*}{\linewidth}{@{\extracolsep{\fill}}lrr@{}}
    \toprule
    $\xi$ & $q(\xi)$ & $\lambda$ \\
    \midrule
    $(0,1)$ & 1 & 21.000 \\
    $(1,2)$ & 3 & 12.124 \\
    $(0,2)$ & 4 & 10.500 \\
    $(1,3),\ (2,3)$ & 7 & 7.937 \\
    $(0,3)$ & 9 & 7.000 \\
    $(2,4)$ & 12 & 6.062 \\
    $(1,4),\ (3,4)$ & 13 & 5.824 \\
    $(0,4)$ & 16 & 5.250 \\
    $(2,5),\ (3,5)$ & 19 & 4.818 \\
    $(1,5),\ (4,5)$ & 21 & 4.583 \\
    \bottomrule
    \end{tabular*}
\end{wraptable}

\begin{figure}[t]
    \centering
    \includegraphics[width=\linewidth]{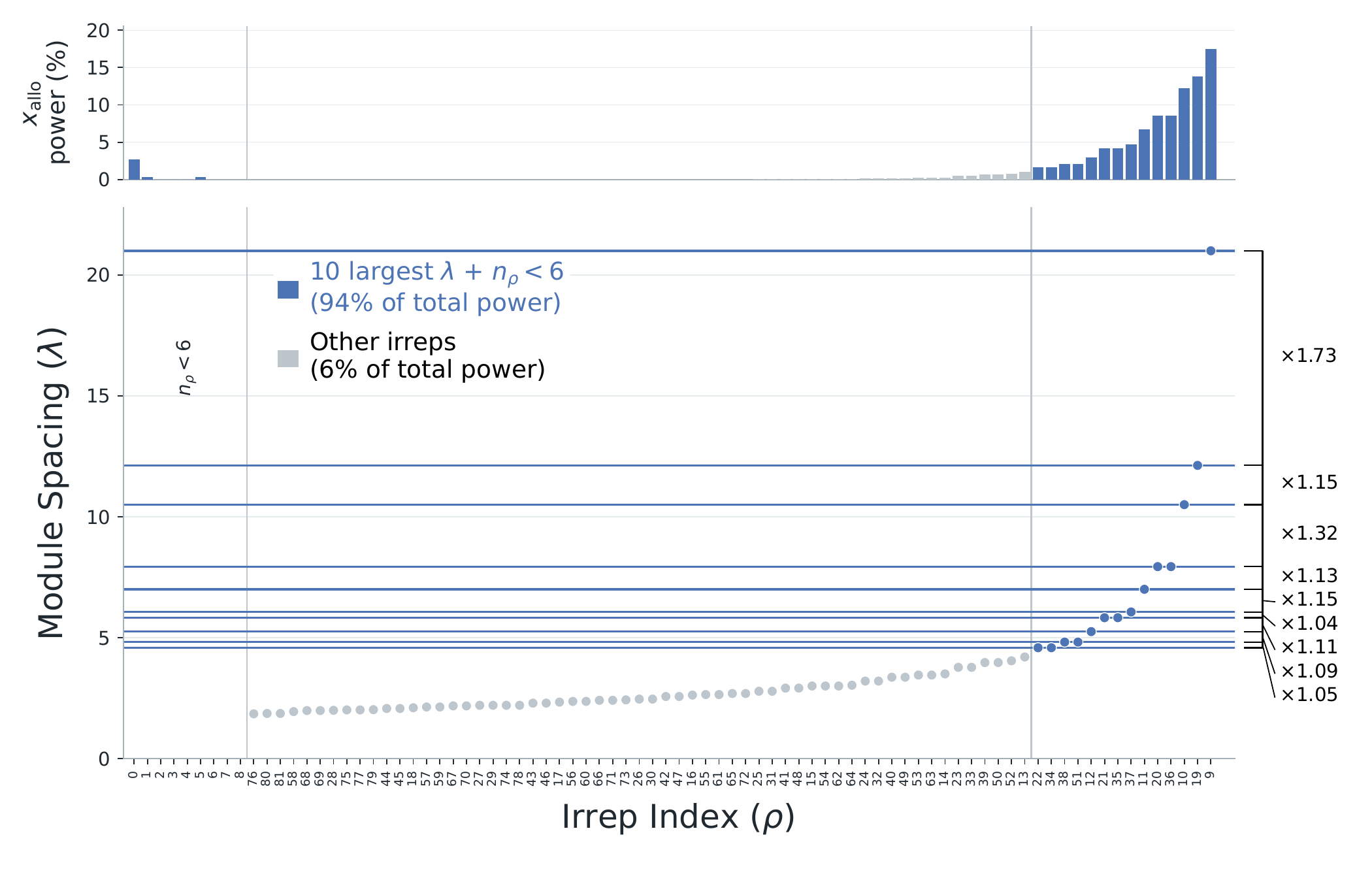}
    \vspace{-0.25cm}
    \caption{\textbf{Module spacing and allocentric power across irreps.}
    Results for $G=C_{21}^2\rtimes C_6$ with the $x_{\mathrm{allo}}^{\mathrm{ref}}$ used in \cref{fig:grid-cell-phenomenology}.
    The $n_\rho<6$ irreps are placed first and the remaining irreps ordered by increasing lattice spacing.
    \textbf{Top:} Percentage of the total power of $x_{\mathrm{allo}}^{\mathrm{ref}}$ in each irrep.
    \textbf{Bottom:} Module spacings $\lambda=n/\sqrt{q}$, with spacings for $n_\rho<6$ omitted.
    Irreps at the ten largest distinct spacings, together with all $n_\rho<6$ irreps, account for $94\%$ of total power (blue); the remaining irreps account for $6\%$ (gray).
    Horizontal lines mark these ten spacings, and brackets show ratios between consecutive spacings (larger/smaller).
    Distinct irreps can share the same spacing.
    }
    \label{fig:irrep-spacing-power}
    \vspace{-0.25cm}
\end{figure}

The first example is $q=7$, which arises from $\xi=(1,3)$ and $\xi=(2,3)$, belonging to different $C_6$ orbits.
The table on the right lists one frequency representative for each irrep at the ten largest distinct spacings, with $\lambda$ in movement steps for $n=21$.
Each row gives a distinct spacing, and each listed pair represents a different $C_6$ orbit, with its representative chosen to satisfy $0\le\xi_1<\xi_2$.
Distinct grids with the same spacing always differ in orientation, since a wave is fully determined by its wavelength and direction.
Since the rotations of $C_6$ group the pairs with a given $q$ into sets of six, each forming one irrep, the number of irreps with spacing $\lambda=n/\sqrt{q}$ is the number of $(\xi_1,\xi_2) \in \mathbb{Z}^2$ satisfying $q(\xi)=q$, divided by six.
A classical result from number theory on the hexagonal lattice \citep[p.~111]{conway1999sphere} states that the number of such pairs is
\begin{equation}
    \label{eq:irrep-count}
    6\sum_{d\mid q}\chi_{-3}(d),
    \qquad
    \chi_{-3}(d)=
    \begin{cases}
        0, & 3\mid d,\\
        1, & d\equiv1\pmod{3},\\
        -1, & d\equiv2\pmod{3}.
    \end{cases}
\end{equation}
Dividing by six gives the number of irreps at each spacing.
Note that for $m=6$, among the five largest spacings, only one ($q=7$) is shared. 
Shared spacings become more frequent as the grid becomes finer.
As shown in \cref{fig:irrep-spacing-power}, irreps at the ten largest distinct spacings, together with the irreps with $n_\rho<6$, account for $94\%$ of the Fourier power of the allocentric reference code used in our simulations.

\subsubsection{Spacing ratios}
\label{app:spacing-ratios}

Experimental recordings reveal distinct grid-cell modules whose characteristic spacings follow an approximately geometric progression on average \citep{stensola2012entorhinal}.
Counting each distinct spacing once, sort the possible values of $q$ in increasing order, $q_1<q_2<\cdots$, and write $\lambda_j=n/\sqrt{q_j}$.
The ratio between two consecutive distinct spacings is then
\begin{equation}
    r_j=\frac{\lambda_j}{\lambda_{j+1}}=\sqrt{\frac{q_{j+1}}{q_j}},
\end{equation}
which does not depend on $n$. When the reference allocentric code is a smooth bump, as in our simulations, its power is concentrated at low frequencies, so the modules with the largest spacings carry most of it.
We therefore summarize the $K-1$ ratios between the first $K$ distinct spacings, for $K\ge2$, by their arithmetic mean and population standard deviation:
\begin{equation}
    \bar r_K=\frac{1}{K-1}\sum_{j=1}^{K-1}r_j,
    \qquad
    s_K^2=\frac{1}{K-1}\sum_{j=1}^{K-1}(r_j-\bar r_K)^2.
\end{equation}

\begin{wraptable}{r}{0.40\textwidth}
\vspace{-0.5cm}
\small
\setlength{\tabcolsep}{4pt}
\renewcommand{\arraystretch}{1.15}
\begin{tabular*}{\linewidth}{@{\extracolsep{\fill}}rrrr@{}}
\toprule
$K$ & $r_{K-1}$ & $\bar r_K$ & $s_K$ \\
\midrule
2  & 1.732 & 1.732 & ---   \\
3  & 1.155 & 1.443 & 0.289 \\
4  & 1.323 & 1.403 & 0.242 \\
5  & 1.134 & 1.336 & 0.240 \\
6  & 1.155 & 1.300 & 0.227 \\
7  & 1.041 & 1.257 & 0.228 \\
8  & 1.109 & 1.235 & 0.218 \\
9  & 1.090 & 1.217 & 0.209 \\
10 & 1.051 & 1.199 & 0.204 \\
\bottomrule
\end{tabular*}
\vspace{-0.75cm}
\end{wraptable}
Here $K$ counts distinct spacings, not irreps, so shared spacings enter only once.
The table on the right shows the new ratio $r_{K-1}$ added with the $K$-th spacing, the cumulative mean $\bar r_K$, and the standard deviation $s_K$ (shown when at least two ratios are available).

Notice that the first three or four spacings yield mean ratios near $1.4$, close to the experimental estimate of $1.42\pm0.17$ from \citet{stensola2012entorhinal}, as reanalyzed by \citet{wei2015principle}, although with a larger spread.
As we increase the number of spacings, with $n$ large enough to resolve them, we see that the mean tends towards $1.0$.

\paragraph{Relationship to spectral peak selection.}
Our spacing ratios share two features with the prediction of \citet{khona2025global}: independence from the overall spatial scale and an approach to unity for finer grids.
Their peak-selection mechanism combines interactions of fixed and smoothly varying widths to select nearly equally spaced spatial frequencies, yielding approximate ratios $(\ell+1+\alpha)/(\ell+\alpha)$, where $\ell$ indexes consecutive spectral peaks and $\alpha$ depends on the shape of the fixed-width interaction.
A direct connection arises within harmonic families of our irreps: for a nonzero frequency $\xi_0$, its harmonics $\xi_\ell=\ell\xi_0$ satisfy $q(\xi_\ell)=\ell^2q(\xi_0)$, so their spacings decrease as $\lambda_\ell=\lambda_0/\ell$, where $\lambda_0=n/\sqrt{q(\xi_0)}$.
Consequently, successive members of this harmonic family have spacing ratios $\lambda_\ell/\lambda_{\ell+1}=(\ell+1)/\ell$ within the coarse-grid regime.
This recovers their prediction for $\alpha=0$, but applies to a selected family rather than the full sequence of distinct spacings considered above.
The two accounts may therefore be complementary: the group structure determines the available spatial modes, while spectral peak selection could determine which irreps are expressed.

\subsection{Single-Cell Tuning and Cell-Type Statistics}
\label{app:planar-cell-types}

\begin{figure}[t]
    \centering
    \includegraphics[width=\linewidth]{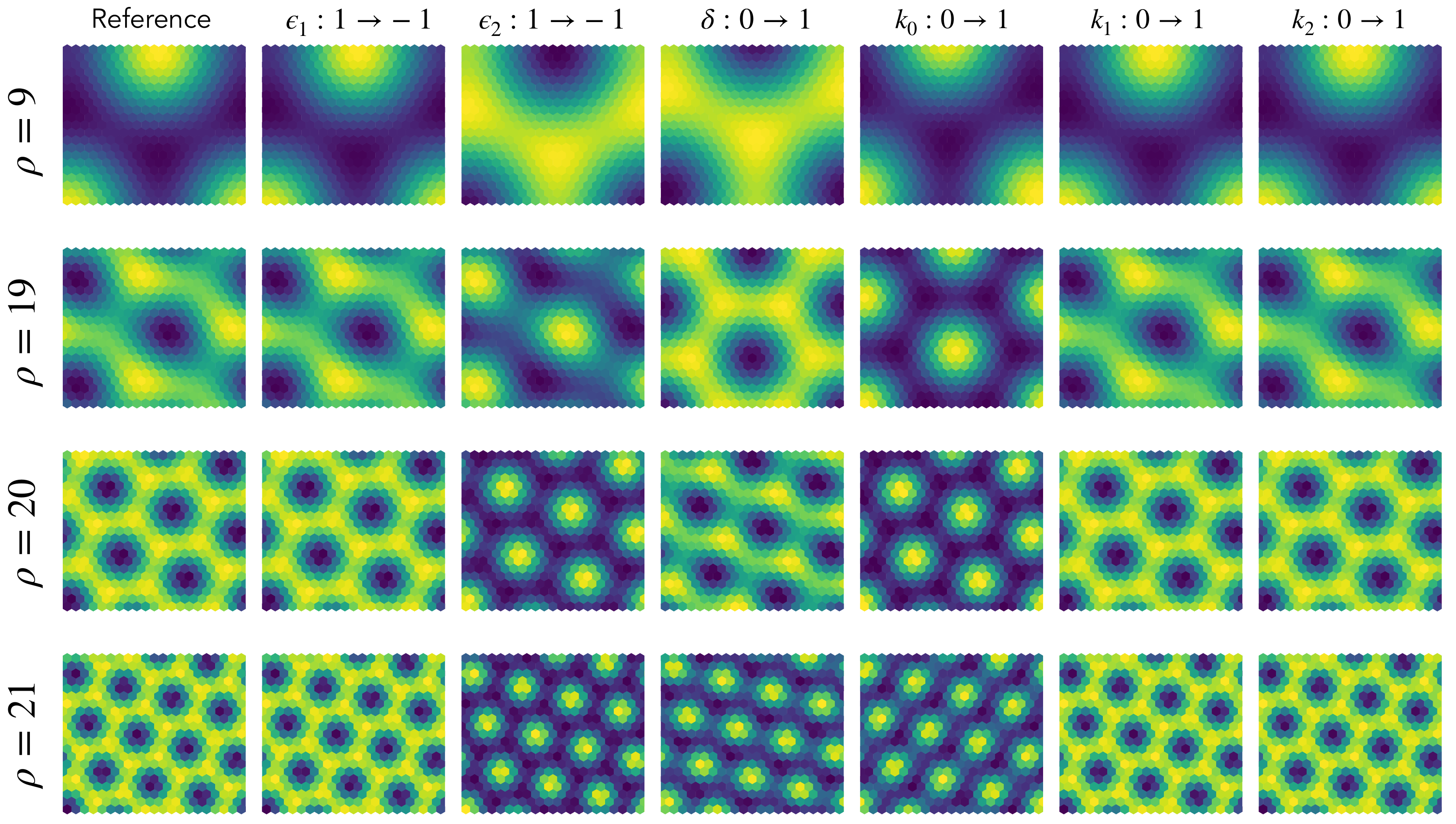}
    \caption{\textbf{Effect of neuron labels on spatial tuning.}
    Exact local one-step tuning curves, averaged over heading, for $G=C_n^2\rtimes C_6$ with $n=21$.
    Rows show four irrep modules, labeled $\rho=9,19,20,21$.
    The first column shows a reference neuron with $\epsilon_1=\epsilon_2=+1$ and $\delta=k_0=k_1=k_2=0$; subsequent columns change one label at a time as indicated.
    In these examples, flipping $\epsilon_2$ exchanges peaks and troughs, while changing $\delta$ or $k_0$ alters the spatial pattern.
    The displayed changes to $\epsilon_1$, $k_1$, and $k_2$ leave the normalized maps unchanged.
    Each tuning curve is normalized independently for visualization.
    }
    \label{fig:different-m-tuning}
    \label{fig:neuron-label-effects}
\end{figure}

\paragraph{Empirical and exact tuning.}
Empirical tuning curves are estimated by averaging a neuron's activity over visits to each position--heading state.
For the exact RNN construction, hidden activity depends only on the predecessor state and the current movement, so tuning can also be computed directly by averaging over one-step transitions into the target state.
The movement distribution determines how these transitions are weighted.

\paragraph{Local versus global averaging.}
We use two movement sets. The local set contains the Cartesian product of seven body-frame translations---staying still and moving to one of the six neighboring lattice sites---with three heading changes, \(-60^\circ\), \(0^\circ\), and \(+60^\circ\). It therefore contains \(21\) movements. The global set is \(\mathcal{M}=G\) and contains all \(2{,}646\) possible movements.

Local one-step tuning is the appropriate limit for trajectories whose updates are sampled uniformly from the 21 local movements. Global tuning instead averages uniformly over every possible factorization of a target pose. It is a different transition distribution, not simply a longer local trajectory. In Fig.~\ref{fig:grid-cell-phenomenology}, the empirical and single-cell panels use local tuning, while the population-geometry panel uses global tuning.

\paragraph{Effects of neuron labels.}
Each hidden neuron is indexed by $(\rho,\epsilon_1,\epsilon_2,\delta,k_0,k_1,k_2)$.
The irrep \(\rho\) determines the underlying spatial-frequency orbit and therefore the module's spatial scale and lattice orientation. The signs \(\epsilon_1,\epsilon_2\) select the sign-paired features described below. The phase index \(\delta\in\{0,1,2\}\) and the matrix index \(k_0\) change the phase of the spatial map and generally translate it within the periodic arena.

These labels do not provide a universal Cartesian coordinate system for translation. In particular, the relation between \((\delta,k_0)\) and the observed \(x\)- and \(y\)-shifts depends on the irrep. Our sweeps did not identify a single one-to-one rule that applies across modules.

The remaining indices \(k_1\) and \(k_2\) affect the internal matrix coefficients used by the construction but do not change the normalized positional marginal at fixed \((\rho,\epsilon_1,\epsilon_2,\delta,k_0)\). Across the four six-dimensional irreps tested, the largest normalized shape discrepancy produced by varying \(k_1\) and \(k_2\) was below \(3\times10^{-14}\). We therefore fix \(k_1=k_2=0\) when displaying the distinct spatial maps.

Figure~\ref{fig:different-m-tuning} shows the effect of changing one neuron label at a time.

\paragraph{Inverted spatial maps.}
Some hidden units have spatial maps that appear inverted relative to another unit in the same module. These are not negative firing rates: the squared-ReLU activity is nonnegative. Rather, the construction includes sign-paired hidden features, indexed by \(\epsilon_1\) and \(\epsilon_2\), that are required to reconstruct the bilinear group-composition operation. Reversing the sign of a preactivation changes which half of an oscillatory feature passes through the ReLU. After conditional averaging and separate display normalization, the resulting map can exchange peaks and troughs with a reference map. We therefore treat these inverted maps as complementary computational features of the construction, not as a separate predicted biological cell class.

\begin{figure}[t]
    \centering
    \includegraphics[width=\linewidth]{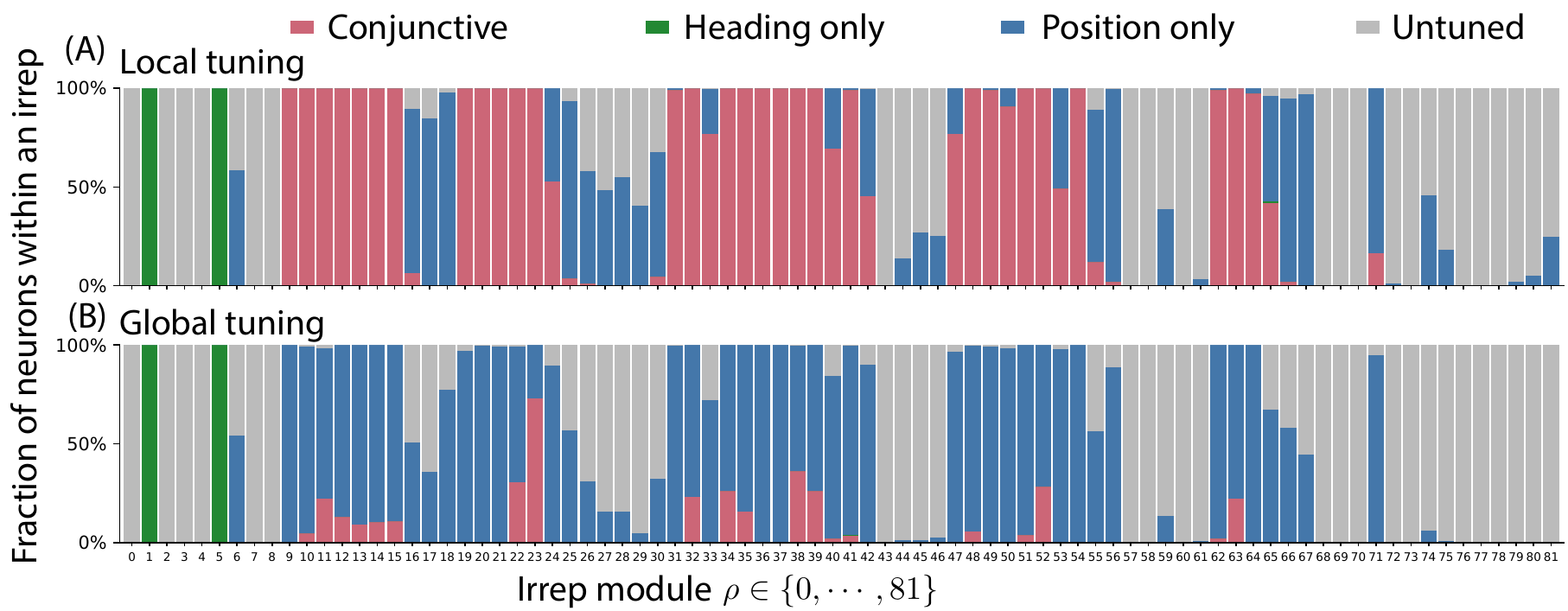}
    \caption{\textbf{Distribution of neuron types over irreps.} Neuron types across all 82 irrep modules for $m=6$, under local (A) and global (B) averaging. Each bar shows the proportions of conjunctive, heading-only, position-only, and untuned neurons within one module, including all neuron labels.}
    \label{fig:tuning-distribution}
\end{figure}

\paragraph{Classification of tuning.}
For each neuron, we reshape the pose tuning curve as $T_i(\theta,x,y)$.
Its positional and heading marginals are
\[
T_i^{\mathrm{pos}}(x,y)
=
\frac{1}{6}\sum_\theta T_i(\theta,x,y),
\qquad
T_i^{\mathrm{head}}(\theta)
=
\frac{1}{n^2}\sum_{x,y}T_i(\theta,x,y).
\]
For either marginal $v$, we define its relative modulation as
\[
M(v)=\frac{\max v-\min v}{\max |v|}.
\]
Using threshold $10^{-2}$, a neuron is classified as spatial-only if only $M(T_i^{\mathrm{pos}})$ exceeds threshold, orientation-only if only $M(T_i^{\mathrm{head}})$ exceeds threshold, conjunctive if both exceed threshold, and untuned if neither does.
Extending the single-neuron tuning analysis in Fig.~\ref{fig:grid-cell-phenomenology}, in Fig.~\ref{fig:tuning-distribution} we compare neuron types across irreps. Global averaging reduces the overall fraction of conjunctive neurons relative to local averaging. 


\subsection{Population Geometry}
\label{app:planar-population-geometry}

\paragraph{Analysis methods.}

For the population-geometry panel in Fig.~\ref{fig:grid-cell-phenomenology}, we use all neurons in irrep module $\rho=9$ and compute their global positional tuning at each of the $n^2=441$ positions. Each neuron's activity is centered across positions, after which the full population is divided by one shared scale. Euclidean distances are then computed between all pairs of population vectors.

We embed this distance matrix in three dimensions using UMAP with $30$ neighbors, minimum distance $0.15$, and random seed $101$. Persistent homology is computed through dimension two using all $441$ positions. The periodic lattice connectivity used to draw the surface and wireframe affects only the visualization; it is not used to compute the persistent homology.

\begin{figure}[t]
    \centering
    \includegraphics[width=0.8\linewidth]{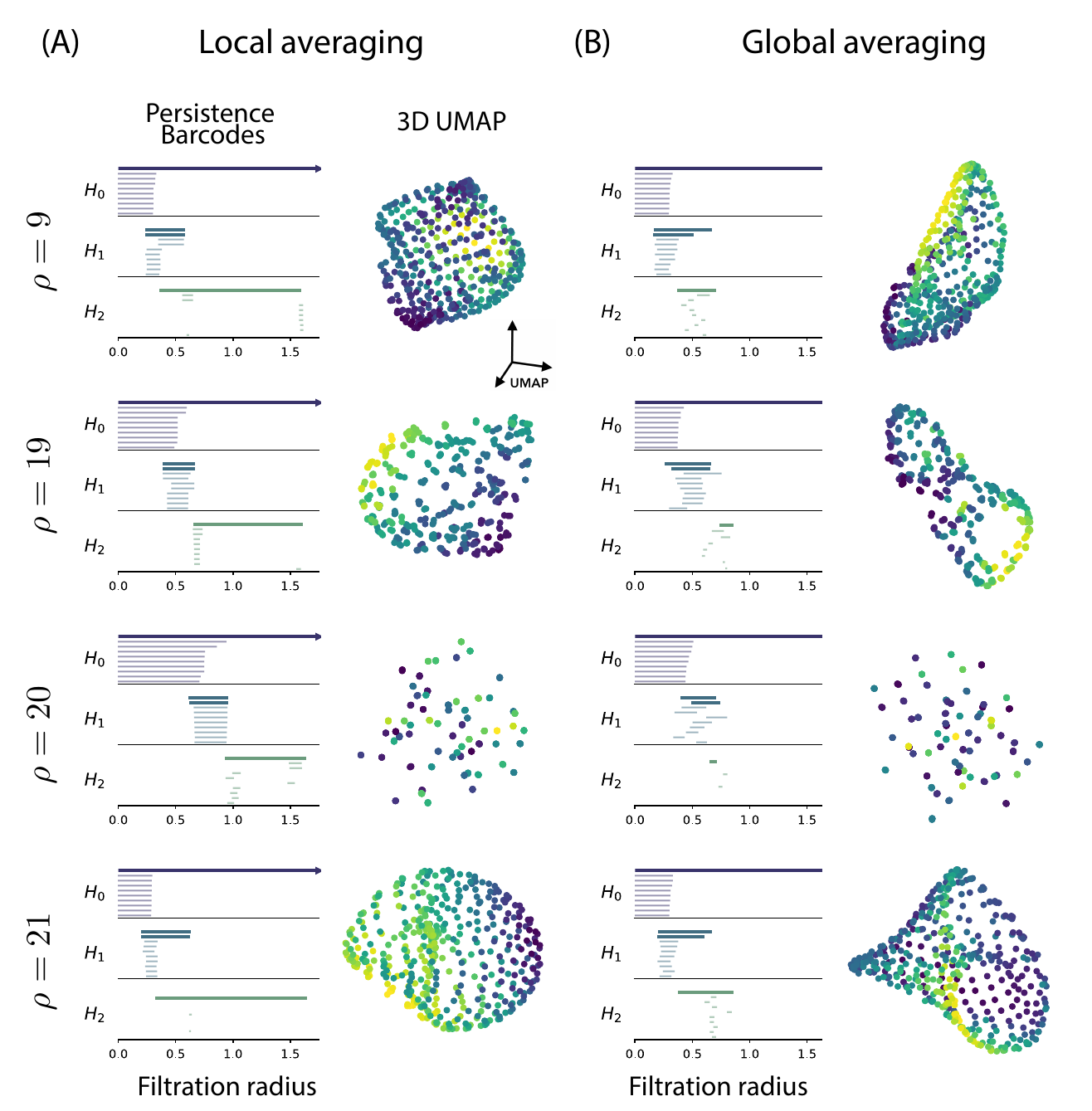}
    \caption{\textbf{Population geometry across irrep modules.}
    Rows show $\rho=9,19,20,21$ for $n=21$, $m=6$, under (A) local and (B) global averaging.
    Each cloud contains 441 positions, represented by the mean activity of all 2,592 neurons in the module after averaging over headings and movements.
    Persistence barcodes show the ten longest intervals in $H_0,H_1,H_2$, ordered by lifetime.
    Persistent homology uses distances in the full population space; adjacent plots show 3D UMAP projections.
    Color indicates the reference neuron's positional tuning.}
    \label{fig:toroidal-geometry}
\end{figure}

\paragraph{Geometry across modules and movement distributions.}
Figure~\ref{fig:toroidal-geometry} extends Fig.~\ref{fig:grid-cell-phenomenology} to four irrep modules $\rho=9,19,20,21$ under local and global movement averaging. Each point represents the population response at one of 441 positions on the periodic lattice, averaged across headings. We center each neuron's activity across positions and normalize the population. Using Euclidean distances in the full population space, we compute Vietoris--Rips persistent homology through $H_2$ with \texttt{ripser} and coefficients in $\mathbb{F}_2$, retaining all 441 points. The adjacent 3D UMAP projections use the same distances, with 30 neighbors, minimum distance $0.15$, and seed 101. Local averaging produces longer-lived $H_1$ and $H_2$ features in these modules. Module $\rho=20$ has fewer distinct population responses because multiple positions yield identical activity.


\section{Irrep Selectivity: Analysis and Simple Controls}
\label{app:experiment-irrep-selectivity}

Here we describe the proposed irrep-selectivity measure and its application to MEC recordings, then examine synthetic controls and sensitivity to direction and bin size.

\subsection{MEC recordings and analysis}
\label{app:is-recordings}

\paragraph{Data and hexagonal binning.}
The analysis uses freely moving mouse MEC recordings from \citet{mallory2021mouse}.
Spikes are assigned to the nearest original tracking sample, excluding invalid positions and gaps exceeding three median frame intervals; occupancy uses frame-centered dwell times.
IS uses samples with speed at least $2\,\mathrm{cm\,s^{-1}}$.
Positions are assigned to their nearest sites on a triangular lattice, giving physical hexagonal bins.
The lattice has $n\times n$ sites with $n=41$ and is padded to cover the observed arena without wrapping positions.
Six angular bins describe movement direction estimated from position, not measured head orientation.
Joint position--direction bins require at least $0.1\,\mathrm{s}$ occupancy.

\paragraph{Irrep selectivity.}
We interpret the rate tensor as a signal on $C_{41}^2\rtimes C_6$.
Observed rates are centered by their unweighted mean and unobserved bins are then set to zero; no smoothing is applied for IS.
For an irrep $\rho$ of dimension $n_\rho$, its Fourier power is
\[
    \widehat f(\rho)=\sum_{g\in G}f(g)\rho(g)^\dagger,
    \qquad P_\rho=\frac{n_\rho}{|G|}\|\widehat f(\rho)\|_F^2.
\]
We use the implementation's irrep ordering, recorded in the exported catalogue.
We retain $K=277$ six-dimensional irreps (zero-based indices $9$--$285$).
This index-based restriction is not a spatial-frequency cutoff.
For the retained set $\mathcal I\subset\widehat G$, we compute
\[
    p_\rho=\frac{P_\rho}{\sum_{\sigma\in\mathcal I}P_\sigma},
    \qquad
    \mathrm{IS}=\log K+\sum_{\rho\in\mathcal I}p_\rho\log p_\rho.
\]
Natural logarithms give IS in nats, with $0\log0=0$; zero total retained power gives an undefined score.
Uniform power across irreps is an entropy reference, not a white-noise expectation.
Spatial FFTs and sums over direction evaluate all block powers exactly, including the stabilizer-character terms for lower-dimensional irreps.

\paragraph{Gridness.}
Gridness uses all valid position samples on the same hexagonal lattice.
Spatial spike counts and occupancy are smoothed separately with a physically isotropic Gaussian of width one lattice step before division; bins require at least $0.1\,\mathrm{s}$ smoothed occupancy.
The linear autocorrelation is corrected for the number of overlapping observed bins and normalized at zero lag.
Rotations are evaluated in physical coordinates by bilinear interpolation.
Within an annulus spanning $0.2$--$0.6$ of the smaller arena extent,
\[
    \mathrm{Gridness}=\min(c_{60^\circ},c_{120^\circ})
    -\max(c_{30^\circ},c_{90^\circ},c_{150^\circ}).
\]
Lags require five overlapping bins, and each correlation requires 20 valid lag samples.

\paragraph{Score comparison and grouping.}
We use the empirical 95th percentile of each score across neurons with both scores finite.
Values at or above a cutoff define the high group for that measure, giving four groups.
These cutoffs are descriptive, not significance thresholds.

\begin{figure}[H]
    \centering
    \begin{subfigure}[t]{0.48\linewidth}
        \includegraphics[width=\linewidth]{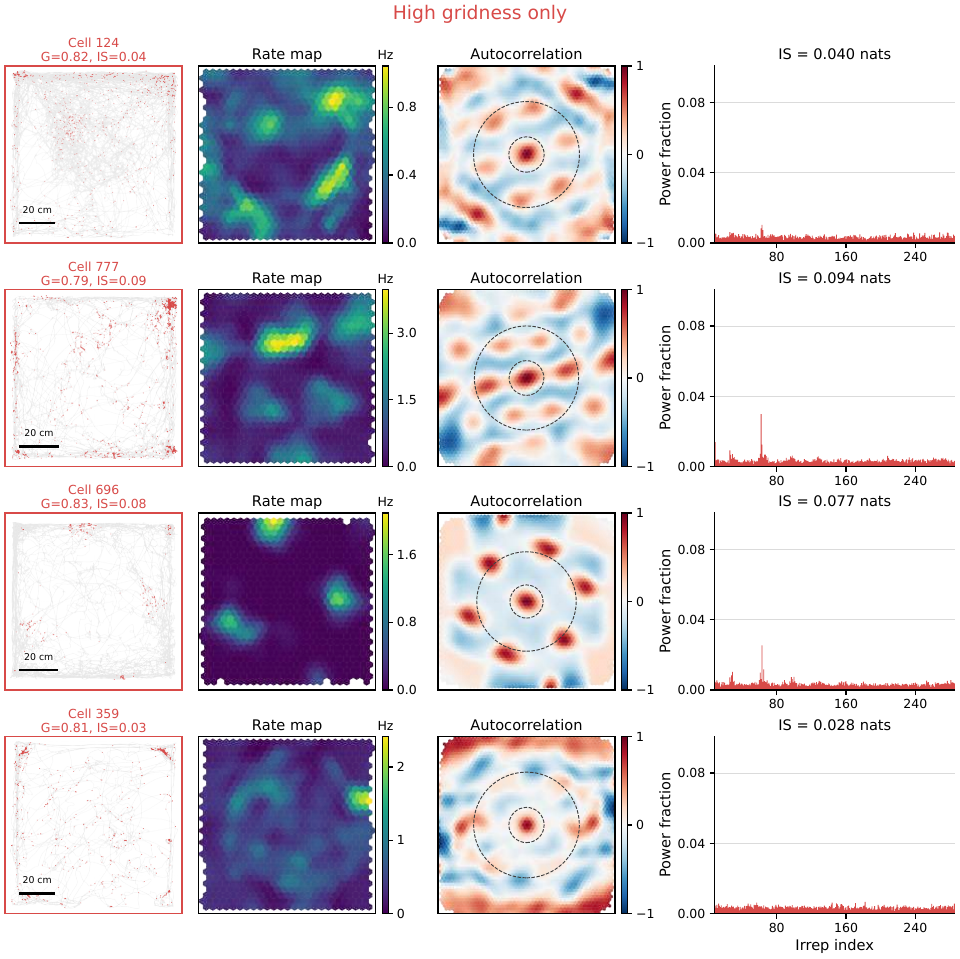}
        \caption{High gridness only.}
        \label{fig:app-is-low-grid-high}
    \end{subfigure}\hfill
    \begin{subfigure}[t]{0.48\linewidth}
        \includegraphics[width=\linewidth]{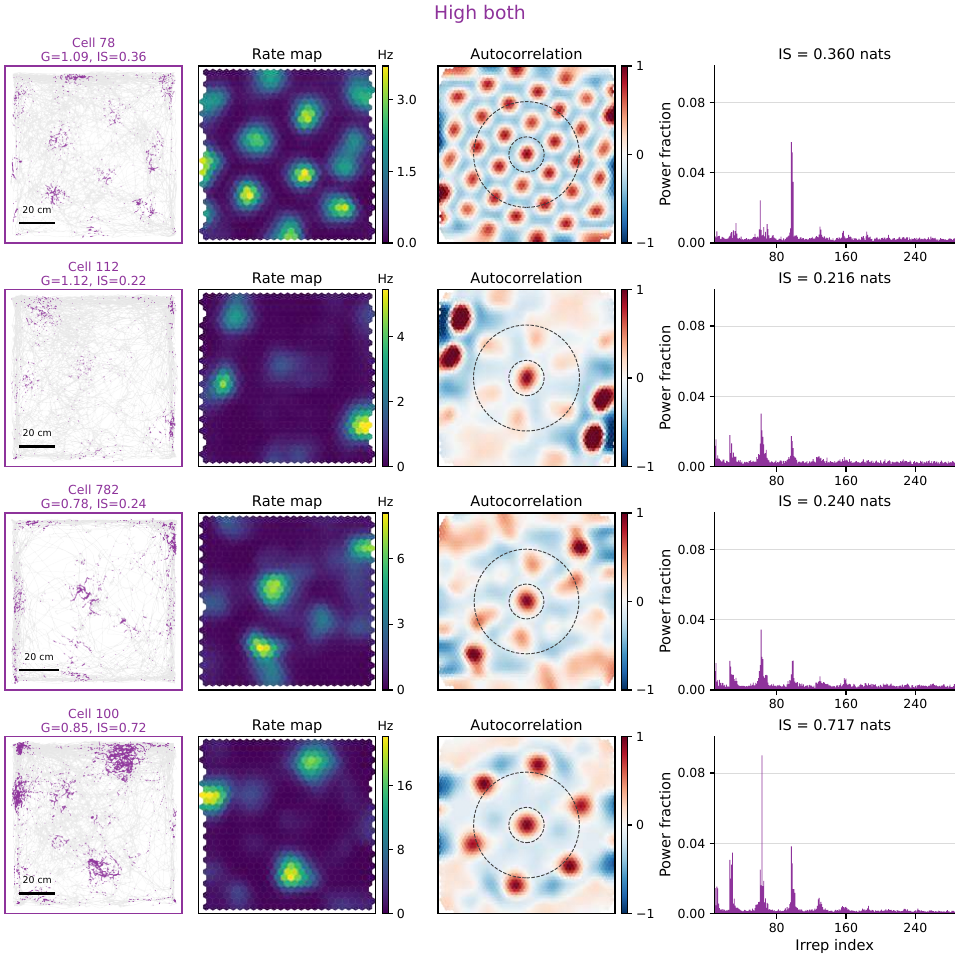}
        \caption{High on both measures.}
        \label{fig:app-is-high-grid-high}
    \end{subfigure}

    \begin{subfigure}[t]{0.48\linewidth}
        \includegraphics[width=\linewidth]{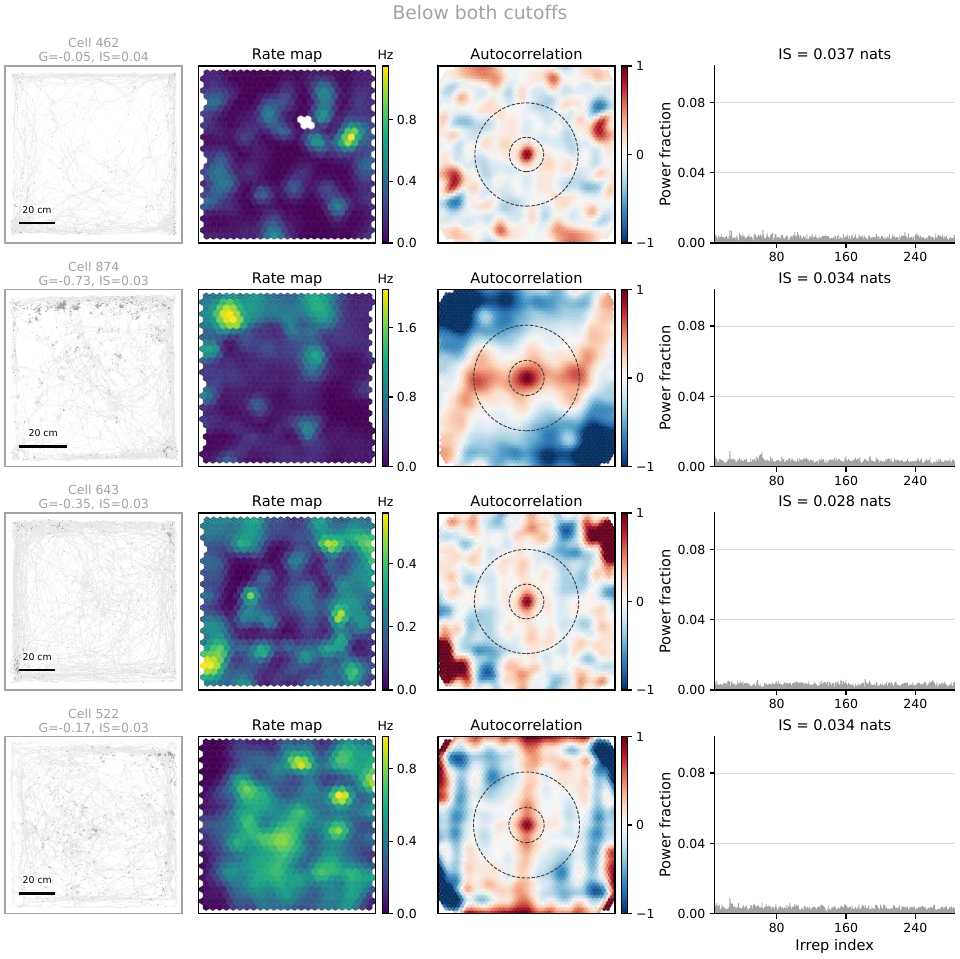}
        \caption{Below both cutoffs.}
        \label{fig:app-is-low-grid-low}
    \end{subfigure}\hfill
    \begin{subfigure}[t]{0.48\linewidth}
        \includegraphics[width=\linewidth]{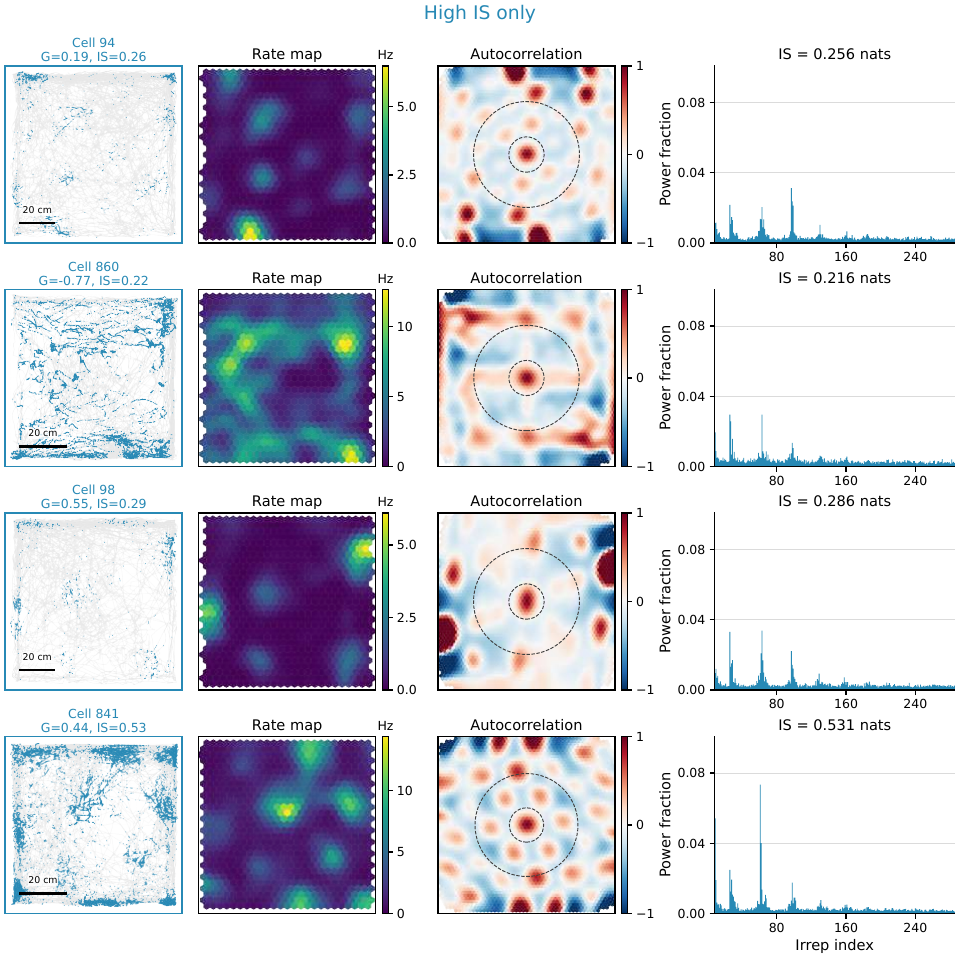}
        \caption{High irrep selectivity only.}
        \label{fig:app-is-high-grid-low}
    \end{subfigure}
    \caption{\textbf{Example cells grouped by gridness and irrep selectivity.}
    Up to four neurons per group are selected reproducibly (seed 0).
    Each row shows trajectory and spikes, the hexagonally binned rate map, autocorrelation, and normalized power over the retained irreps.
    Groups use the empirical 95th-percentile cutoffs shown in \cref{fig:irrep-selectivity}; these cutoffs are descriptive, not significance thresholds.
    Power axes share a common scale across the examples.}
    \label{fig:app-irrep-selectivity}
\end{figure}

\Cref{fig:app-irrep-selectivity} shows example cells from the four percentile-defined groups.
The score comparison appears in \cref{fig:irrep-selectivity}.

\subsection{Synthetic controls}
\label{app:is-controls}

\begin{figure}[t]
    \centering
    \includegraphics[width=\linewidth]{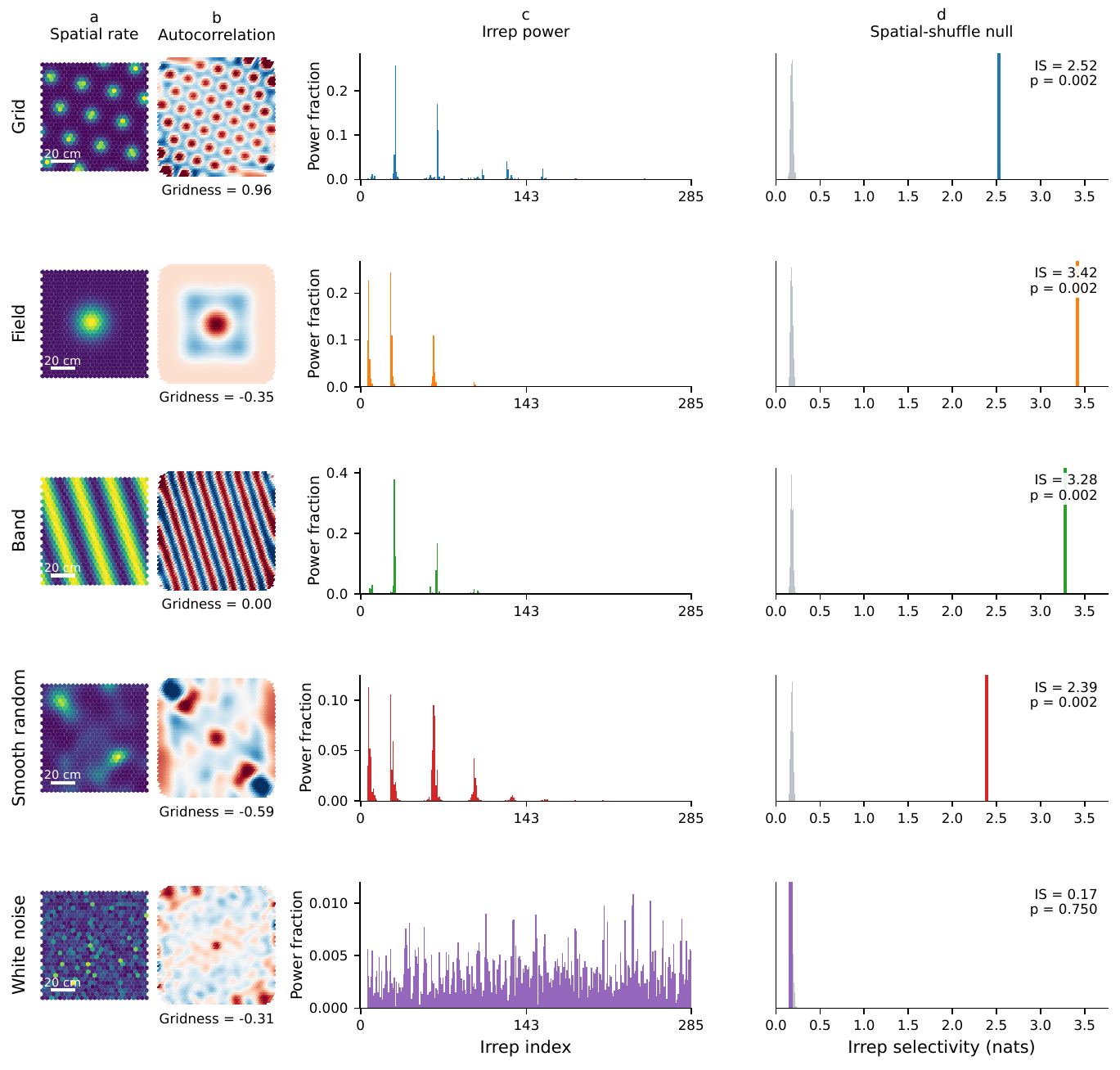}
    \caption{\textbf{Five synthetic controls for irrep selectivity.}
    Rows show a hexagonal grid, single field, bands, smooth random map, and white noise.
    Columns show the unsmoothed spatial rate, autocorrelation used for gridness, normalized power over all irreps, and IS relative to 499 spatial-profile shuffles (gray).
    Colored lines mark observed scores; annotations give upper-tail Monte Carlo $p$-values.
    All maps use physical hexagonal bins, $n=41$, and all 286 irreps.
    Rate colors and power-spectrum vertical limits are set separately for each row; autocorrelations span $-1$ to $1$, and shuffle panels share their horizontal axis.
    High IS and rejection of this shuffle are not specific to grids.}
    \label{fig:is-simple-controls}
\end{figure}

We use a $100\times100\,\mathrm{cm}$ arena with uniform occupancy totaling $3600\,\mathrm{s}$, six identical direction slices, mean rate $5\,\mathrm{Hz}$, and noiseless expected counts.
The five controls are a hexagonal grid, a Gaussian field, bands, a smooth random map, and white noise (\cref{fig:is-simple-controls}).
Grid and band spacing is $30\,\mathrm{cm}$, and field width is $10\,\mathrm{cm}$.
The grid exponentiates $0.9$ times a sum of three cosines separated by $60^\circ$; the smooth random map exponentiates a sum of 128 random plane waves with a $10\,\mathrm{cm}$ length-scale parameter.
White noise uses independent lognormal rates on a fixed $1\,\mathrm{cm}$ raster, sampled at the hexagonal bin centers without smoothing.
All illustrated maps use $n=41$ and a rotation angle of $17^\circ$.

Each map is compared with 499 shuffles that move whole spatial count/occupancy profiles, preserving their six direction entries together.
These shuffles disrupt smoothness as well as periodicity.
The four structured examples exceed their spatial-shuffle controls ($p=0.002$), whereas the illustrated white-noise map does not ($p=0.750$).
Thus, rejecting this null does not establish grid-like organization.

\begin{figure}[t]
    \centering
    \includegraphics[width=\linewidth]{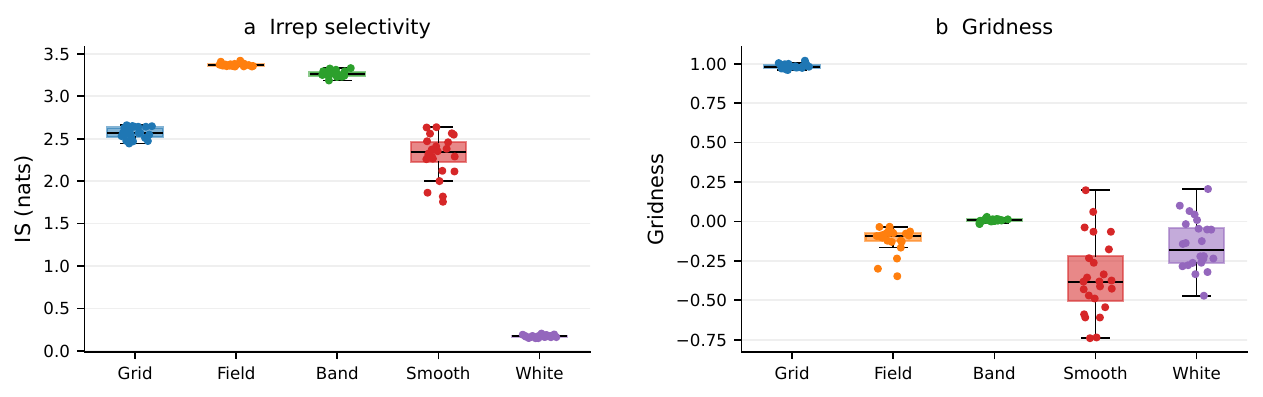}
    \caption{\textbf{Irrep selectivity and gridness across tuning families.}
    \textbf{(a)} IS and \textbf{(b)} gridness for 24 maps per family, with $n=41$ and all 286 irreps.
    Points are individual maps; boxes show quartiles and medians, and whiskers extend to the most extreme points within $1.5$ interquartile ranges.
    Smooth and White denote smooth random maps and independent random rates, respectively.
    Fields and bands can score above grids on IS without high gridness.}
    \label{fig:is-family-comparison}
\end{figure}

\Cref{fig:is-family-comparison} compares IS and gridness for 24 maps from each family, using the same physical scales and estimator as above.
Pattern centers vary within the central $50\times50\,\mathrm{cm}$ of the arena; rotations vary over $0^\circ$--$60^\circ$ for grids and $0^\circ$--$180^\circ$ for the other families, with independent seeds for random maps.
Fields and bands can have higher IS than grids despite low gridness, while white noise has low IS.
This comparison illustrates that IS describes spectral concentration rather than a particular firing-field geometry.

\subsection{Sensitivity to direction and bin size}
\label{app:is-sensitivity}

\begin{figure}[t]
    \centering
    \includegraphics[width=\linewidth]{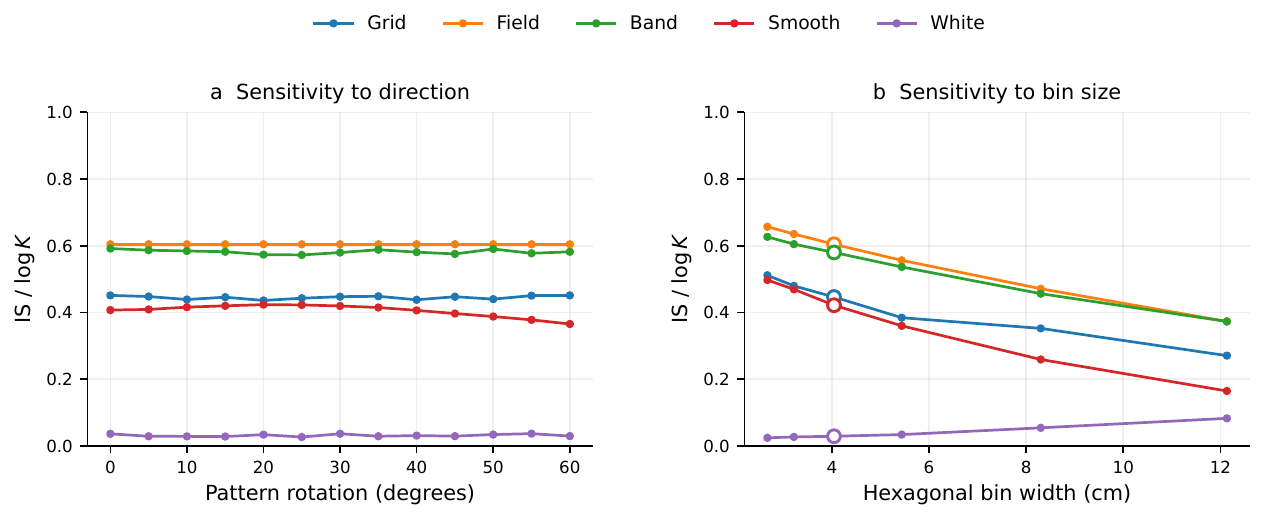}
    \caption{\textbf{Direction and bin-size sensitivity across all five families.}
    Each curve follows one fixed realization of Grid, Field, Band, Smooth, or White; curves are descriptive, not confidence intervals.
    \textbf{(a)} Normalized IS as the physical pattern rotates relative to the binning lattice, with $n=41$.
    \textbf{(b)} Normalized IS as spatial bin width changes for the same physical pattern; open circles mark $n=41$.
    Six movement-direction bins and all irreps are used throughout.
    The circular field is rotation invariant; white-noise curves resample the same fixed fine raster without smoothing.}
    \label{fig:is-simple-sensitivity}
\end{figure}

For each of the five families, we follow one fixed physical pattern while varying its rotation over $0^\circ$--$60^\circ$ in $5^\circ$ steps or spatial resolution over $n\in\{15,21,31,41,51,61\}$ (\cref{fig:is-simple-sensitivity}).
The arena, physical pattern scale, random seed, and six movement-direction bins remain fixed; all irreps are included at every resolution.
Rotation is about the pattern center; the circular field is therefore invariant.
The random maps retain the same realization throughout each sweep, with nearest-neighbor sampling of the fixed white-noise raster.
For the resolution sweep, rotation remains $17^\circ$; bin width is the hexagon's flat-to-flat width, equal to the distance between neighboring lattice sites.
We plot $\mathrm{IS}/\log K$ to rescale the range, which does not calibrate scores across resolutions.

Sensitivity depends on the pattern: the grid changes modestly with rotation, the circular field remains constant, and the smooth random map varies more.
Bin size changes the scores of all four structured patterns, while white noise remains low.
These examples show dependence on analysis choices; they do not establish robustness to finite spike sampling or a neuron's role in path integration.

\end{document}